\documentclass[10pt]{article}
\usepackage{amssymb,amsmath,fullpage,times,epsf}
\usepackage{CJK}
\usepackage{mathrsfs}
\usepackage{stfloats}
\usepackage{lipsum}
\usepackage{amssymb}
\usepackage{subfigure}
\usepackage{float}
\usepackage{graphics}
\usepackage{graphicx}
\usepackage{color}
\usepackage{bm}
\usepackage{amsfonts}
\usepackage{color}
\usepackage{extarrows}

\DeclareSymbolFont{largesymbol}{OMX}{yhex}{m}{n}
\DeclareMathAccent{\Widehat}{\mathord}{largesymbol}{"62}

\usepackage{graphicx}
\usepackage{caption}

\allowdisplaybreaks

\def\beginproof{\par\noindent\textbf{Proof.}~~}
\def\endproof{\ \vbox{\hrule\hbox{\vrule height1.0ex\hskip1.0ex\vrule}\hrule }\par\medskip}

\newtheorem{theorem}{Theorem}[section]

\newtheorem{lemma}[theorem]{Lemma}

\newtheorem{proposition}[theorem]{Proposition}

\newtheorem{remark}[theorem]{Remark}

\newcommand{\mi}{\mathrm{i}}

\def\diag{\mathrm{diag}}
\def\lam{\lambda}

\def\Re{\mathrm{Re}}

\def\sgn{\mathrm{sgn}}
\def\arg{\mathrm{arg}}
\def\det{\mathrm{det}}

\def\eref#1{(\ref{#1})}

\usepackage{indentfirst}  % 确保每个节的第一段也缩进
\usepackage[square,numbers,sort&compress]{natbib}
\begin{document}
\begin{CJK}{GBK}{song}
\date{}

\title{Asymptotic Analysis and Collision Dynamics for $N$-Soliton Solutions of the Defocusing Modified KdV equation on the Nonzero Background}

\author{Niansen Li$^{1}$, Tao Xu$^{1,}$\thanks{Corresponding author, e-mail: xutao@cup.edu.cn}\,, Yuxin Yang$^{1}$, Alexey Slunyaev$^{2,3}$,
  Yuzhi Zhang$^{1}$, Min Li$^{4}$\\[2mm]
 {\em 1.  College of Science, China University of Petroleum, Beijing
102249, China} \\
{\em 2.  HSE University, 25 Bolshaya Pechorskaya Street, Nizhny Novgorod 603950, Russia} \\
{\em 3.  Institute of Applied Physics, RAS, 46 Ulyanov Street, Nizhny Novgorod 603951, Russia}\\
{\em 4.  School of Mathematics and Physics,}\\
{\em  North China Electric Power University, Beijing 102206, China}}

\maketitle

\date{}
\vspace{-5mm}

\begin{abstract}

For the defocusing modified Korteweg-de Vries (mKdV) equation, we first establish the $N$-fold binary Darboux transformation (DT) and derive its $N$th-order solutions in the determinant form. Then, we perform a rigorous asymptotic analysis for the ordinary and hybrid $N$th-order solutions, which can describe the multi-soliton interactions on a constant pedestal and along a kink/anti-kink, respectively. Based on the explicit asymptotic expressions as $t\to\pm\infty$, we obtain the parametric conditions for real and regular asymptotic solitons, which are also necessary for the regularity of $N$-soliton solutions. Furthermore, we study the dynamics of $N$-soliton collisions based on the information of asymptotic solitons. Particularly for the hybrid solutions, we show that the asymptotic solitons exhibit a sign difference as $t\to\pm\infty$, and that the position shift induced by the collision of a soliton with the kink/anti-kink is one half of that caused by its collision with another soliton. We numerically construct the $N$-soliton solutions by the iterative DT algorithm, and demonstrate the collision scenarios within positive- and negative-soliton ensembles as well as the collisions of these ensembles in the presence of one kink/anti-kink. These results may be useful for further exploration of dynamical and statistical properties of  soliton gases in the defocusing mKdV or Gardner framework.

\iffalse

As an important class of nonlinear evolution equations, the negative modified Korteweg-de Vries (mKdV) equation has wide applications in fields such as fluid mechanics, plasma physics, and nonlinear optics. The study of soliton solutions under nonzero background is one of the core contents in the theoretical analysis of this equation, which is of great significance for revealing the complex dynamic behaviors of nonlinear systems. Based on the binary Darboux transformation (BDT) method, this paper constructs the expression of $N$-soliton solutions of the negative mKdV equation under nonzero background, presents the single-soliton solution and conducts singularity analysis. By means of determinant property calculation, the determinant form of $N$-soliton solutions is constructed and asymptotic analysis is carried out to obtain the asymptotic expressions. The dynamic properties are analyzed to reveal the basic laws of interaction between solitons. The research results not only enrich the solution theory of the negative mKdV equation, but also provide a theoretical reference for the experimental observation and application research of related nonlinear physical systems.

\fi
\vspace{5mm}


\end{abstract}

\newpage

\section{Introduction}

It is known that the celebrated Korteweg-de Vries (KdV) equation was derived by Korteweg and de Vries in 1895 to describe the long-wave evolution in shallow water~\cite{KdV1895}. Within the framework of weakly nonlinear wave theory, the  KdV equation finds a broad range of applications, including surface waves in shallow water~\cite{WhithamGB1974}, internal solitary waves in stratified fluids~\cite{Benney1966}, and the evolution of wave packets modulated by wind forcing and bottom friction. When the quadratic nonlinear term of the KdV equation vanishes and the cubic nonlinearity becomes dominant under certain physical situations, the modified KdV (mKdV) equation has been proposed as the governing model in anharmonic lattices, plasmas, ocean, traffic flow, etc.~\cite{Ono1992,Kakutani1969,Kakutani1978,Komatsu1995,Grimshaw1997}. For instance, in the case of the pycnocline lying in the middle of a two-layer fluid, the mKdV equation describes large-amplitude internal waves in an ocean with definite stratification~\cite{Kakutani1978}.
Both the KdV and mKdV equations are completely integrable models~\cite{Faddeev2007}, and admit remarkable properties such as the Lax representation~\cite{Lax1968}, infinitely many conservation laws~\cite{Miura1968,Wadati1975}, and the inverse scattering transform (IST) formulation~\cite{Wadati1973,Wadati1982}. In fact, the mKdV equation has played an important role in the development of soliton theory because it was used to construct an infinite number of conservation laws of the KdV equation~\cite{Miura1968}, and it triggered  the discovery of the Lax pair of the KdV equation as well as the breakthrough of the IST~\cite{Gardner1967}.

%Slyunyaev1999,Slyunyaev2001

The canonical form of the mKdV equation reads
\begin{align}
\label{mKdV}
 {{q}_{t}}+6 \epsilon {{q}^{2}}{{q}_{x}}+{{q}_{xxx}}=0,
\end{align}
where  $q(x,t)$ is a real function of $x$ and $t$, and $\epsilon=1$ and $\epsilon=-1$ correspond to the focusing and defocusing types, respectively. Depending on the sign of the cubic nonlinearity, Eq.~\eref{mKdV} can display different soliton dynamical behaviors:  the focusing case admits the positive and negative solitons~\cite{Hirota1972,Wadati1975,Perelman1974a,Perelman1974b,Ono1976a} as well as the breathers with oscillating wave packets~\cite{Pelinovsky1997,Slyunyaev2001,Didenkulova2020sym}, whereas the defocusing case admits the unipolar solitons and  kink/anti-kink~\cite{Perelman1974a,Perelman1974b,Ono1976a}. In the past few decades, exact soliton solutions of the mKdV equation have been comprehensively studied by various analytical methods~\cite{Wadati1973,Wadati1982,AuYeung1984,Alejo2012,Zhang2020,Satsuma1979,Chen2018,Ling2023,
Mucalica2024,Pelinovsky2026,Zhang2014,Fan2025,Yan2008,WangDS2026a,Ozawa2026}. For the focusing case, Wadati obtained the $N$-soliton solutions~\cite{Wadati1973} and multi-pole solutions~\cite{Wadati1982} under zero boundary conditions (ZBCs), while Au-Yeung et al.~\cite{AuYeung1984} and Alejo~\cite{Alejo2012}, respectively, derived the $N$-soliton solutions and breather solutions for the focusing Eq.~\eref{mKdV} under nonzero boundary conditions (NZBCs) $\lim\limits_{x\to\pm \infty}q=b$. Via the Riemann-Hilbert (RH) problem~\cite{Zhang2020}, Zhang and Yan presented the general $N$-soliton solutions for both the focusing and defocusing cases of Eq.~\eref{mKdV}  under the NZBCs  $\lim\limits_{x\to\pm \infty}q=b_{\pm}$ with $b_{+}=\pm b_{-}$. Also, Hirota's bilinear approach was  used to yield the Wronskian solutions~\cite{Satsuma1979}, which  include the positive-soliton, negative-soliton, breather and rational solutions~\cite{Zhang2014}. In addition, the Darboux transformation (DT) was used to construct the soliton and breather solutions on the Jacobi periodic-wave background~\cite{Chen2018,Ling2023,Mucalica2024,Pelinovsky2026}. It should be noted that solutions of Eq.~\eref{mKdV} on a constant background \(q\to b\) as \(x\to\pm\infty\)
are equivalently governed by the Gardner equation for \(u(x,t)=q(x,t)-b\):
\begin{align}
u_t+\epsilon(6b^2)u_x+\epsilon 12bu\,u_x+\epsilon 6u^2u_x+u_{xxx}=0, \label{Gardner1}
\end{align}
which contains both the quadratic and cubic nonlinearities, and thus can describe the dynamics of internal waves for an arbitrary vertical stratification of the density field~\cite{PelinovskyOE2000,GrimshawEP2010}.

\iffalse
Through the transformation
\begin{align}
u(x,t)=q\left(x-\epsilon \frac{3 }{2}t,  t\right)+\frac{1}{2}, \label{transf}
\end{align}
the mKdV equation is equivalent to the Gardner equation:
\begin{align}
\label{Gardner}
 {{u}_{t}}+6 u{u}_{x} +6 \epsilon {{u}^{2}}{{u}_{x}}+{{u}_{xxx}}=0,
\end{align}
\fi

Recently, the soliton gas (SG) or soliton turbulence, which focuses on the collective dynamics of a large random soliton ensemble in integrable systems, has been actively investigated in nonlinear science and mathematical physics (see, for example, Refs.~\cite{ZAK1971,EI2003PLA,EI2005PRL,Zakharov2009,Suret2024,Agafontsev2015,Slunyaev2022,ZXF2024,LiXu2024,WangDS2026b}).
The concept of SG was originally introduced by Zakharov to derive the kinetic equations for the rarefied KdV solitons~\cite{ZAK1971},
and was subsequently extended to the dense soliton ensembles with finite density~\cite{EI2003PLA,EI2005PRL}.
%The ubiquity of SG in physical systems was evidenced by the observations in ocean~\cite{Costa2014,Wang2018,Osborne2019} and the experimental realization in  shallow and deep water~\cite{Redor2019,Suret2020PRL}.
%the dynamics of SGs has also attracted considerable research interest.
For the focusing mKdV equation on the zero and nonzero backgrounds, the RH problems of SGs arising from the $N$-soliton solutions in the limit $N\to +\infty$ were formulated, and the rigorous asymptotics was analyzed by the nonlinear steepest-descent method~\cite{Zhang2025,Girotti2023}.
On the other hand, numerical simulations and statistical analysis have been performed to explore the turbulent features of the SG wavefield within the mKdV framework.  Refs.~\cite{Pelinovsky2015RQE,Didenkulova2020SB} analyzed the elementary processes of soliton-soliton and soliton-breather collisions in Eq.~\eref{mKdV}, and examined their effects on the rarefied SG statistics.
Moreover, Refs.~\cite{Pelinovsky2016DP,Shurgalina2016PLA} investigated the statistical characteristics of random multi-soliton wavefield, and revealed that the  abnormally large waves (i.e., rogue waves) can emerge in the bipolar soliton fields. Particularly,
it was shown in Ref.~\cite{Slunyaev2016} that a train of solitons
with alternating polarities may produce strongly localized transient waves upon simultaneous focusing at a single point. In addition,
the statistical behaviors of soliton turbulence were studied within the Gardner equation~\cite{Diden2019a,Diden2019b,ZXF2024}.

%which provides a mechanism for the rogue wave generation in the SGs.

We notice that the exact $N$-soliton solutions for the defocusing mKdV equation have been relatively less studied in the existing literature than
those for the focusing case. In fact, the defocusing mKdV equation possesses the soliton solutions only with NZBCs~\cite{Ozawa2026,Fan2025}.
Associated with a given set of discrete spectra,  the solutions may display the regular or singular behavior, depending on the selection of involved
parameters~\cite{Zhang2020}.
%where the former correspond to the soliton behavior.
However, it is impractical to directly obtain the regularity conditions for arbitrary $N$th-order solutions owing to the complexity of their expressions. An alternative approach is to perform an asymptotic analysis on the solutions and obtain the regularity conditions for all asymptotic expressions~\cite{LiXu2015,LiXu2021,LiXu2019}. While it remains to be further proved whether these conditions are sufficient for the $N$th-order solutions to be real and regular, they can exclude most singular cases of the solutions. In this paper, for the defocusing mKdV equation, we employ the binary DT to construct the $N$th-order solutions in the determinant form, which include the ordinary soliton solutions and hybrid solutions consisting of solitons and kink/anti-kink. This determinant representation enables us to make a rigorous asymptotic analysis for the ordinary and hybrid $N$th-order solutions in the large time limits~\cite{LingLM2016}.
As a result, we derive the parametric conditions for real and regular asymptotic solitons, which depend on the order $N$ and free parameters of the solutions, as well as the sign of background.

On the other hand, the asymptotic expressions allow us to quantitatively characterize the soliton collision dynamics through their polarities, amplitudes, velocities as well as the position shifts induced by soliton collisions. In contrast to the focusing mKdV solitons on the zero background, the solitons in the defocusing case propagate leftward on a constant pedestal, and their speeds are inversely correlated with the amplitudes. Particularly for the hybrid $N$th-order solutions, there exists a sign difference between the asymptotic solitons as $t\to\pm\infty$, which accounts for the polarity reversal of a soliton train upon interaction with the kink/anti-kink. Also, we show that the position shift induced by the collision of a soliton with the kink/anti-kink is one half of that caused by its collision with another soliton. Subject to the real and regular conditions, we numerically construct the 20-soliton solutions by the iterative DT algorithm~\cite{Gelash2018},  and illustrate the collisions of positive/negative-soliton ensembles on a constant pedestal and  along a kink/anti-kink.
%Our findings may provide a basis for further study on the dynamical and statistical features of  SGs in the defocusing mKdV or Gardner framework.

%Our findings can provide a microscopic description of SG dynamics in the defocusing mKdV framework, and the collision-induced position shifts are useful for the phenomenological derivation of the SG kinetic equations.

The rest of this paper is organized as follows:  Section 2 will establish the $N$-fold binary DT for the defocusing mKdV equation and derive the $N$th-order determinant solutions. Section 3 will use the one-fold DT to construct the first-order solutions on the nonzero backgrounds, and then discuss all possible cases in which the solutions take real values. Section 4 will perform a rigorous asymptotic analysis of the ordinary and hybrid $N$th-order solutions on the nonzero backgrounds, and then determine the parametric conditions to ensure that all asymptotic expressions are real and regular. Section 5 will discuss the collision dynamics of positive/negative-soliton ensembles on a constant pedestal and  along a kink/anti-kink. Finally, Section 6 will address some concluding remarks of this work.

\section{Binary Darboux Transformation}
\label{Sec2}

%In this section, we will construct the BDT and give a complete proof.

In this section, we will construct the $N$-fold binary DT for the defocusing mKdV equation and
provide a rigorous proof for the form invariance of its Lax pair.

The Lax pair of Eq.~\eref{mKdV} with $\epsilon=-1$ is presented as follows:
\begin{subequations}
\label{LaxpairmKdV}
\begin{align}
& \phi_x
= U \phi,\quad U = \frac{\mi}{2} \lambda {{\delta }_{3}}+\mi {{\delta }_{3}}Q,  \label{LaxpairmKdVa}  \\
& \phi_t
= V \phi, \quad  V= \frac{\mi}{2} {{\lambda }^{3}}{{\delta }_{3}}+\mi {{\lambda }^{2}}{{\delta }_{3}}Q+\lambda (\mi {{\delta }_{3}}{{Q}^{2}}+{{Q}_{x}})+(2\mi {{\delta }_{3}}{{Q}^{3}}-\mi {{\delta }_{3}}{{Q}_{xx}}),
 \label{LaxpairmKdVb}
\end{align}
\end{subequations}
with
\begin{equation}
\label{Laxpair_trainmatrix}
\begin{aligned}
& \delta_3
= \begin{pmatrix}
  1 & 0    \\
  0 & -1   \\
\end{pmatrix},
& Q
= \begin{pmatrix}
0 & q(x,t) \\
q(x,t) & 0\\
\end{pmatrix},
\end{aligned}
\end{equation}
where $\phi = (f,g)^\mathrm{T}$ is the vector eigenfunction ($\mathrm{T}$ denotes the vector transpose), and
$\lambda$ is the spectral parameter. It is readily verified that the compatibility condition $U_t - V_x + U\,V-V\,U =0$ yields exactly Eq.~\eref{mKdV} with $\epsilon=-1$.

Taking the transpose of Lax pair~\eref{LaxpairmKdV} at $\lambda = \lambda_1$ gives
\begin{subequations}
\label{Laxpairconjugate}
\begin{align}
& \phi _{1,x}^\mathrm{T}
=\phi _{1}^\mathrm{T}(\frac{\mi}{2} {{\lambda }_{1}}{{\delta }_{3}}+iQ{{\delta }_{3}}),   \\
& \phi _{1,t}^\mathrm{T}
=\phi _{1}^\mathrm{T}\left[ \frac{\mi}{2} \lambda _{1}^{3}{{\delta }_{3}}+\mi \lambda _{1}^{2}Q{{\delta }_{3}}+{{\lambda }_{1}}(\mi {{Q}^{2}}{{\delta }_{3}}+{{Q}_{x}})+(2\mi {{Q}^{3}}{{\delta }_{3}}-\mi {{Q}_{xx}}{{\delta }_{3}}) \right].
\end{align}
\end{subequations}
Then, the left-multiplication of Eq.~\eref{LaxpairmKdV} by $\phi_1^\mathrm{T} $ is added to the right-multiplication of Eqs.~\eref{Laxpairconjugate} by $\phi$, yielding
\begin{subequations}
\label{Totalxt}
\begin{align}
&{{\left[ \frac{\phi _{1}^\mathrm{T}\phi }{\frac{\mi}{2} (\lambda +{{\lambda }_{1}})} \right]}_{x}}
=\phi _{1}^\mathrm{T}{{\delta }_{3}}\phi ,                                                 \\
&{{\left[ \frac{\phi _{1}^\mathrm{T}\phi }{\frac{\mi}{2} (\lambda +{{\lambda }_{1}})} \right]}_{t}}
=({{\lambda }^{2}}-{{\lambda }_{1}}\lambda +\lambda _{1}^{2})\phi _{1}^\mathrm{T}{{\delta }_{3}}\phi +2(\lambda -{{\lambda }_{1}})\phi _{1}^\mathrm{T}{{\delta }_{3}}Q\phi +2\phi _{1}^\mathrm{T}{{\delta }_{3}}{{Q}^{2}}\phi -2\mi \phi _{1}^\mathrm{T}{{Q}_{x}}\phi,
\end{align}
\end{subequations}
Thus, we obtain the following total differential in terms of $\phi_1$ and $\phi$.

% Eq.~\eref{Total} is satisfied and the function $\omega$ can be given by Eq.~\eref{Omega1}.
\begin{lemma}
\label{Lemma1}
 Given that $\phi_1$ and $\phi$ are nonzero vector solutions to Lax pair~\eref{LaxpairmKdV} at $\lambda = \lambda_1$ and $\lambda$, respectively, there exists the following total differential:
\begin{equation}
\label{Total}
\begin{aligned}
d\omega(\phi_1,\phi)
=\phi _{1}^\mathrm{T}{{\delta }_{3}}\phi dx+\left[ ({{\lambda }^{2}}-{{\lambda }_{1}}\lambda +\lambda _{1}^{2})\phi _{1}^\mathrm{T}{{\delta }_{3}}\phi +2(\lambda -{{\lambda }_{1}})\phi _{1}^\mathrm{T}{{\delta }_{3}}Q\phi +2\phi _{1}^\mathrm{T}{{\delta }_{3}}{{Q}^{2}}\phi -2\mi \phi _{1}^\mathrm{T}{{Q}_{x}}\phi  \right]dt,
\end{aligned}
\end{equation}
where the function $\omega$ is given by
\begin{align}\label{Omega1}
	\omega(\phi_1,\phi) = \frac{{\phi}^\mathrm{T}_1  \phi}{\frac{\mi}{2} (\lambda+\lambda_1)} + c,
\end{align}
with $c$ being an arbitrary constant in $\mathbb{C}$.
\end{lemma}

We without loss of generality take $c=0$ in Eq.~\eref{Omega1}, and construct the  $N$-fold binary DT of Eq.~\eref{mKdV} with $\epsilon=-1$ as follows (see the proof in~\ref{AppendixA}).

\begin{theorem}
\label{Thm2}
 Let $\phi_i$ ($1\leq i\leq N$) be $N$ different solutions of Lax pair~\eref{LaxpairmKdV} at  $q(x,t)=q_0(x,t)$ and $\lambda = \lambda_i$ ($\lambda_i\neq \lambda_j$). Then,
 the new eigenfunction
%\label{NBDT}
\begin{align}
\phi[N] =\phi - \Phi P^{-1}\Omega  \label{NBDTa}
\end{align}
%\end{subequations}
also solves the Lax pair~\eref{LaxpairmKdV} with $Q$ replaced by $Q[N]$:
\begin{align}
Q[N] =Q -\mi  \delta_3 \big[\delta_3,\Phi P^{-1} \Phi^\mathrm{T} \big], \label{NBDTb}
\end{align}
where $\Phi = \left[\phi_1,\phi_2,\cdots,\phi_N\right]$, $ \big[\delta_3,\Phi P^{-1} \Phi^\mathrm{T} \big]=
\delta_3 \Phi P^{-1} \Phi^\mathrm{T} - \Phi P^{-1} \Phi^\mathrm{T} \delta_3  $, $P$ and $\Omega$ are defined by
\begin{align}\label{NfoldDT1}
P =
\begin{pmatrix}
\omega({\phi}_1,\phi_1) & \omega({\phi}_1,\phi_2)   &\dots&    \omega({\phi}_1,\phi_N)  \\
\omega({\phi}_2,\phi_1)  & \omega({\phi}_2,\phi_2)   &\dots&    \omega({\phi}_2,\phi_N)  \\
\vdots&\vdots&\ddots&\vdots                                                  \\
\omega({\phi}_N,\phi_1)  & \omega({\phi}_N,\phi_2)   &\dots&    \omega({\phi}_N,\phi_N) \\
\end{pmatrix}, \quad
\Omega = \begin{pmatrix}
	\omega({\phi}_1,\phi)   \\
	\omega({\phi}_2,\phi)   \\
	\vdots                      \\
	\omega({\phi}_N,\phi)
\end{pmatrix},
\end{align}
with
\begin{align}
\omega(\phi_i,\phi_j) = \frac{{\phi}^\mathrm{T}_i  \phi_j}{\frac{\mi}{2} (\lambda_i+\lambda_j)}, \quad
\omega(\phi_i,\phi) = \frac{{\phi}^\mathrm{T}_i  \phi}{\frac{\mi}{2} (\lambda+\lambda_i)}. \label{omegaij}
\end{align}
\end{theorem}

Substituting Eq.~\eref{omegaij} into $\Omega$ yields $\Omega = [\frac{\mi}{2}  (\lambda I_N + \Lambda)]^{-1} \Phi^\mathrm{T} \phi$, and hence the $N$-fold binary DT can be represented as
\begin{align}
\phi[N] = T[N] \phi, \quad T[N]= I - \Phi P^{-1} [\frac{\mi}{2}  (\lambda I_N + \Lambda)]^{-1} \Phi^\mathrm{T}. \label{NBDT2a}
\end{align}
Meanwhile, we introduce the notations $F=(f_1,f_2,\dots,f_N)$, $G=(g_1,g_2,\dots,g_N)$ and $\Phi = \begin{pmatrix} F \\  G\end{pmatrix}$. Then, Eq.~\eref{NBDTb} implies the following potential transformation from $q_0$ to $q[N]$:
\begin{align}
q[N]  = q_0 \Big(1 - \frac{2\mi }{q_0} F P^{-1} G^\mathrm{T}\Big).  \label{qnn}
\end{align}
Using the following  identity	
\begin{align}
%		&F P^{-1} G^\mathrm{T} = \frac{\det \begin{pmatrix}
%				P & G^\mathrm{T} \\
%				-F & 0
%		\end{pmatrix}}{\det(P)}, \label{iden1} \\
&  1 - \frac{2\mi }{q_0} F P^{-1} G^\mathrm{T} = \frac{\det \begin{pmatrix}
				P & G^\mathrm{T} \\
				 \frac{2\mi }{q_0} F & 1
\end{pmatrix}}{\det(P)}
= \frac{\det(P - \frac{2\mi }{q_0} G^\mathrm{T} F)}{\det(P)},\label{iden2}
\end{align}
and substituting it into Eq.~\eref{qnn}, we can further write $q[N]$ as the ratio of two determinants:
\begin{align}
 q[N] = q_0 \frac{\det({P}^*)}{\det({P})},   \label{NBDT2b}
\end{align}
where $P^* = P - \frac{2\mi }{q_0} G^\mathrm{T} F$.

\section{First-Order Solutions on a Constant Pedestal}
\label{Sec3}

In this section, we will construct the first-order solutions by starting from  a constant seed, and will discuss all possible cases when the solutions take real values.

With the nonzero vacuum solution $q_0 = b$ ($b\in \mathbb{R}$) as a seed,  solving the Lax pair~\eref{LaxpairmKdV} at $\lam=\lam_1$  gives rise to
\begin{align}
f_1 = e^{\theta_1} + e^{-\theta_1}, \quad g_1 = c_1 e^{\theta_1} + d_1 e^{-\theta_1},  \label{laxsolution1}
\end{align}
with
\begin{align}
&\theta_1 = \beta_1  [x + (2b^{2} + \lambda_1^{2}) t] +\alpha_1,\quad  c_1 = \frac{- 2b}{\lambda_1 - 2 \mi  \beta_1},
\quad d_1 = \frac{- 2b}{\lambda_1 + 2 \mi  \beta_1}, \quad \beta_1=\sqrt{b^{2} - \tfrac{\lambda_1^{2}}{4}},	 \label{theta1}
%\chi_1^{\pm} = \lambda_1 \pm 2 \mi  \beta_1,
\end{align}	
where $\alpha_1$ is a constant in $\mathbb{C}$.
\iffalse
 the one-fold binary DT gives the potential transformation starting from a nonzero seed:
\begin{align}
q[1] = b + \frac{2 \lambda_1 f_1 g_1}{f_1^2 + g_1^2}. \label{q1}
\end{align}
\fi
Substituting Eq.~\eref{laxsolution1} into the potential transformation~\eref{NBDT2b}, we present the first-order solutions  as follows:
\begin{align}
\label{q1solution}
q [1] =& b+ \frac{2\lambda_{1}\big[c_1 e^{4\theta_1} + (c_1+d_1)e^{2\theta_1}+d_1\big]}{(1+c_1^2)e^{4\theta_1}+2(1+c_1d_1)e^{2\theta_1}+1+d_1^2} \notag \\
 =& -b + \frac{4 b^2 - \lambda_1^2}{2b - \lambda_{1} \cosh(2 \theta_1 + \ln c_1)}.
\end{align}
If the spectral parameter $\lambda_1$ is neither purely real nor purely imaginary, then $\beta_1=\sqrt{b^{2} - \frac{\lambda_1^{2}}{4}}$ is complex.
Hence,  solution~\eref{q1solution} cannot take real values for a general complex $\lambda_1$.
%In the following,
Based on the complex expansion $ \cosh(W_R+\mi W_I)=\cos W_I\cosh W_R +\mi \sin W_I \sinh W_R$, we find that there are  two real and regular cases in solution~\eref{q1solution} only when $\lambda_1 \in \mathbb{R}$.

\begin{figure}[H]
\begin{minipage}[t]{0.5\linewidth} %0.5¾ÍÊÇ°ÑÒ»Ò³·Ö³ÉÁ½²¿·Ö
\centering
\includegraphics[width=2.61in]{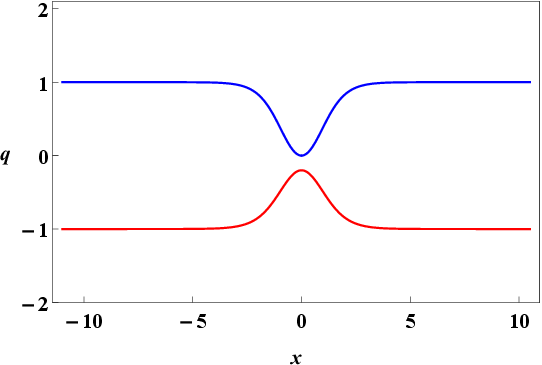}
\caption{\small Regular positive soliton (red solid) with $\lambda_1=6/5$, $b=1 $, $\alpha_1=\frac{\mi}{2} \left(2 \pi -\tan^{-1}\left(\frac{4}{3}\right)\right)$, and negative soliton (blue solid) with $\lambda_1=1$, $b=-1 $, $\alpha_1= -\frac{ \pi }{6}\mi $  via solution~\eref{coshsol}.
\label{PNSoliton}}
\end{minipage}
\hspace{4mm}
\begin{minipage}[t]{0.5\linewidth}
\centering
\includegraphics[width=2.61in]{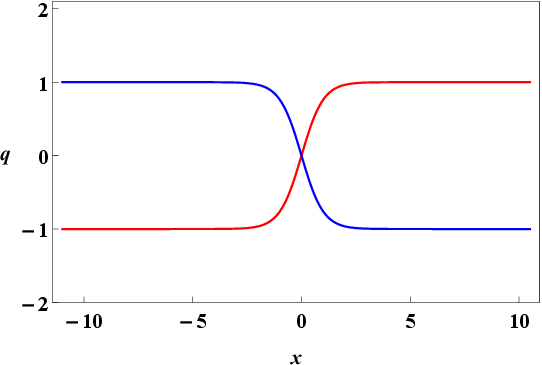}
\caption{\small  Regular kink  (red dashed) with $\lambda_1=0$, $b=1 $, $\alpha'_1= 0$ and anti-kink (blue dashed) with $\lambda_1=0$, $b=-1$, $\alpha'_1= \frac{ \pi}{2}\mi$ via solution~\eref{kink}.
\label{KinkSol}  }
\end{minipage}
\end{figure}

(i)  $ 0<|\lambda_1| < |2b|$. In this case, because $\ln (c_1)=\ln\Big(-\frac{\lambda_1+ \mi \sqrt{4b^2 -\lambda_1^2}}{2 b}\Big)= \mi \arg(c_1)$,  the solution in Eq.~\eref{q1solution}  is real-valued  if and only if
\begin{align}
2 \alpha_{1,I} = m \pi - \arg(c_1),\quad m =0\ {\text{or}}\ 1,  \label{coshsolreg1}
\end{align}
where $\alpha_{1,I}$ stands for the imaginary part of $\alpha_1$. Correspondingly, the solution can be written as
\begin{align}
q_{\rm{cosh}} = -b + \frac{4 b^2 - \lambda_1^2}{2b + (-1)^{m+1} \lambda_1  \cosh \big( 2 \theta_{1,R} \big)}, \label{coshsol}
\end{align}
which is non-singular for all $x,t \in \mathbb{R}$ when
\begin{align}
 (-1)^{m+1}\sgn(b\, \lambda_1) > 0,\quad m =0\ {\text{or}}\ 1.   \label{coshsolreg2}
 \end{align}
Under this condition,  solution~\eref{coshsol}  represents the positive soliton for $b>0$ and negative soliton for $b<0$ over a constant pedestal $-b$, as displayed in  Fig.~\ref{PNSoliton}.

(ii) $\lambda_1  = 0$. In this case, the binary DT is trivial and hence it cannot directly generate new solutions. However, we can consider the limit $\lam_1\to 0$ and expand $ c_1 $ and $ d_1 $ in the Taylor series:
\begin{align}
	c_1  %= - \frac{\lambda_1 + \mi \sqrt{4b^2 - \lambda_1^2}}{2b}
= -\mi \frac{|b|}{b} -\frac{\lambda_1}{2b} + \frac{\mi |b| \lambda_1^2}{8b^3} + \mathcal{O}(\lambda_1^3), \quad
	d_1  %= - \frac{\lambda_1 - \mi \sqrt{4b^2 - \lambda_1^2}}{2b}
= \mi \frac{|b|}{b} -\frac{\lambda_1}{2b} - \frac{\mi |b| \lambda_1^2}{8b^3} + \mathcal{O}(\lambda_1^3). \label{cd11}
\end{align}
Substituting Eq.~\eref{cd11}  into Eq.~\eref{q1solution} yields
\begin{align}
q[1] = b + \frac{-2\,\mi \frac{|b|}{b} \lambda_1 e^{4 \theta_1} + 2\,\mi \frac{|b|}{b} \lambda_1 + \mathcal{O}(\lambda_1^2)}{4e^{2\theta_1} + \frac{\mi \lambda_1}{|b|} e^{4\theta_1}  - \frac{\mi\lambda_1}{|b|} + \mathcal{O}(\lambda_1^2)}, \quad \theta_1 = |b| (x + 2b^2 t) + \alpha_1.
\end{align}
In order to make $4 e^{2\theta_1}$ have the same order as that of $\frac{\mi\lambda_1}{|b|} $ in the denominator,  we assume
$\alpha_1 = \alpha'_1 + \frac{1}{2} \ln \big(\frac{-\mi \lambda_1}{4b}\big)$. As a result,  the solution in the limit $\lam_1 \to 0$ can be written as
\begin{align}
q_{\rm{tanh}}
=b \tanh\Big[|b| (x + 2b^2 t) + \alpha'_1 - \mi \frac{1-\sgn(b)}{4}\pi\Big], \label{kink}
\end{align}
which is real-valued and regular if and only if
\begin{align}
\alpha'_{1,I} = \left(m-\frac{1-\sgn(b)}{4}\right)\pi, \quad m =0\ {\text{or}}\ 1. \label{kinkreg}
\end{align}
For \(b>0\), Eq.~\eref{kink} describes a kink solution, whereas for \(b<0\) it describes an anti-kink solution, as shown in Fig.~\ref{KinkSol}.

\begin{figure}[H]
	\centering
	\subfigure[]{\label{VArelation}
		\includegraphics[width=1.9in]{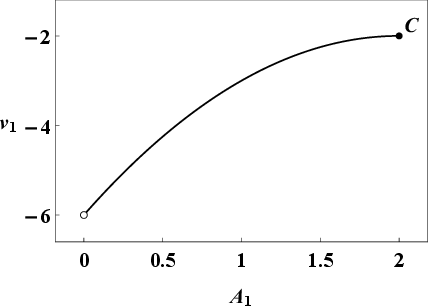}}\hfill
	\subfigure[]{\label{Width}
		\includegraphics[width=2.0in]{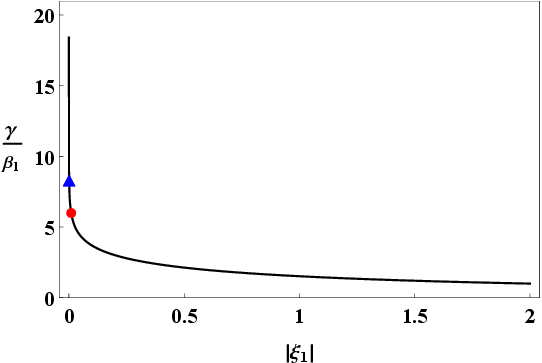}} \hfill
	\subfigure[]{\label{Tablelike}
		\includegraphics[width=2.0in]{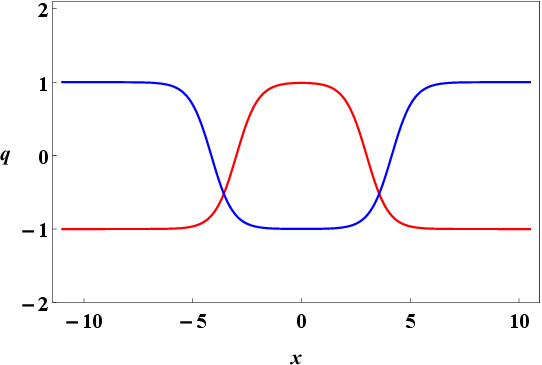}}
	\caption{\small (a) Amplitude-velocity relationship with $b=1$, where the point $C$ represents the kink/anti-kink. (b) Variation of soliton width with $|\lambda_1|$. Red point: $\lambda_1=\frac{1}{100}, b=1, \alpha_1 \approx 2.35869 \mi$; blue triangle: $ \lambda_1=1/1000, b=-1, \alpha_1 \approx -0.785148 \mi$.
(c)  Table-top positive and negative solitons via solution~\eref{coshsol}, where the  red  and blue lines correspond to the red point and blue triangle, respectively.}
\end{figure}

In contrast to the KdV and focusing mKdV solitons on the zero background, the positive/negative soliton velocity in solution~\eref{coshsol} is given by
\begin{align}
v_1=-(2 b^2 + \lambda_1^2),\quad \label{v1}
\end{align}
which indicates that the defocusing mKdV solitons on a constant pedestal always propagate to the left. This propagation behavior results from
the combined effect of the negative cubic nonlinearity and the background. To interpret this,
we consider a small perturbation $u(x,t)$ around the constant pedestal $b$, i.e., $q(x,t)=b+u(x,t)$, with $|u|\ll |b|$. Linearizing the defocusing mKdV equation~\eref{mKdV} yields
\begin{equation}
u_t-6b^2u_x+u_{xxx}=0.
\end{equation}
Assuming a plane wave solution of the form $u =  u_0 e^{\mi(kx-\omega t)}$, we obtain the dispersion relation
\begin{equation}
\omega=-6b^2k-k^3,
\end{equation}
which gives the phase velocity of linear waves:
\begin{equation}
v_p=\frac{\omega}{k}=-6b^2-k^2. \label{cp}
\end{equation}
Thus, all linear waves propagate to the left and their maximum phase velocity is $-6b^2$, attained in the long-wavelength limit $k\to0$.
This limiting velocity is precisely determined by the effective advection term $-6b^2u_x$ induced by the constant background. By comparing the velocities $v_1$ and $v_p$,
we can find that the solitons on a constant pedestal move more slowly than linear waves, although  both of them move to the left.  Also, the soliton  amplitude, given by $A_1=|2b|-|\lambda_{1}|$, depends on the background amplitude. Fig.~\ref{VArelation} shows that the smaller the soliton amplitude, the faster it propagates to the left.

As $|\lambda_1|\to 0$,
the ordinary soliton gradually evolves into a kink or an anti-kink, with its amplitude approaching the maximum value $|2b|$ and its velocity reaching the upper bound $-2b^2$. With the real and regular conditions~\eref{coshsolreg1} and~\eref{coshsolreg2},  solution~\eref{coshsol} can be represented in the combined form of a kink  and an anti-kink~\cite{Slyunyaev1999}:
\begin{align}
q_{\rm{cosh}} = -b + \frac{4 b^2-\lambda_1^2}{2 (-1)^{m+1} \lambda_1 \sinh(\gamma)}\big[\tanh(\theta_{1,R}+\tfrac{\gamma }{2})-\tanh(\theta_{1,R}-\tfrac{\gamma }{2})\big], \label{Combform}
\end{align}
where $\gamma/\beta_1= \text{arccosh}\big(\frac{2|b|}{|\lambda_1|}\big)/\beta_1$  characterizes the distance between the centers of kink and anti-kink, which is proportional to the soliton width. With a fixed $b$, the soliton becomes wider as $|\lambda_1|$ tends to $0$ (see the solid line in Fig.~\ref{Width}),  thus exhibiting a table-top profile (see Fig.~\ref{Tablelike}).  In particular, the kink/anti-kink  possesses an  infinite width  owing to $\lambda_1 = 0$.

% In this case, we have $\ln (c_1)=\ln\Big(\frac{\eta_1+\sqrt{4b^2+\eta^2_1}}{2|b|}\Big) - \mi\, \sgn(b) \frac{\pi}{2}$. Accordingly,

\begin{figure}[H]
\centering
\subfigure[]{\label{singular1}
\includegraphics[width=2.6in]{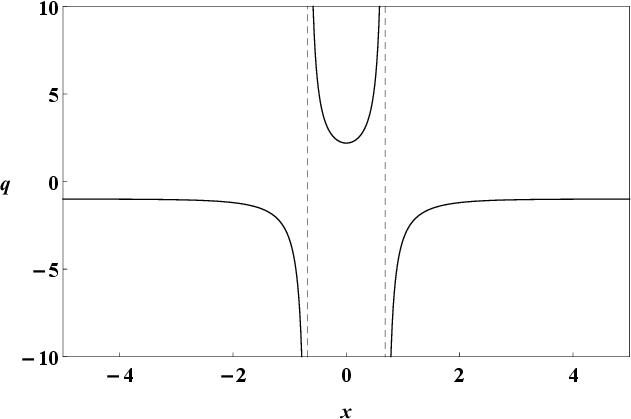}}\hspace{14mm}
\subfigure[]{\label{singular2}
\includegraphics[width=2.6in]{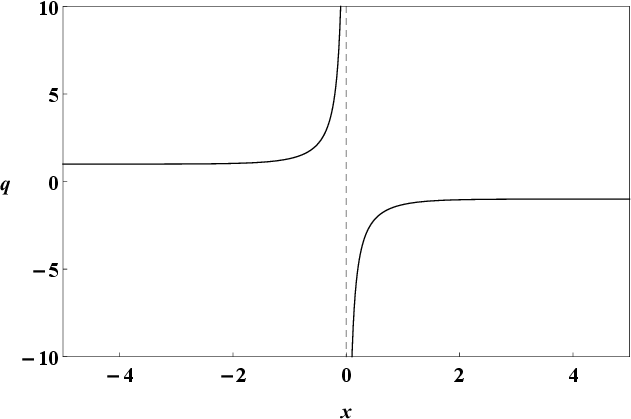}} \\
\subfigure[]{\label{singular3}
\includegraphics[width=2.6in]{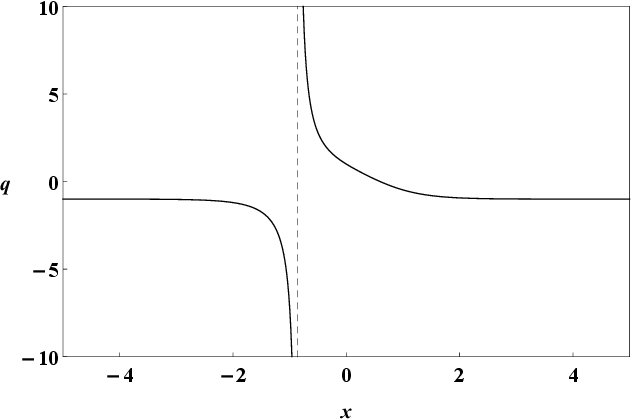}}\hspace{14mm}
\subfigure[]{\label{singular4}
\includegraphics[width=2.6in]{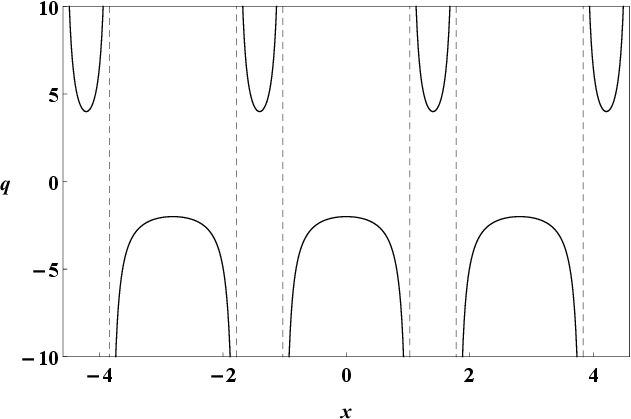}}
 \caption{\small Four types of singular solutions: (a) $q_{\rm cosh}$ with $b=1$, $\lambda_1=\frac{6}{5}$ and $\alpha_{1} \approx 1.10715\mi$;  (b) $q_{\rm tanh}$ with $b=-1$, $\lambda_1=0$ and  $\alpha_1'=0$;
 (c) $q_{\rm sinh}$ with $b=1$, $\lambda_1=\mi$ and $\alpha_{1}=\frac{\pi}{2}\mi$;  (d) $q_{\rm cos}$ with $b=1$, $\lambda_1=3$ and $\alpha_{1} \approx 0.481212$.}
 % The gray dashed lines denote the poles of the solutions.
\end{figure}

It should be pointed that solution~\eref{coshsol} with $(-1)^{m+1}\sgn(b\, \lambda_1) < 0$ and solution~\eref{kink} with $\alpha'_{1,I} = \left(m+\frac{1+\sgn(b)}{4}\right)\pi$ are also real-valued, but both  are singular (see Figs.~\ref{singular1} and~\ref{singular2}).
If $ \lambda_{1}$ is a pure imaginary number, another real-valued hyperbolic solution can be obtained:
\begin{align}
\label{lambda1}
q_{\rm{sinh}} = -b + \frac{4 b^2 + \lambda_{1,I}^2}{2b \pm \lambda_{1,I} \sinh \Big[ 2\theta_{1,R} + \ln \Big( \frac{\lambda_{1,I} + \sqrt{4b^2 + \lambda_{1,I}^2}}{2|b|} \Big) \Big]},	
\end{align}
provided that
\begin{align}
2 \alpha_{1,I} - \sgn (b) \, \frac{\pi}{2} = \pm \frac{\pi}{2}.
\end{align}
Again, such a solution is  singular since the $\sinh$ function ranges over $ (-\infty,+\infty) $ (see Fig.~\ref{singular3}). Noticing that $b^{2} - \frac{\lambda_1^{2}}{4}\ge 0$,  these three types of hyperbolic solutions can be regarded as the zeroth-order singular negaton solutions~\cite{Matveev1992a,Matveev1992b}.
 In addition, when  $b^{2} - \frac{\lambda_1^{2}}{4} < 0$ (i.e., $ \lambda_1  \in \mathbb{R} $ and $|\lambda_1| > |2b|$), we obtain the real-valued trigonometric solution:
\begin{align}
q_{\rm{cos}} =
 -b + \frac{4 b^2 - \lambda_1^2}{2b + \sgn(b\,\lambda_1) \lambda_1 \cos \big( 2 \theta_{1,I} \big)},  \label{cossol}
\end{align}
with the condition
\begin{align}
\alpha_{1,R}=-\frac{1}{2} \ln|c_1|.
\end{align}
Because of $2|b|<|\lambda_1|$, this solution can be regarded as the  zeroth-order singular positon solution (see Fig.~\ref{singular4})~\cite{Matveev1992a,Matveev1992b}.

\section{Asymptotics of the $N$th-Order Solutions on the Nonzero Backgrounds}

\label{Sec4}

In this section,  we will perform an asymptotic analysis of $N$th-order solutions on the nonzero backgrounds in two cases when $\lambda_k  \in \mathbb{\mathbb{\mathbb{R}}}$: (i) ordinary soliton solutions with $0 <  |\lambda_k| <2|b| \, (1\leq k \leq N)$; (ii) hybrid solutions consisting of solitons and kink/anti-kink with $\lambda_1\to 0,\, 0 <  |\lambda_k| <2|b| \,\, (2\leq k \leq N)$.
Then, we will obtain the parametric conditions under which all asymptotic expressions are real and regular.

By solving the Lax pair~\eref{LaxpairmKdV} with $q_0 = b$ at $\lam=\lam_k$ ($1\leq k\leq N$), we obtain $N$ linearly-independent solutions:
\begin{align}
	\label{laxsolution}
	f_k = e^{\theta_k} + e^{-\theta_k}, \quad g_k = c_k e^{\theta_k} + d_k e^{-\theta_k},
\end{align}
with
\begin{subequations}
	\label{thetak}
\begin{align}
&\theta_k = \beta_k (x + \nu_kt) +\alpha_k,\quad \beta_k=\sqrt{b^{2} - \frac{\lambda_k^{2}}{4}}, \quad \nu_k=2b^{2} + \lambda_k^{2}, \label{thetaka} \\
& c_k = \frac{- 2b}{\chi_k^-},\quad d_k = \frac{- 2b}{\chi_k^+},  \quad
	    \chi_k^{\pm} = \lambda_k \pm 2 \mi  \beta_k,  \label{thetakb}
\end{align}	
\end{subequations}
where $\alpha_k$'s are the constants in $\mathbb{C}$. Then, substituting Eq.~\eref{laxsolution} into Eq.~\eref{NBDT2b} and multiplying the numerator and denominator simultaneously by  $\exp\Big(2 \sum\limits_{k=1}^{N} \theta_k\Big)/ (4\mi)^N $, we obtain the $N$th-order determinant solutions:
\begin{align}
\label{qndet}
	q[N] = b \frac{\det(\hat{P}^*)}{\det(\hat{P})},
\end{align}
where
\begin{subequations}
\begin{align}
    &\hat{P}_{ij} = -\frac{1}{\chi_i^- + \chi_j^-} e^{2(\theta_i + \theta_j)}- \frac{1}{\chi_i^- + \chi_j^+} e^{2 \theta_i}-
    \frac{1}{\chi_i^+ + \chi_j^-} e^{2 \theta_j} - \frac{1}{\chi_i^+ + \chi_j^+} ,  \quad (1 \leq i,j \leq N), \\
    &\hat{P}^*_{ij} = \frac{1}{\chi_i^- + \chi_j^-} \frac{\chi_j^-}{\chi_i^-} e^{2(\theta_i + \theta_j)} + \frac{1}{\chi_i^- + \chi_j^+} \frac{\chi_j^+}{\chi_i^-} e^{2 \theta_i} + \frac{1}{\chi_i^+ + \chi_j^-} \frac{\chi_j^-}{\chi_i^+} e^{2 \theta_j} + \frac{1}{\chi_i^+ + \chi_j^+} \frac{\chi_j^+}{\chi_i^+} , \quad  (1 \leq i,j \leq N).
\end{align}
\end{subequations}

\begin{proposition}[Dominant exponentials of ordinary $N$th-order solutions]
\label{pro41}
Suppose that $\lambda_k  \in \mathbb{\mathbb{\mathbb{R}}} $ for $1\leq k \leq N$ and  $0<|\lambda _1| < |\lambda _2| < \cdots  < |\lambda _N|<2 |b|$.
Along the characteristic lines $\mathcal{L}_k: x+\nu_k t =\rm{constant}$ with $\nu_k = 2b^{2} + \lambda_k^{2}$ as $t\to\pm\infty$,
the  dominant terms of $\det{(\hat{P})} $ and $ \det{(\hat{P}^{*})} $ in Eq.~\eref{qndet} can be given  as follows:
%As $t\to \pm \infty$, the asymptotic behaviors of $ \det{(\hat{P})} $ and $ \det{(\hat{P}^{*})} $  are given by
\begin{subequations}
\label{zhengfut}	
\begin{align}
\det{(\hat{P})} \sim  & (-1)^N \exp \bigg[2\bigg(\sum\limits_{i=1}^{N} \theta_{i} \mp \sum\limits_{i=1}^{k-1} \theta_{i} \pm \sum\limits_{i=k+1}^{N} \theta_{i}\bigg)\bigg]  \notag \\
& \times \big[\det(\hat{P}_{k,1}^{\pm}) \, e^{\pm2\theta_{k}} + \det( \hat{P}_{k,2}^{\pm}) + \det(\hat{P}_{k,3}^{\pm}) + \det(\hat{P}_{k,4}^{\pm}) e^{\mp 2\theta_{k}}\big], \quad t\to \pm \infty, \label{zhengfuta} \\
\det{(\hat{P}^*)} \sim & \exp\bigg[2\bigg(\sum\limits_{i=1}^{N} \theta_{i} \mp \sum \limits_{i=1}^{k-1} \theta_{i} \pm \sum\limits_{i=k+1}^{N} \theta_{i}\bigg)\bigg] \notag \\
& \times \big[ \det(\hat{P}_{k,1}^{*\pm}) e^{\pm 2\theta_{k}} + \det(\hat{P}_{k,2}^{*\pm}) + \det(\hat{P}_{k,3}^{*\pm}) + \det(\hat{P}_{k,4}^{*\pm}) e^{\mp 2 \theta_{k}} \big],  \quad t\to \pm \infty, \label{zhengfutb}
\end{align}
\end{subequations}
where the coefficients $\det(\hat{P}_{k,l}^\pm)$ and $\det(\hat{P}_{k,l}^{*\pm})$ $(1\leq l\leq 4)$ are given by
\begin{subequations}
\label{Pk1-4}
\begin{align}
& \det(\hat{P}_{k,1}^{\pm})=\begin{vmatrix}
\Big(\frac{1}{\chi_i^\pm + \chi_j^\pm}\Big)_{1\leq i \leq k-1, \atop 1\leq j \leq k-1}  &  \Big(\frac{1}{\chi_i^\pm + \chi_j^\mp}\Big)_{1\leq i \leq k-1, \atop k\leq j \leq N}  \\
\Big(\frac{1}{\chi_i^\mp + \chi_j^\pm}\Big)_{k\leq i \leq N, \atop 1\leq j \leq k-1}  &	 \Big(\frac{1}{\chi_i^\mp + \chi_j^\mp}\Big)_{k\leq i \leq N, \atop k\leq j \leq N}
\end{vmatrix}, \label{Pk1} \\
& \det(\hat{P}_{k,2}^{\pm})=\begin{vmatrix}
\Big(\frac{1}{\chi_i^\pm + \chi_j^\pm}\Big)_{1\leq i\leq k, \atop  1\leq j \leq k-1}  &  \Big(\frac{1}{\chi_i^\pm + \chi_j^\mp}\Big)_{1\leq i \leq k, \atop k\leq j \leq N}  \\
\Big(\frac{1}{\chi_i^\mp + \chi_j^\pm}\Big)_{k+1\leq i \leq N, \atop 1\leq j \leq k-1}  &	 \Big(\frac{1}{\chi_i^\mp + \chi_j^\mp}\Big)_{k+1\leq i \leq N, \atop k\leq j \leq N}
\end{vmatrix}, \label{Pk2} \\
& \det(\hat{P}_{k,3}^{\pm})=\begin{vmatrix}
\Big(\frac{1}{\chi_i^\pm + \chi_j^\pm}\Big)_{1\leq i\leq k-1, \atop  1\leq j \leq k}  &  \Big(\frac{1}{\chi_i^\pm + \chi_j^\mp}\Big)_{1\leq i \leq k-1, \atop k+1\leq j \leq N}  \\
\Big(\frac{1}{\chi_i^\mp + \chi_j^\pm}\Big)_{k\leq i \leq N, \atop 1\leq j \leq k}  &	 \Big(\frac{1}{\chi_i^\mp + \chi_j^\mp}\Big)_{k\leq i \leq N, \atop k+1\leq j \leq N}
\end{vmatrix}, \label{Pk3} \\
& \det(\hat{P}_{k,4}^{\pm})=\begin{vmatrix}
\Big(\frac{1}{\chi_i^\pm + \chi_j^\pm}\Big)_{1\leq i\leq k, \atop  1\leq j \leq k}  &  \Big(\frac{1}{\chi_i^\pm + \chi_j^\mp}\Big)_{1\leq i \leq k, \atop k+1\leq j \leq N}  \\
\Big(\frac{1}{\chi_i^\mp + \chi_j^\pm}\Big)_{k+1\leq i \leq N, \atop 1\leq j \leq k}  &	 \Big(\frac{1}{\chi_i^\mp + \chi_j^\mp}\Big)_{k+1\leq i \leq N, \atop k+1\leq j \leq N}
\end{vmatrix}, \label{Pk4}
\end{align}
\end{subequations}
and
\begin{subequations}
\label{PXk1-4}
\begin{align}
& \det(\hat{P}_{k,1}^{*\pm})=\begin{vmatrix}
\Big(\frac{1}{\chi_i^\pm + \chi_j^\pm}\frac{\chi_j^\pm}{\chi_i^\pm}\Big)_{1\leq i \leq k-1, \atop 1\leq j \leq k-1}  &
\Big(\frac{1}{\chi_i^\pm + \chi_j^\mp}\frac{\chi_j^\mp}{\chi_i^\pm} \Big)_{1\leq i \leq k-1, \atop k\leq j \leq N}  \\
\Big(\frac{1}{\chi_i^\mp + \chi_j^\pm}\frac{\chi_j^\pm}{\chi_i^\mp} \Big)_{k\leq i \leq N, \atop 1\leq j \leq k-1}  &	
\Big(\frac{1}{\chi_i^\mp + \chi_j^\mp}\frac{\chi_j^\mp}{\chi_i^\mp} \Big)_{k\leq i \leq N, \atop k\leq j \leq N}
\end{vmatrix},  \label{PXk1} \\
& \det(\hat{P}_{k,2}^{*\pm})=\begin{vmatrix}
\Big(\frac{1}{\chi_i^\pm + \chi_j^\pm}\frac{\chi_j^\pm}{\chi_i^\pm}\Big)_{1\leq i\leq k, \atop  1\leq j \leq k-1}  &
\Big(\frac{1}{\chi_i^\pm + \chi_j^\mp}\frac{\chi_j^\mp}{\chi_i^\pm}\Big)_{1\leq i \leq k, \atop k\leq j \leq N}  \\
\Big(\frac{1}{\chi_i^\mp + \chi_j^\pm}\frac{\chi_j^\pm}{\chi_i^\mp}\Big)_{k+1\leq i \leq N, \atop 1\leq j \leq k-1}  &	
\Big(\frac{1}{\chi_i^\mp + \chi_j^\mp}\frac{\chi_j^\mp}{\chi_i^\mp} \Big)_{k+1\leq i \leq N, \atop k\leq j \leq N}
\end{vmatrix}, \label{PXk2} \\
& \det(\hat{P}_{k,3}^{*\pm})=\begin{vmatrix}
\Big(\frac{1}{\chi_i^\pm + \chi_j^\pm}\frac{\chi_j^\pm}{\chi_i^\pm}\Big)_{1\leq i\leq k-1, \atop  1\leq j \leq k}  &
\Big(\frac{1}{\chi_i^\pm + \chi_j^\mp}\frac{\chi_j^\mp}{\chi_i^\pm} \Big)_{1\leq i \leq k-1, \atop k+1\leq j \leq N}  \\
\Big(\frac{1}{\chi_i^\mp + \chi_j^\pm}\frac{\chi_j^\pm}{\chi_i^\mp} \Big)_{k\leq i \leq N, \atop 1\leq j \leq k}  &	
\Big(\frac{1}{\chi_i^\mp + \chi_j^\mp}\frac{\chi_j^\mp}{\chi_i^\mp} \Big)_{k\leq i \leq N, \atop k+1\leq j \leq N}
\end{vmatrix}, \label{PXk3} \\
& \det(\hat{P}_{k,4}^{*\pm})=\begin{vmatrix}
\Big(\frac{1}{\chi_i^\pm + \chi_j^\pm}\frac{\chi_j^\pm}{\chi_i^\pm}\Big)_{1\leq i\leq k, \atop  1\leq j \leq k}  &
\Big(\frac{1}{\chi_i^\pm + \chi_j^\mp}\frac{\chi_j^\mp}{\chi_i^\pm} \Big)_{1\leq i \leq k, \atop k+1\leq j \leq N}  \\
\Big(\frac{1}{\chi_i^\mp + \chi_j^\pm}\frac{\chi_j^\pm}{\chi_i^\mp}\Big)_{k+1\leq i \leq N, \atop 1\leq j \leq k}  &	
\Big(\frac{1}{\chi_i^\mp + \chi_j^\mp}\frac{\chi_j^\mp}{\chi_i^\mp}\Big)_{k+1\leq i \leq N, \atop k+1\leq j \leq N}
\end{vmatrix}. \label{PXk4}
\end{align}
\end{subequations}
\end{proposition}

Based on Proposition~\ref{pro41} and Lemma~\ref{Lemma:a1},  the asymptotic expressions of solution~\eref{qndet} along the characteristic line $\mathcal{L}_k$ as $t\to\pm \infty$ can be obtained as
\begin{align}
%q_{N,k}^{\pm} & = (-1)^N b\left[\frac{\det(\hat{P}_{k,1}^{*\pm}) e^{\pm 2\theta_{k}} + \det(\hat{P}_{k,2}^{*\pm}) + \det(\hat{P}_{k,3}^{*\pm})
%+ \det(\hat{P}_{k,4}^{*\pm}) e^{\mp 2 \theta_{k}} }{\det(\hat{P}_{k,1}^{\pm}) \, e^{\pm2\theta_{k}} + \det( \hat{P}_{k,2}^{\pm}) +
%\det(\hat{P}_{k,3}^{\pm}) + \det(\hat{P}_{k,4}^{\pm}) e^{\mp 2\theta_{k}}}\right] \\
q_{[N],k}^{\pm} &= (-1)^N b\left[
\frac{\det(\hat{P}_{k,1}^{\pm})e^{\pm 2\theta_k}
+\left(\tfrac{\chi_k^{\mp}}{\chi_k^{\pm}}+\tfrac{\chi_k^{\pm}}{\chi_k^{\mp}}\right)\det(\hat{P}_{k,2}^{\pm})
+\det(\hat{P}_{k,4}^{\pm})e^{\mp 2\theta_k}}
{\det(\hat{P}_{k,1}^{\pm})e^{\pm 2\theta_k}
+2\det(\hat{P}_{k,2}^{\pm})
+\det(\hat{P}_{k,4}^{\pm})e^{\mp 2\theta_k}}
\right] \notag \\
%&= (-1)^N b\left[ 1+\frac{\left(\dfrac{\chi_k^{\mp}}{\chi_k^{\pm}}+\dfrac{\chi_k^{\pm}}{\chi_k^{\mp}}-2\right)\det(\hat{P}_{k,2}^{\pm})} {\det(\hat{P}_{k,1}^{\pm})e^{\pm 2\theta_k}
%+2\det(\hat{P}_{k,2}^{\pm}) +\det(\hat{P}_{k,4}^{\pm})e^{\mp 2\theta_k}} \right] \\[8pt]
&= (-1)^N \left[
b+\frac{\lambda_k^2-4b^2}{b} \frac{1}
{\tfrac{\det(\hat{P}_{k,1}^{\pm})}{\det(\hat{P}_{k,2}^{\pm})}e^{\pm 2\theta_k}
+\tfrac{\det(\hat{P}_{k,4}^{\pm})}{\det(\hat{P}_{k,2}^{\pm})}e^{\mp 2\theta_k}+2}
\right] \notag \\
% &= (-1)^N \left[ b+\frac{\lambda_k^2-4b^2}{b} \frac{1}{\lambda_k \tfrac{\Pi_k^{\pm}}{\chi_k^{\mp}} e^{\pm 2\theta_k}
% + \lambda_k \tfrac{1}{\Pi_k^{\pm} \chi_k^{\pm}} e^{\mp 2\theta_k}+2}
% \right] \notag \\
& =
(-1)^N \left[b+\frac{\lambda_k^2-4b^2}{2b- \lambda_k\cosh\big(2\theta_k+\ln c_k\pm\ln \Pi_k^{\pm}\big)}\right], \label{asympexp}
\end{align}
where Eq.~\eref{thetakb} and the relation $c_k d_k=1$ are used, and $\Pi_k^{\pm}$ are defined by
\begin{align}
\Pi_k^{\pm}=\prod_{i=1}^{k-1} \frac{\chi_{k}^{\mp}-\chi_{i}^{\pm}}{\chi_{k}^{\mp}+\chi_{i}^{\pm}}\frac{\chi_{k}^{\pm}+\chi_{i}^{\pm}}{\chi_{k}^{\pm}-\chi_{i}^{\pm}} \prod_{i=k+1}^{N} \frac{\chi_{k}^{\mp}-\chi_{i}^{\mp}}{\chi_{k}^{\mp}+\chi_{i}^{\mp}}\frac{\chi_{k}^{\pm}+\chi_{i}^{\mp}}{\chi_{k}^{\pm}-\chi_{i}^{\mp}}. \label{Pik+-}
\end{align}

Because $\lambda_k  \in \mathbb{\mathbb{\mathbb{R}}}$ and $|\lambda_k| <2|b|$, we have
\begin{align}
|c_k|=1,  \quad \frac{\chi_{k}^{\mp}-\chi_{i}^{\pm}}{\chi_{k}^{\mp}+\chi_{i}^{\pm}}\frac{\chi_{k}^{\pm}+\chi_{i}^{\pm}}{\chi_{k}^{\pm}-\chi_{i}^{\pm}}
> 0\,\, (i<k), \quad   \frac{\chi_{k}^{\mp}-\chi_{i}^{\mp}}{\chi_{k}^{\mp}+\chi_{i}^{\mp}}\frac{\chi_{k}^{\pm}+\chi_{i}^{\mp}}{\chi_{k}^{\pm}-\chi_{i}^{\mp}}
< 0\,\, (i>k), \label{chik+-}
\end{align}
which implies that
\begin{align}
 \ln c_k=\mi \arg(c_k), \quad \ln \Pi_k^{\pm}=\ln|\Pi_k^{\pm}| + \mi\Big(\frac{1-(-1)^{N-k}}{2} \pi\Big).
\end{align}
Thus, following an analysis analogous to case (i) in Section~3,  the asymptotic expressions~\eref{asympexp} are real and regular provided that
\begin{align}
\alpha_{k,I}=\frac{1}{2} \Big[ m - \frac{1-(-1)^{N-k}}{2} \Big] \pi - \frac{1}{2} \arg(c_k) \,\,\, \text{and}\,\,\, \sgn[(-1)^{m+1} b \lambda_{k}] > 0, \quad  m =0\ {\text{or}}\ 1,\label{RegCond1}
\end{align}
and the corresponding asymptotic solitons can be written as
\begin{align}
\label{qjianjin1}
q^{\pm}_{[N],k}=(-1)^N  \Big[b +\frac{\lambda_{k}^2-4b^2}{2 b + (-1)^{m+1} \lambda_{k} \cosh(2\theta_{k,R}\pm\ln|\Pi_k^{\pm}|)} \Big], \quad t\to \pm \infty.
\end{align}
%In addition, condition~\eref{RegCond1} are also necessary   to ensure the regularity of the ordinary $N$-soliton solutions with $ 0 < |\lambda_k|  <|2b| $ ($1\leq k \leq N$).
%When condition~\eref{RegCond1} hold, both $q^+_{[N],k}$ and $q^{-}_{[N],k}$ represent the positive solitons for $(-1)^{N-1} b>0$ and
%negative solitons for $(-1)^{N-1} b<0$  over a nonzero background $(-1)^N b$.

\begin{proposition}[Asymptotics of ordinary $N$th-order solutions]\label{pro42}
Suppose that $\lambda_k  \in \mathbb{\mathbb{\mathbb{R}}} $ for $1\leq k \leq N$  and  $0<|\lambda _1| < |\lambda _2| < \cdots  < |\lambda _N|<2 |b|$.
Then,  along the characteristic line $\mathcal{L}_k: x+\nu_k t =\rm{constant}$ with $\nu_k = 2b^{2} + \lambda_k^{2}$ as $t\to \pm \infty$, the ordinary $N$th-order solutions~\eref{qndet} admit asymptotic solitons $q^{\pm}_{[N],k}$ in the form~\eref{qjianjin1}. When the real and regular condition~\eref{RegCond1} holds for $1\leq k\leq N$, $q^{\pm}_{[N],k}$ represent the positive solitons for $(-1)^{N-1} b>0$ and negative solitons for $(-1)^{N-1} b<0$ on a constant pedestal $(-1)^N b$.
\end{proposition}

\iffalse
\begin{align}
\label{qjianjin}
q^{\pm}_{[N],k}=(-1)^N \left[b+\frac{\xi_k^2-4b^2}{2b- \xi_k\cosh\big(2\theta_k+\ln c_k\pm\ln \Pi_k^{\pm}\big)}\right],
\end{align}

Because $|c_k|=1$, $\frac{\chi_{k}^{\mp}-\chi_{i}^{\pm}}{\chi_{k}^{\mp}+\chi_{i}^{\pm}}\frac{\chi_{k}^{\pm}+\chi_{i}^{\pm}}{\chi_{k}^{\pm}-\chi_{i}^{\pm}}
> 0$ ($i<k$) and $ \frac{\chi_{k}^{\mp}-\chi_{i}^{\mp}}{\chi_{k}^{\mp}+\chi_{i}^{\mp}}\frac{\chi_{k}^{\pm}+\chi_{i}^{\mp}}{\chi_{k}^{\pm}-\chi_{i}^{\mp}}
< 0$ ($i>k$), we have
 \begin{align}
 \ln c_k=\mi \arg(c_k), \quad \ln \Pi_k^{\pm}=\ln|\Pi_k^{\pm}| + \mi\Big(\frac{1-(-1)^{N-k}}{2} \pi\Big).
 \end{align}
Thus, similarly to the analysis of case (ii) in Section 3, we obtain the regularity conditions of the asymptotic expressions~\eref{asympexp} are real and regular provided that condition~\eref{RegCond1} holds, and thus they can be represented in the hyperbolic form as given in~\eref{qjianjin}.
\fi

%Recall that in the limit $\lambda_k \to 0$ for some $1\leq k\leq N$, the corresponding soliton will degenerate to a kink or anti-kink soliton.

Next, we consider the hybrid $N$th-order solutions under the condition ${|\lambda _1|} \to 0$ and $0 < |\lambda _2| < \cdots  < |\lambda _N|< 2|b|$. Using the  limiting procedure similar to case (ii) in Section 3, we present the determinant representation of such hybrid solutions:
\begin{align}
\label{qndet2}
	q[N] = b \frac{\det(\breve{P}^*)}{\det(\breve{P})},
\end{align}
where
\begin{subequations}
\begin{align}
& \breve{P}_{11} = \frac{\mathrm{i}}{4b} e^{2\theta_1} - \frac{1}{\chi_1^+ + \chi_1^+}, \quad  \breve{P}^*_{11} = \frac{\mathrm{i}}{4b} e^{2\theta_1} + \frac{1}{\chi_1^+ + \chi_1^+}, \quad \theta_1 = |b|(x + 2 b^2 t) + \alpha_1,  \\
&  \breve{P}_{1j} = -\frac{1}{\chi_1^+ + \chi_j^-} e^{2\theta_j} - \frac{1}{\chi_1^+ + \chi_j^+}, \quad \breve{P}^*_{1j} = \frac{1}{\chi_1^+ + \chi_j^-} \frac{\chi_j^-}{\chi_1^+} e^{2\theta_j} + \frac{1}{\chi_1^+ + \chi_j^+} \frac{\chi_j^+}{\chi_1^+},\quad (2\leq j\leq N), \\
&  \breve{P}_{i1} = -\frac{1}{\chi_i^- + \chi_1^+} e^{2\theta_i} - \frac{1}{\chi_i^+ + \chi_1^+}, \quad \breve{P}^*_{i1} = \frac{1}{\chi_i^- + \chi_1^+}\frac{\chi_1^+}{\chi_i^-} e^{2\theta_i} + \frac{1}{\chi_i^+ + \chi_1^+}\frac{\chi_1^+}{\chi_i^+}, \quad (2\leq i\leq N), \\
& \breve{P}_{ij} =\hat{P}_{ij}, \quad  \breve{P}^*_{ij} =\hat{P}^*_{ij} , \quad  (2 \leq i,j \leq N).
\end{align}
\end{subequations}

\begin{proposition}[Dominant exponentials of hybrid $N$th-order solutions]
\label{pro44}
% we have the following dominant behaviors for $ \det{(\breve{P})} $ and $ \det{(\breve{P}^{*})} $ in Eq.~\eref{qndet2}   as $t\to \pm \infty$:

Suppose that $\lambda_k \in \mathbb{R}$ for $1\leq k\leq N$ and $0=|\lambda _1| < |\lambda _2| < \cdots  < |\lambda _N|<2|b|$. Then, along the characteristic lines $\mathcal{L}_k: x+\nu_k t =\rm{constant}$ as $t\to\pm\infty$,  $ \det{(\breve{P})} $ and $ \det{(\breve{P}^{*})} $ in Eq.~\eref{qndet2} possess the following dominant behaviors:

(i) When $k=1$, we have
\begin{subequations}
\label{k1}
\begin{align}
& \det{(\breve{P})} \sim  (-1)^N \exp \bigg[2\bigg(\sum\limits_{i=2}^{N} \theta_{i} \pm \sum\limits_{i=2}^{N} \theta_{i}\bigg)\bigg]\det{(\breve{P}^{\pm}_1)}, \quad t\to \pm \infty, \label{k1a} \\
& \det{(\breve{P}^*)} \sim   \exp \bigg[2\bigg(\sum\limits_{i=2}^{N} \theta_{i} \pm \sum\limits_{i=2}^{N} \theta_{i}\bigg)\bigg] \det{(\breve{P}^{*\pm}_1)},
\quad\quad\,\,\,\,\,  t\to \pm \infty, \label{k1b}
\end{align}
\end{subequations}
with
\begin{subequations}
\label{k11}
\begin{align}
& \det( \breve{P}_{1}^\pm) =\begin{vmatrix}
		 -\frac{\mathrm{i}}{4b} e^{2\theta_1} + \frac{1}{\chi_1^+ + \chi_1^+}  &
		\Big(\frac{1}{\chi_1^+ + \chi_j^\mp} \Big)_{i=1, \atop 2 \leq j \leq N}  \\
		\Big(\frac{1}{\chi_i^\mp + \chi_1^+} \Big)_{2\leq i \leq N, \atop j=1}  &	
		\Big(\frac{1}{\chi_i^\mp + \chi_j^\mp} \Big)_{2 \leq i \leq N, \atop 2 \leq j \leq N}
	\end{vmatrix} , \\
& \det(\breve{P}_{1}^{*\pm}) = \begin{vmatrix}
		\frac{\mathrm{i}}{4b} e^{2\theta_1} + \frac{1}{\chi_1^+ + \chi_1^+}    &
		\Big(\frac{1}{\chi_1^+ + \chi_j^\mp}\frac{\chi_j^\mp}{\chi_1^+}\Big)_{i=1, \atop 2 \leq j \leq N}  \\
		\Big(\frac{1}{\chi_i^\mp + \chi_1^+}\frac{\chi_1^+}{\chi_i^\mp} \Big)_{2\leq i \leq N, \atop j=1}  &	
		\Big(\frac{1}{\chi_i^\mp + \chi_j^\mp}\frac{\chi_j^\mp}{\chi_i^\mp} \Big)_{2 \leq i \leq N, \atop 2 \leq j \leq N}
\end{vmatrix}.
\end{align}
\end{subequations}

%As $t \pm \infty$, the asymptotic behaviors of $ \det{(\breve{P})} $ and $ \det{(\breve{P}^{*})} $  are given by
(ii) When $2\leq k\leq N $, we have
\begin{subequations}
\begin{align}
 \det{(\breve{P})} \sim & (-1)^N \exp \bigg[2\bigg(\sum\limits_{i=1}^{N} \theta_{i} - \sum\limits_{i=1}^{k-1} \theta_{i} + \sum\limits_{i=k+1}^{N} \theta_{i}\bigg)\bigg] \notag \\
&\times \big[\det(\breve{P}_{k,1}^{+}) \, e^{2\theta_{k}} + \det(\breve{P}_{k,2}^{+}) + \det(\breve{P}_{k,3}^{+}) + \det(\breve{P}_{k,4}^{+})
\, e^{- 2\theta_{k}}\big], \quad t\to +\infty, \label{k21a}	\\
 \det{(\breve{P}^*)} \sim & \exp\bigg[2\bigg(\sum\limits_{i=1}^{N} \theta_{i} - \sum \limits_{i=1}^{k-1} \theta_{i} + \sum\limits_{i=k+1}^{N} \theta_{i}\bigg)\bigg] \notag \\
& \times \big[\det(\breve{P}_{k,1}^{*+}) \, e^{ 2\theta_{k}} + \det(\breve{P}_{k,2}^{*+}) + \det(\breve{P}_{k,3}^{*+}) + \det(\breve{P}_{k,4}^{*+}) \, e^{- 2 \theta_{k}} \big], \quad t\to +\infty,  \label{k21b}
\end{align}
\end{subequations}
and
\begin{subequations}
\begin{align}
 \det{(\breve{P})} \sim & (-1)^{N+1} \frac{\mathrm{i}}{4b} \exp \bigg[2\bigg(\theta_1 + \sum\limits_{i=2}^{N} \theta_{i} + \sum\limits_{i=2}^{k-1} \theta_{i} - \sum\limits_{i=k+1}^{N} \theta_{i}\bigg)\bigg] \notag \\
		&\times \big[\det(\breve{P}_{k,1}^{-}) \, e^{-2\theta_{k}} + \det(\breve{P}_{k,2}^{-}) + \det(\breve{P}_{k,3}^{-}) + \det(\breve{P}_{k,4}^{-}) \, e^{2\theta_{k}}\big], \quad t \to -\infty, \label{k21c} \\
\det{(\breve{P}^*)} \sim & \frac{\mathrm{i}}{4b} \exp\bigg[2\bigg(\theta_1+\sum\limits_{i=2}^{N} \theta_{i} + \sum \limits_{i=2}^{k-1} \theta_{i} - \sum\limits_{i=k+1}^{N} \theta_{i}\bigg)\bigg] \notag \\
		&\times \big[\det(\breve{P}_{k,1}^{*-}) \, e^{- 2\theta_{k}} + \det(\breve{P}_{k,2}^{*-}) + \det(\breve{P}_{k,3}^{*-}) + \det(\breve{P}_{k,4}^{*-}) \, e^{2 \theta_{k}} \big], \quad t \to -\infty, \label{k21d}
\end{align}
\end{subequations}
with
\begin{subequations}
\begin{align}
&  \det(\breve{P}_{k,l}^+)=\det(\hat{P}_{k,l}^+), \quad \det(\breve{P}_{k,l}^{*+})=\det(\hat{P}_{k,l}^{*+}), \quad (1\leq l\leq 4), \\
& \det(\breve{P}_{k,l}^{-}) = M_{11}(\hat{P}_{k,l}^{-}), \quad \det(\breve{P}_{k,l}^{*-}) = M_{11}(\hat{P}_{k,l}^{*-}), \quad (1\leq l\leq 4), \label{M11}
\end{align}
\end{subequations}
where $\det(\hat{P}_{k,l}^+)$ and $\det(\hat{P}_{k,l}^{*+})$ $(1\leq l\leq 4)$ are defined in Eqs.~\eref{Pk1-4} and~\eref{PXk1-4}, $M_{11}(\hat{P}_{k,l}^{-})$ and $M_{11}(\hat{P}_{k,l}^{*-})$ are the minors of $\hat{P}_{k,l}^{-}$ and $\hat{P}_{k,l}^{*-}$ obtained by deleting their first row and first column, respectively.

\end{proposition}

When  $ k=1$, based on  Eqs.~\eref{k1a} and~\eref{k1b}, we obtain the asymptotic expressions of Eq.~\eref{qndet2} along the characteristic line $\mathcal{L}_1$ as $t\to\pm \infty$:
\begin{align}
q_{[N],1}^{\pm}&%=(-1)^N b \frac{\det(\breve{P}_1^{*\pm})}{\det(\breve{P}_1^{\pm})}
=(-1)^N b \left[ \frac{\frac{(\Xi_1^{\pm})^2}{\chi_{1}^+ + \chi_{1}^+}
+ \frac{\mi}{4b}e^{2\theta_1}}{\frac{(\Xi_1^{\pm})^2}{\chi_{1}^+ + \chi_{1}^+}
- \frac{\mi}{4b}e^{2\theta_1}} \right]
=(-1)^N b \left[ \frac{-(\Xi_1^{\pm})^2+\sgn(b)e^{2\theta_1}}{-(\Xi_1^{\pm})^2-\sgn(b)e^{2\theta_1}} \right] \notag \\
%&=(-1)^{N-1} b \left[\frac{-|\Xi_1^{\pm}|^2+\sgn(b(\Xi_1^{\pm})^2)e^{2\theta_1}}{|\Xi_1^{\pm}|^2 + \sgn(b(\Xi_1^{\pm})^2)e^{2\theta_1}} \right] \notag \\
%	&=(-1)^N b \begin{cases}
%		\tanh(\theta_1-\ln|\Xi_1^{\pm}|), \quad b (\Xi_1^{\pm})^2 > 0,\\
%		\coth(\theta_1-\ln|\Xi_1^{\pm}|), \quad b (\Xi_1^{\pm})^2 < 0,
%	\end{cases} \notag \\
& =(-1)^{N-1} b \tanh \left[ \theta_1-\ln|\Xi_1^{\pm}|+\mi \left(\frac{1-\sgn(b(\Xi_1^{\pm})^2)}{4}\pi\right) \right], \label{qk1a}
\end{align}
%where $\chi_1^{+}+\chi_1^{+}=4\mathrm{i}|b|$ at $\lam_1=0$ is used.
where
\begin{align}
\Xi_1^\pm = \prod_{i=2}^{N} \frac{\chi_1^+ - \chi_{i}^{\mp}}{\chi_1^+ + \chi_{i}^{\mp}}.  \label{Xi1}
\end{align}
Moreover, it follows from
$(\Xi_1^{\pm})^2= \prod_{i=2}^{N}\big[ -(8b^2-\lambda_i^2)\mp 4|b|\sqrt{4b^2-\lambda_i^2} \big]/\lambda_i^2$ that $\sgn[b(\Xi_1^{\pm})^2]=(-1)^{N-1} \sgn(b)$. That is to say, the asymptotic expressions~\eref{qk1a} are real and regular when the following condition holds
\begin{align}
\label{RegCond2}
\alpha_{1,I}=m\pi-\frac{1-(-1)^{N-1}\operatorname{sgn}(b)}{4}\pi, \quad m =0\ {\text{or}}\ 1,
\end{align}
and thus the asymptotic kink/anti-kink can be represented as
\begin{align} \label{qk1}
	q_{[N],1}^{\pm} = (-1)^{N-1} b \tanh \left( \theta_{1,R} - \ln|\Xi_1^\pm| \right),\quad
t\to \pm\infty.
\end{align}

When $2\leq k\leq N $, based on Eqs.~\eref{k21a}--\eref{k21d} and Lemmas~\ref{Lemma:a2} and~\ref{Lemma:a3}, we can follow the derivation process in Eq.~\eref{asympexp} to obtain the asymptotic expressions in the characteristic lines $\mathcal{L}_k$:
\begin{align}
\label{qjianjin2}
q^{\pm}_{[N],k}= \pm (-1)^N \left[b+\frac{\lambda_k^2-4b^2}{2b- \lambda_k\cosh\big(2\theta_k+\ln c_k\pm\ln \Xi_k^{\pm}\big)}\right],  \quad
t\to \pm\infty,
\end{align}
where
\begin{subequations}
\begin{align}
%& \Xi_k^+ = \Pi_k^+, \qquad \Xi_k^{-}= \mathcal{R}_k \Pi_k^- , \quad \mathcal{R}_k = \frac{|b|-\beta_{k}}{|b|+\beta_{k}}. \\
	& \Xi_k^+ = \prod_{i=1}^{k-1} \frac{\chi_{k}^{-}-\chi_{i}^{+}}{\chi_{k}^{-}+\chi_{i}^{+}}\frac{\chi_{k}^{+}+\chi_{i}^{+}}{\chi_{k}^{+}-\chi_{i}^{+}} \prod_{i=k+1}^{N} \frac{\chi_{k}^{-}-\chi_{i}^{-}}{\chi_{k}^{-}+\chi_{i}^{-}}\frac{\chi_{k}^{+}+\chi_{i}^{-}}{\chi_{k}^{+}-\chi_{i}^{-}},  \label{Xika} \\
		& \Xi_k^{-}=\prod_{i=2}^{k-1} \frac{\chi_{k}^{+}-\chi_{i}^{-}}{\chi_{k}^{+}+\chi_{i}^{-}}\frac{\chi_{k}^{-}+\chi_{i}^{-}}{\chi_{k}^{-}-\chi_{i}^{-}} \prod_{i=k+1}^{N} \frac{\chi_{k}^{+}-\chi_{i}^{+}}{\chi_{k}^{+}+\chi_{i}^{+}}\frac{\chi_{k}^{-}+\chi_{i}^{+}}{\chi_{k}^{-}-\chi_{i}^{+}}. \label{Xikb}
\end{align}\label{Xik}
\end{subequations}
\iffalse
\begin{align}
|c_k|=1, \quad \frac{\chi_{k}^{\mp}-\chi_{i}^{\pm}}{\chi_{k}^{\mp}+\chi_{i}^{\pm}}\frac{\chi_{k}^{\pm}+\chi_{i}^{\pm}}{\chi_{k}^{\pm}-\chi_{i}^{\pm}}
> 0\,\, (i<k), \quad  \frac{\chi_{k}^{\mp}-\chi_{i}^{\mp}}{\chi_{k}^{\mp}+\chi_{i}^{\mp}}\frac{\chi_{k}^{\pm}+\chi_{i}^{\mp}}{\chi_{k}^{\pm}-\chi_{i}^{\mp}}
< 0\,\, (i>k),
\end{align}
\fi
Again, using the relations in Eq.~\eref{chik+-}, we have
 \begin{align}
 \ln c_k=\mi \arg(c_k), \quad \ln \Xi_k^{\pm}=\ln|\Xi_k^{\pm}| + \mi\Big(\frac{1-(-1)^{N-k}}{2} \pi\Big).
 \end{align}
Thus,  the asymptotic expressions~\eref{qjianjin2} can be rewritten as
%\begin{align}
%& \alpha_{k,I}=\frac{1}{2} \Big[ m - \frac{1-(-1)^{N-k}}{2} \Big] \pi - \frac{1}{2} \arg(c_k) \,\,\, \text{and}\,\,\, \sgn[(-1)^{m+1} b \xi_{k}] > 0, \quad  m \in \mathbb{Z},\label{RegCond3}
%\end{align}
\begin{align}
\label{qjianjin3}
q^{\pm}_{[N],k}=\pm(-1)^N  \Big[b +\frac{\lambda_{k}^2-4b^2}{2 b + (-1)^{m+1} \lambda_{k} \cosh(2\theta_{k,R}\pm\ln|\Xi_k^{\pm}|)} \Big], \quad t\to \pm \infty,
\end{align}
which are real and regular under the same condition~\eref{RegCond1},

\begin{proposition}[Asymptotics of hybrid $N$th-order solutions]\label{pro45}
Suppose that $\lambda_k\in \mathbb{R}$ for $1\leq k\leq N$ and $0=|\lambda _1| < |\lambda _2| < \cdots  < |\lambda _N|<2|b|$.
Then, along the characteristic lines $\mathcal{L}_k: x+\nu_k t =\rm{constant}$ with $\nu_k = 2b^{2} + \lambda_k^{2}$ as $t\to \pm \infty$, we have the asymptotics of hybrid $N$th-order solutions~\eref{qndet2}  as follows:

(i) When $k=1$, the asymptotic kinks/anti-kinks are given by Eq.~\eref{qk1}. Under the real and regular condition~\eref{RegCond2},
$q_{[N],1}^{\pm}$ represent a kink when $(-1)^{N-1}b>0$ and an anti-kink when $(-1)^{N-1}b<0$, respectively.

(ii) When $2\leq k\leq N $, the asymptotic solitons are given by Eq.~\eref{qjianjin2}.
%Since the asymptotic expressions have opposite signs as $t\to \pm \infty$,
Under the real and regular condition~\eref{RegCond1}, $(q^+_{[N],k}, q^-_{[N],k})$ represent one positive-negative soliton pair in the presence of a kink when $(-1)^{N-1} b>0$, and one negative-positive soliton pair in the presence of an anti-kink when $(-1)^{N-1} b<0$.

%over a nonzero background $(-1)^N b$ (or $(-1)^{N-1} b$).

\end{proposition}

\section{$N$-Soliton Collision Dynamics on the Nonzero Backgrounds}
\label{Sec5}

Based on the obtained asymptotic expressions, this section will discuss the dynamical properties of the ordinary and hybrid $N$th-order solutions. Meanwhile, we will demonstrate different soliton collision scenarios by numerically constructing the exact solutions via  the iterative DT algorithm~\cite{Gelash2018}.

%the collision dynamics of positive/negative-soliton ensembles on a constant pedestal and  along a kink/anti-kink.

\begin{figure}[H]
	\centering
	\subfigure[]{\label{mdz}
		\includegraphics[width=2.6in]{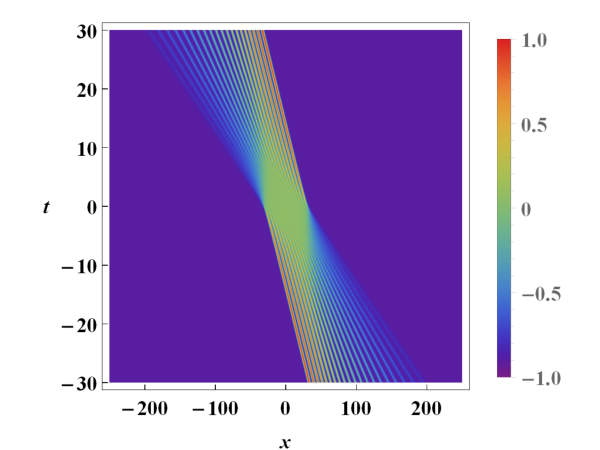}}\\[2mm]
	\subfigure[]{\label{skz}
		\includegraphics[width=0.3\linewidth]{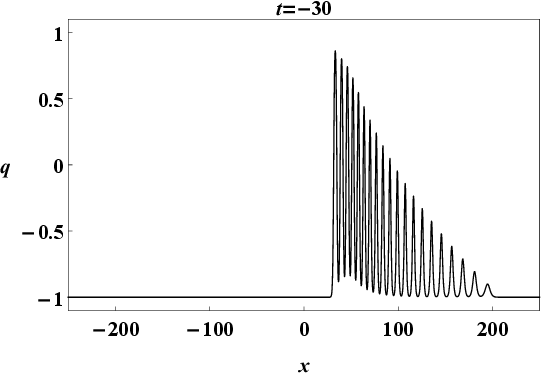}\hspace{2mm}
		\includegraphics[width=0.3\linewidth]{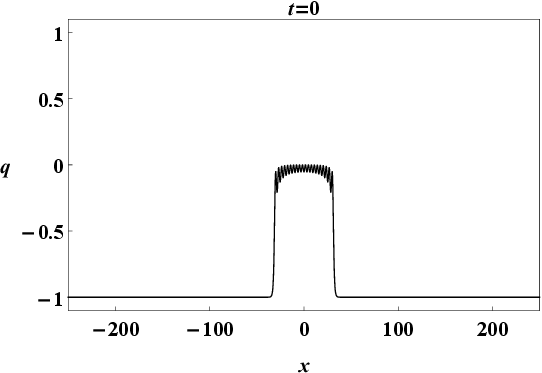}\hspace{2mm}
		\includegraphics[width=0.3\linewidth]{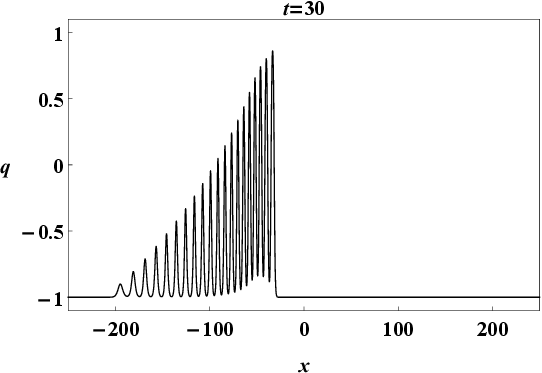}}
	\caption{\small
		(a) Spatial-temporal diagram for the collisions of 20 positive solitons on the constant pedestal $(-1)^N b=-1$.
		(b) Distributions of 20 positive solitons at different instants.}
	\label{z}
\end{figure}

\begin{figure}[H]
	\centering
	\subfigure[]{\label{mdf}
		\includegraphics[width=2.6in]{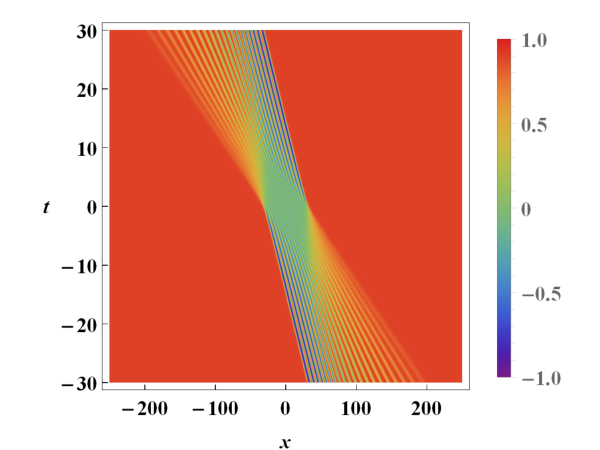}}\\[2mm]
	\subfigure[]{\label{skf}
		\includegraphics[width=0.3\linewidth]{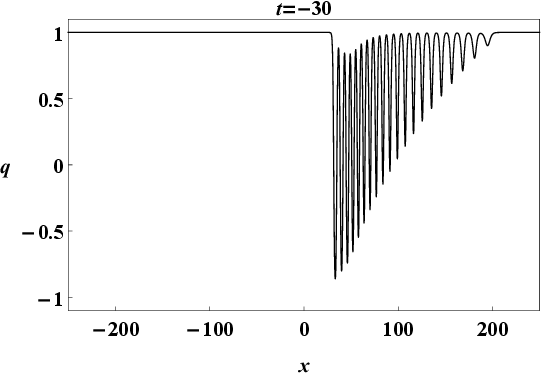}\hspace{2mm}
		\includegraphics[width=0.3\linewidth]{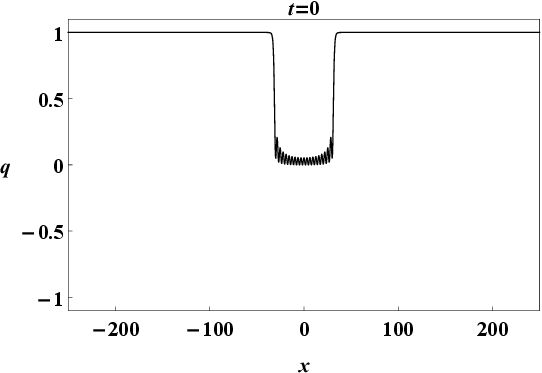}\hspace{2mm}
		\includegraphics[width=0.3\linewidth]{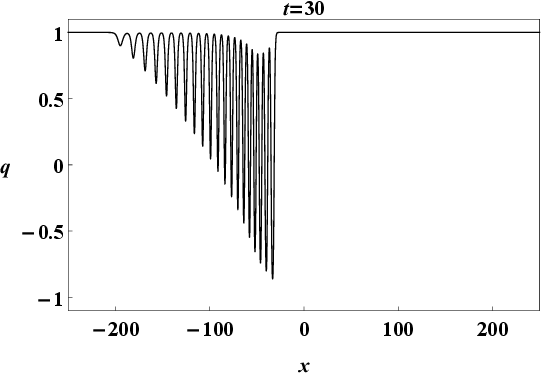}}
\caption{\small
(a) Spatial-temporal diagram for the collisions of 20 negative solitons on the constant pedestal $(-1)^N b=1$.
(b) Distributions of 20 negative solitons at different instants.}
	\label{f}	
\end{figure}

With the real and regular condition~\eref{RegCond1}, the ordinary $N$th-order solutions in Eq.~\eref{qndet} can describe the elastic collisions among solitons with the same polarity. Specifically,  $(-1)^{N-1} b > 0 $
corresponds to the interactions among positive solitons, while $(-1)^{N-1} b < 0$ corresponds to the interactions among negative solitons.
To illustrate, Figs.~\ref{z} and~\ref{f}, respectively, present the collisions among 20 positive solitons and 20 negative solitons on the constant pedestals by setting
\begin{align}
	\label{lamgrid}
	\lambda_k=0.1+\frac{1.8}{19}(k-1),\quad 1\leq k\leq 20.
\end{align}
Initially, all solitons are arranged from right to left with amplitudes increasing in magnitude. During the collision process, the solitons with smaller amplitudes sequentially overtake larger ones. After collision, the spatial sequence of the soliton train is reversed, that is, the solitons are ordered from right to left with amplitudes decreasing in magnitude.

\begin{figure}[H]
	\centering
	\subfigure[]{
		\includegraphics[width=2.6in]{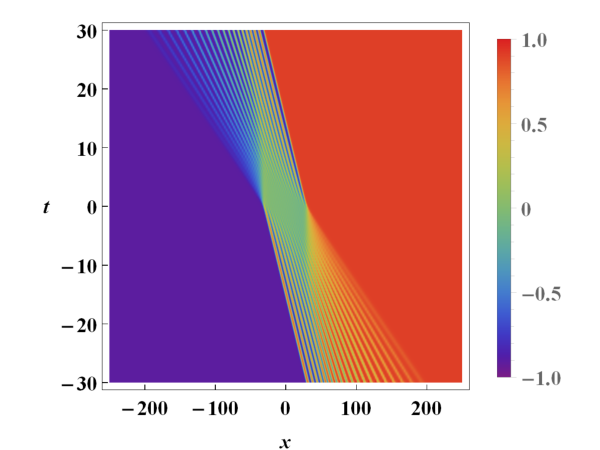}}\\[2mm]
    \subfigure[]{
	\includegraphics[width=0.3\linewidth]{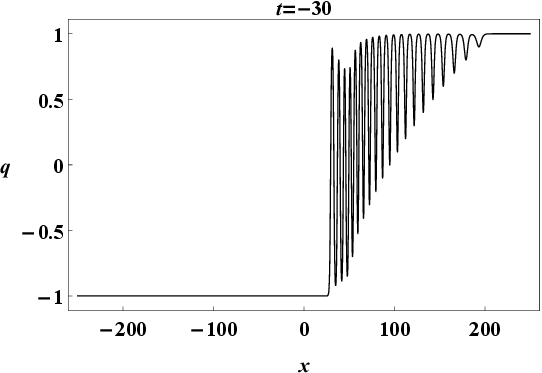}\hspace{2mm}
	\includegraphics[width=0.3\linewidth]{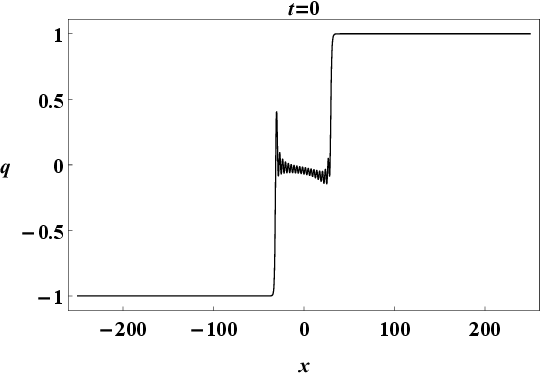}\hspace{2mm}
	\includegraphics[width=0.3\linewidth]{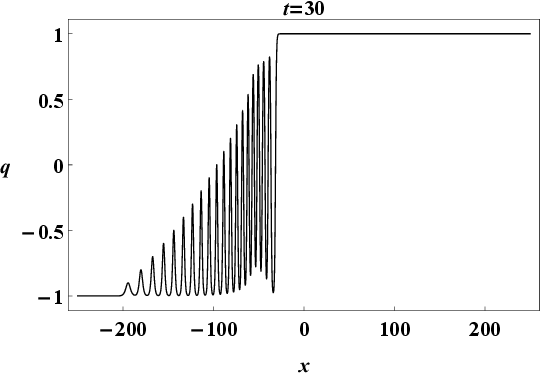}}
	\caption{\small
		(a) Spatial-temporal diagram for the collisions of $19$ ordinary solitons in the presence of one kink  with $b=-1$.
		(b) Distributions of  19 ordinary solitons and one kink at different instants.}
\label{kmd}
\end{figure}

\begin{figure}[H]
	\centering
	\subfigure[]{
		\includegraphics[width=2.6in]{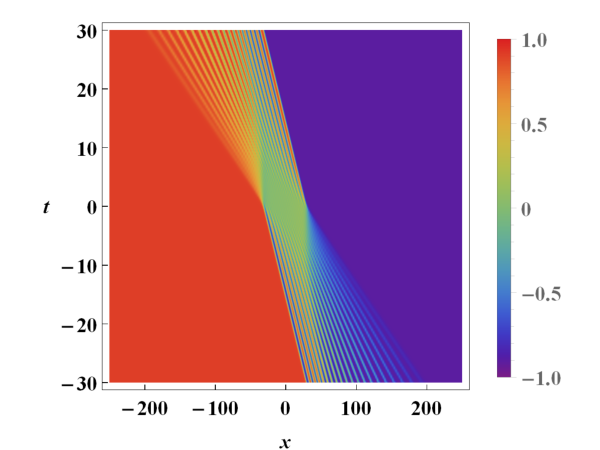}}\\[2mm]
	\subfigure[]{
		\includegraphics[width=0.3\linewidth]{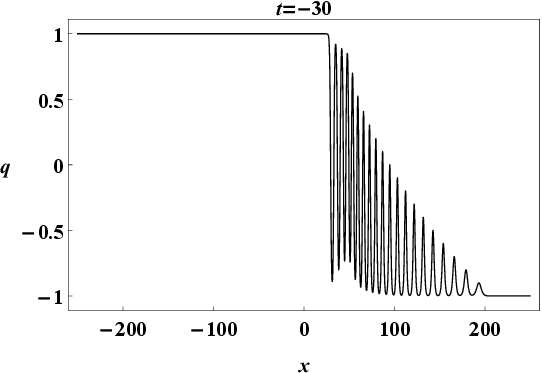}\hspace{2mm}
		\includegraphics[width=0.3\linewidth]{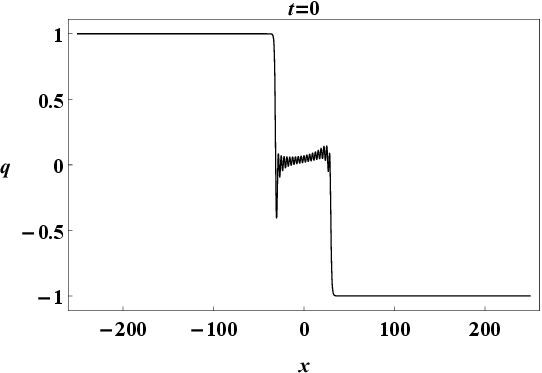}\hspace{2mm}
		\includegraphics[width=0.3\linewidth]{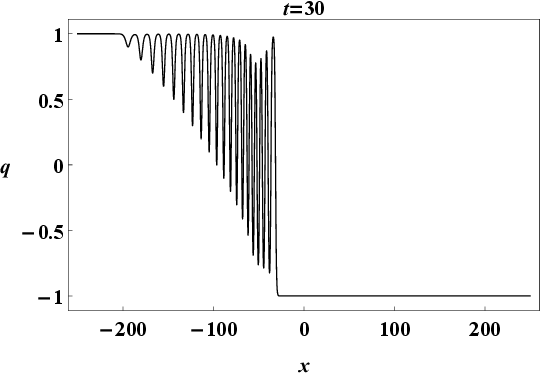}}
	\caption{\small
		(a) Spatial-temporal diagram for the collisions of $19$ ordinary solitons in the presence of one anti-kink with $b=1$.
		(b) Distributions of  19 ordinary solitons and one anti-kink at different instants. }
\label{akmd}
\end{figure}

In the limiting case  $\lambda_1 \to 0$, the corresponding soliton will reduce to a kink or an anti-kink, whereas the remaining solitons keep the ordinary form. Since the kink/anti-kink carries a phase difference of $\pi$ as $x \to \pm\infty$, the other solitons undergo the polarity reversal  upon interaction with it. For example, by selecting
\begin{align}
	\label{lamgridhyb}
	\lambda_1=0,\quad  \lambda_k=0.1(k-1),\quad 2\leq k\leq 20.
\end{align}
Figs.~\ref{kmd} and~\ref{akmd} demonstrate that when a train of positive/negative solitons moves along one kink/anti-kink,
the ordinary solitons are enclosed by the kink/anti-kink  and their polarities are reversed after collision. Nevertheless, the  velocities and amplitudes of these solitons are preserved before and after the collision, indicating that the  collisions among ordinary  solitons are still elastic in the presence of a kink/anti-kink.

%Similarly, based on the above asymptotic expressions in Eq.~\eref{qk1}, we can determine the soliton velocity $v_k$ and amplitude $ A_k $ as follows:
%(i)$k=1$:
%\begin{align}
%	v_1=-2b^2,\quad A_1=|2b|.
%\end{align}
%(ii)$2 \le k \le N$: The case is the same as that of the ordinary $N$-soliton solutions.

\iffalse

the soliton with $\lambda_1=0$ plays a distinguished role. As $\xi_1\to0$ it attains the largest amplitude of the whole train, $A_1=|2b|$, and the smallest propagation speed, $v_1=-2b^2$, and it degenerates into a kink or an anti-kink soliton, while the remaining 19 solitons keep the ordinary form. In contrast to the ordinary 20-soliton collision, in Figs.~\ref{ksk} and~\ref{aksk} both the background and the polarities change after the collision; after the collision the spatial order of the 19 ordinary solitons is reversed and their polarities are reversed as well, yet they are still enclosed by the kink soliton. Moreover, as Figs.~\ref{kmd} and~\ref{akmd} show, the velocities and amplitudes of the 19 ordinary
solitons and of the kink soliton remain unchanged before and after the collision, and
the reversal of the soliton polarity does not imply a reversal of the propagation
direction.
\fi

%Another notable feature is the position shifts induced by soliton collisions.

\begin{figure}[H]
\centering
%\subfigure[]{\label{position1}
%		\includegraphics[width=2.6in]{position1}}\hspace{14mm}
\subfigure[]{\label{position1}
		\includegraphics[width=2.6in]{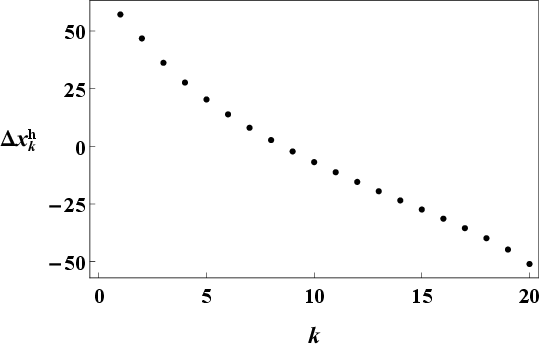}}\hspace{1cm}
\subfigure[]{\label{position2}
\includegraphics[width=2.6in]{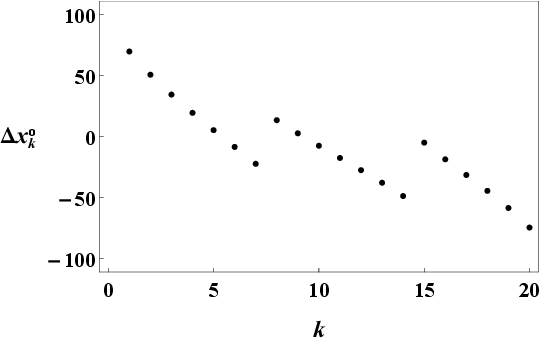}} \caption{\small (a)
%Position shifts for the 20 colliding solitons of the ordinary solution in Figs.~\ref{z}--\ref{f}.
Position shifts of  $19$  solitons and one kink/anti-kink of the hybrid solutions in Figs.~\ref{kmd} and~\ref{akmd}.
(b) Position shifts of 20 solitons of the ordinary solution with $\lambda_k=0.01+0.02(k-1)$ for $1\leq k\leq 7$, $\lambda_k=0.95+0.02(k-8)$ for $8\leq k\leq14$, and $\lambda_k=1.89+0.02(k-15)$ for $15\leq k\leq 20$. }
\end{figure}

Furthermore, based on the asymptotic expressions in Eqs.~\eref{qjianjin1},~\eref{qk1} and~\eref{qjianjin3}, we have the formulas for the position shifts
induced by soliton collisions:
\begin{subequations}
\begin{align}
%&	\Delta x_k^{o} = \frac{1}{\beta_{k}} \bigg(\sum_{i=k+1}^{N} \ln\Big(\frac{\beta_{k}+\beta_{i}}{\beta_{k}-\beta_{i}}\Big)
%		- \sum_{i=1}^{k-1} \ln\Big(\frac{\beta_{i}+\beta_{k}}{\beta_{i}-\beta_{k}}\bigg)\Big), \quad 1\leq k \leq N, \label{xposition1}\\
	&	\Delta x_k^{\rm{o}} = \frac{1}{\beta_{k}}\ln \left( \prod_{i=1}^{k-1} \frac{\beta_{i}-\beta_{k}}{\beta_{i}+\beta_{k}} \cdot \prod_{i=k+1}^{N}\frac{\beta_{k}+\beta_{i}}{\beta_{k}-\beta_{i}}
		\right), \quad 1\leq k \leq N, \label{xposition1} \\
%	& 	\Delta x_1^{l} =\frac{1}{|b|} \sum_{i=2}^{N} \ln\Big(\frac{|b|+\beta_{i}}{|b|-\beta_{i}}\Big),\quad
%		\Delta x_k^{l} = \Delta x_k^{\mathrm{o}} + \frac{1}{2\beta_{k}} \ln \Big(\frac{|b|+\beta_{k}}{|b|-\beta_{k}}\Big),\quad 2 \leq k \leq N, \\
& 	\Delta x_1^{\rm{h}} =\frac{1}{|b|} \ln\left( \prod_{i=2}^{N} \frac{|b|+\beta_{i}}{|b|-\beta_{i}}\right), \label{xposition2a}\\
& \Delta x_k^{\rm{h}} = \frac{1}{\beta_{k}}\ln \left( \prod_{i=2}^{k-1} \frac{\beta_{i}-\beta_{k}}{\beta_{i}+\beta_{k}} \cdot \prod_{i=k+1}^{N}\frac{\beta_{k}+\beta_{i}}{\beta_{k}-\beta_{i}}
		\right) - \frac{1}{2\beta_{k}} \ln \Big(\frac{|b|+\beta_{k}}{|b|-\beta_{k}}\Big),\quad 2 \leq k \leq N,
\label{xposition2b}
	\end{align}
\end{subequations}
where ``o'' and ``h'' correspond to the $k$th soliton in the ordinary and hybrid $N$th-order solutions, respectively.
Eq.~\eref{xposition1} takes the classical position-shift form of the $N$-soliton solutions of the KdV equation.
In view of the equivalent transformation between Eqs.~\eref{mKdV} and~\eref{Gardner1}, Eq.~\eref{xposition1} also yields the position-shift formula of the $N$-soliton solutions to the Gardner equation on the zero background.  The second term in Eq.~\eref{xposition2b} suggests that the position shift due to the collision of the $k$th soliton with a kink/anti-kink is half that arising from its collision with an ordinary soliton.  In fact, since the ordinary soliton can be represented as the combination of a kink and an anti-kink (see Eq.~\eref{Combform}),  the position shift of $k$th soliton upon collision with another soliton can be obtained  by letting the $k$th soliton pass sequentially through the kink and anti-kink.
Fig.~\ref{position1} displays the position shifts of the solitons and kink/anti-kink experienced during the collisions for the  hybrid solutions shown in Figs.~\ref{kmd} and~\ref{akmd}. As the spectral parameters are chosen according to the arithmetic progression in Eq.~\eref{lamgridhyb}, the collision-induced position shifts exhibit a monotonically decreasing behavior. However, if the spectral parameters are not chosen in this way, the position shifts no longer display a monotonic variation, as shown in Fig.~\ref{position2}.

\section{Concluding Remarks}

In this work, we established the $N$-fold binary DT for the defocusing mKdV equation and provided a complete proof on the form invariance of
its Lax pair. Starting from a nonzero vacuum seed $b$, we constructed the ordinary and hybrid $N$th-order solutions (see Eqs.~\eref{qndet} and~\eref{qndet2}), which can describe the multi-soliton interactions on a constant pedestal and along a kink/anti-kink, respectively.  We point that those solutions can be mapped to the solutions of the Gardner equation~\eref{Gardner1} on the zero background through the transformation \(u(x,t)=q(x,t)-b\). Then, based on the determinant structure of $N$th-order solutions,
we carried out a rigorous asymptotic analysis for the ordinary and hybrid $N$th-order solutions,
and obtained the explicit expressions of asymptotic solitons as $t \to \pm \infty$.  Meanwhile,
we derived the parametric conditions for real and regular asymptotic solitons, which depend on the order and free parameters of the solutions
as well as the sign of background. %By plotting the solutions under different parameter settings,
%We conjecture that those conditions (see Eqs.~\eref{RegCond1} and~\eref{RegCond2}) are  sufficient for the ordinary and hybrid $N$th-order solutions to be real and regular for all $x,t\in\mathbb{R}$, but a rigorous proof of this sufficiency is left for future work.

On the other hand, we characterized the $N$-soliton collision dynamics on the nonzero backgrounds through the information of asymptotic solitons. It was found that the soliton polarities are determined by the solution order $N$ and the sign of background together, and that the soliton velocities are negative (leftward) with their magnitudes inversely related to amplitudes. Particularly for the hybrid $N$th-order solutions, we showed that the asymptotic solitons in the limits have opposite signs, which accounts for the polarity reversal of a soliton train upon interaction with one kink/anti-kink; and that the position shift induced by the collision of a soliton with the kink/anti-kink is one half of that caused by its collision with another soliton. Moreover, by numerically constructing the exact $N$-soliton solutions via the iterative DT algorithm, we demonstrated the collision scenarios within positive- and negative-soliton ensembles as well as the collisions of these ensembles in the presence of one kink/anti-kink. Our results may be used to further explore the dynamica and statistical properties of dense SGs within the defocusing mKdV or Gardner framework.

%In addition, the collision-induced position shifts may be valuable for the phenomenological derivation of  kinetic equations for SGs .

\section*{Data availability statement}

This work does not contain any experimental data. All the mathematical results are in analytic form and are reproducible.

\section*{Conflict of Interest}

The authors declare no conflict of interest.

%\section*{Acknowledgments}
%We express our sincere thanks to Professor Min Li from North China Electric Power University for valuable comments and suggestions.

\section*{Funding}
This work was supported by the Beijing Natural Science Foundation (Grant No. 1252016), and by the National Natural Science Foundation of China (Grant No. 12475003).  AS acknowledges the support from the Basic Research Program at HSE University, research project HSE-BR-2025-81 (relation of the findings to the Gardner equation).

\appendix

\renewcommand{\thesection}{Appendix \Alph{section}}

\section{Proof of Theorem~\ref{Thm2}}

\renewcommand{\theequation}{A.\arabic{equation}}
\setcounter{equation}{0}
\label{AppendixA}

%It is equivalent to verify that $\phi[N]$ and $Q[N]$ satisfy the Lax pair~\eref{LaxpairmKdV}.
First, differentiating $\phi[N]$ with respect to $x$ and $t$ respectively yields the following equations:
\begin{subequations}
\begin{align}
&\phi[N]_x
=\phi_x - \Phi_x P^{-1}\Omega + \Phi P^{-1} P_x P^{-1} \Omega  - \Phi P^{-1}\Omega_x,\label{theorm4.2_1a} \\
&\phi[N]_t
=\phi_t - \Phi_t P^{-1}\Omega + \Phi P^{-1} P_t P^{-1} \Omega  - \Phi P^{-1}\Omega_t. \label{theorm4.2_1b}
\end{align}
\end{subequations}
Given that $\phi_i$ ($1\leq i\leq N$) are the solutions of Eq.~\eref{LaxpairmKdV} at $\lambda = \lambda_i$, we have
\begin{subequations}
\label{DerRelations}
\begin{align}
&\Phi_x = \frac{\mi}{2}  \delta_3 \Phi \Lambda + \mi  \delta_3 Q \Phi,\quad P_x = \Phi^\mathrm{T} \delta_3 \Phi,\quad \Omega_x=\Phi^\mathrm{T} \delta_3 \phi,  \label{DerRelationa} \\
&\Phi_t = \frac{\mi}{2}  \delta_3 \Phi \Lambda^3  + \mi  \delta_3 Q \Phi \Lambda^2 + \mi  \delta_3 Q^2 \Phi \Lambda + Q_x \Phi \Lambda + 2\mi  \delta_3 Q^3 \Phi - \mi  \delta_3 Q_{xx} \Phi,\\
&P_t = (\Phi^\mathrm{T} \delta_3 \Phi \Lambda^2 - \Lambda \Phi^\mathrm{T} \delta_3 \Phi \Lambda + \Lambda^2 \Phi^\mathrm{T} \delta_{3} \Phi) + 2(\Phi^\mathrm{T} \delta_3 Q \Phi \Lambda - \Lambda \Phi^\mathrm{T} \delta_3 Q \Phi) + 2 \Phi^\mathrm{T} \delta_3 Q^2 \Phi - 2\mi  \Phi^\mathrm{T} Q_x \Phi, \\
&\Omega_t = (\lambda^2 I_N-\lambda \Lambda+\Lambda^2)\Phi^\mathrm{T} \delta_3 \phi +2(\lambda I_N- \Lambda)\Phi^\mathrm{T} \delta_3 Q \phi+2 \Phi^\mathrm{T} \delta_3 Q^2 \phi - 2\mi  \Phi^\mathrm{T} Q_x \phi,
 \end{align}
\end{subequations}
where $\Lambda = \diag(\lambda_1,\lambda_2,\dots,\lambda_N)$, and $I_N$ is the identity matrix. Thus, Eqs.~\eref{theorm4.2_1a} and~\eref{theorm4.2_1b} can be rewritten as
\begin{subequations}
\begin{align}
\phi[N]_x
=&\phi_x - \bigg(\frac{\mi}{2}  \delta_3 \Phi \Lambda + \mi  \delta_3 Q \Phi\bigg) P^{-1} \Omega + \Phi P^{-1} \Phi^\mathrm{T} \delta_3 \Phi P^{-1}\Omega - \Phi P^{-1} \Phi^\mathrm{T} \delta_3 \phi,\label{theorm4.2_2x}\\
\phi[N]_t
=&\bigg[\frac{\mi}{2}  \lambda^3 \delta_3 + \mi  \lambda^2 \delta_3 Q + \lambda (\mi  \delta_3 Q^2 + Q_x) + 2\mi  \delta_3 Q^3 - \mi  \delta_3 Q_{xx}\bigg] \phi \notag \\
&- (\frac{\mi}{2}  \delta_3 \Phi \Lambda^3 + \mi  \delta_3 Q \Phi \Lambda^2 + \mi  \delta_3 Q^2 \Phi \Lambda + Q_x \Phi \Lambda +2\mi  \delta_3 Q^3 \Phi - \mi  \delta_3 Q_{xx} \Phi) P^{-1} \Omega \notag \\
&+\Phi P^{-1} \big[ (\Phi^\mathrm{T} \delta_{3} \Phi \Lambda^2 - \Lambda \Phi^\mathrm{T} \delta_{3} \Phi \Lambda + \Lambda^2 \Phi^\mathrm{T} \delta_{3} \Phi) \notag \\
&+ 2(\Phi^\mathrm{T} \delta_{3} Q \Phi \Lambda-\Lambda \Phi^\mathrm{T} \delta_{3} Q \Phi) + 2 \Phi^\mathrm{T} \delta_{3} Q^2 \Phi - 2\mi  \Phi^\mathrm{T} Q_x \Phi \big] P^{-1} \Omega \notag \\
&-\Phi P^{-1} \big[ (\lambda^2 I_N - \lambda \Lambda + \Lambda^2) \Phi^\mathrm{T} \delta_{3} + 2 (\lambda I_N- \Lambda) \Phi^\mathrm{T} \delta_{3} Q + 2 \Phi^\mathrm{T} \delta_{3} Q^2 - 2\mi  \Phi^\mathrm{T} Q_x\big] \phi. \label{theorm4.2_2t}
\end{align}
\end{subequations}

Then, using the relations
\begin{align}
\Phi^\mathrm{T} \phi = \frac{\mi}{2} (\lambda I_N+ \Lambda)\Omega, \quad
\Phi^\mathrm{T} \Phi = \frac{\mi}{2} (P \Lambda + \Lambda P), \label{identity1}
\end{align}
we have the following identity:
\begin{align}
-\frac{\mi}{2}  \delta_3 \Phi \Lambda P^{-1} \Omega +\frac{\mi}{2}  \lambda \delta_3 \Phi P^{-1} \Omega - \delta_3 \Phi P^{-1} \Phi^\mathrm{T} \phi + \delta_3 \Phi P^{-1} \Phi^\mathrm{T} \Phi P^{-1}\Omega
& =0.\label{theorm4.2_3x}
\end{align}
Subtracting Eq.~\eref{theorm4.2_3x} from Eq.~\eref{theorm4.2_2x} produces
\begin{align}
\phi[N]_x = &\bigg(\frac{\mi}{2}  \lambda \delta_{3} + \mi  \delta_{3} Q\bigg)\phi - \bigg(\frac{\mi}{2}  \lambda \delta_{3} + \mi  \delta_{3} Q\bigg)\Phi P^{-1} \Omega + [\delta_{3},\Phi P^{-1} \Phi^\mathrm{T}] (\phi - \Phi P^{-1} \Omega)  \notag \\
=&\bigg(\frac{\mi}{2}  \lambda \delta_{3} + \mi  \delta_{3} Q + [\delta_{3},\Phi P^{-1} \Phi^\mathrm{T}]\bigg)(\phi - \Phi P^{-1} \Omega)  \notag \\
=&\bigg(\frac{\mi}{2}  \lambda \delta_{3} + \mi  \delta_{3} Q[N]\bigg)\phi[N].
\end{align}

On the other hand,  Eq.~\eref{theorm4.2_3x} also suggests that
\begin{subequations}
\label{DP}
\begin{align}
& \Lambda P^{-1}\Omega=\lambda P^{-1} \Omega + 2\mi  P^{-1} \Phi^\mathrm{T} (\phi - \Phi P^{-1} \Omega), \\
&\Lambda^2 P^{-1}\Omega=\lambda^2 P^{-1} \Omega + 2\mi  (\lambda I_N+ \Lambda) P^{-1} \Phi^\mathrm{T} (\phi - \Phi P^{-1} \Omega), \\
&\Lambda^3 P^{-1}\Omega=\lambda^3 P^{-1} \Omega + 2\mi  (\lambda^2 I_N+ \lambda \Lambda + \Lambda^2) P^{-1} \Phi^\mathrm{T} (\phi - \Phi P^{-1} \Omega).
\end{align}
\end{subequations}
By using Eqs.~\eref{DP}, Eq.~\eref{theorm4.2_2t} becomes
\begin{align}
\label{phint}
\phi[N]_t=& \bigg[ \frac{\mi}{2}  \lambda^3 \delta_{3}+\mi  \lambda^2 \delta_{3} Q+\lambda(\mi  \delta_{3} Q^2+Q_x)+(2\mi  \delta_{3} Q^3 - \mi  \delta_{3} Q_{xx}) \notag \\
&+ \delta_{3} \Phi (\lambda^2 I_N+\lambda \Lambda+ \Lambda^2)P^{-1} \Phi^\mathrm{T} + 2\delta_3 \big( Q \Phi (\lambda I_N + \Lambda)+Q^2 \Phi \big) P^{-1} \Phi^\mathrm{T} - 2\mi  Q_x \Phi P^{-1} \Phi^\mathrm{T} \notag \\
&-\Phi P^{-1} \big( (\lambda^2 I_N - \lambda \Lambda+ \Lambda^2) \Phi^\mathrm{T} \delta_{3} + 2 \lambda \Phi^\mathrm{T} \delta_{3} Q + 2\mi  \Lambda \Phi^\mathrm{T} \delta_{3} \Phi P^{-1} \Phi^\mathrm{T} -4\mi  \Phi^\mathrm{T} \delta_{3} Q \Phi P^{-1} \Phi^\mathrm{T}  \notag \\
& - 2 \mi\Phi^\mathrm{T} \delta_{3} \Phi (\lambda I_N+\Lambda) P^{-1} \Phi^\mathrm{T} - 2\Lambda \Phi^\mathrm{T} \delta_{3} Q +2\Phi^\mathrm{T} \delta_{3} Q^2 - 2\mi  \Phi^\mathrm{T} Q_x \big) \bigg](\phi - \Phi P^{-1} \Omega).
\end{align}
Based on Eqs.~\eref{DerRelationa},~\eref{identity1} and~\eref{DP}, there are the following two identities:
\begin{subequations}
\begin{align}
&\delta_{3} \Phi \Lambda P^{-1} \Phi^\mathrm{T} + 2\delta_{3} Q \Phi P^{-1} \Phi^\mathrm{T} + \Phi P^{-1} (\Lambda \Phi^\mathrm{T} \delta_{3} - 2 \Phi^\mathrm{T} \delta_{3} Q + 2\mi  \Phi^\mathrm{T} \delta_{3} \Phi P^{-1} \Phi^\mathrm{T}) \notag \\
&\quad + \delta_{3}(QX+XQ) + \mi  \delta_3 X^2 - \mi  X_x=0, \label{dengshi1} \\
&\delta_3 \Phi \Lambda^2 P^{-1} \Phi^\mathrm{T} + 2\delta_3 (Q \Phi \Lambda + Q^2 \Phi) P^{-1} \Phi^\mathrm{T} - 2\mi  Q_x \Phi P^{-1} \Phi^\mathrm{T} - \Phi P^{-1} (\Lambda^2 \Phi^\mathrm{T} \delta_3 - 2\Lambda \Phi^\mathrm{T} \delta_3 Q \notag \\
&\quad + 2 \Phi^\mathrm{T} \delta_3 Q^2 - 2\mi  \Phi^\mathrm{T} Q_x + 2\mi  \Lambda \Phi^\mathrm{T} \delta_3 \Phi P^{-1} \Phi^\mathrm{T} - 2\mi  \Phi^\mathrm{T} \delta_3 \Phi \Lambda P^{-1} \Phi^\mathrm{T} - 4\mi  \Phi^\mathrm{T} \delta_3 Q \Phi P^{-1} \Phi^\mathrm{T}) \notag \\
&\quad - 2\mi \delta_3(\mi Q^2 X+\mi  QXQ + \mi XQ^2-Q X^2-X Q X-X^2 Q-\mi  X^3) - \delta_3 X_{xx}=0,\label{dengshi2}
\end{align}
\end{subequations}
where $ X =[\delta_3 \Phi P^{-1} \Phi^\mathrm{T},\delta_3] $. Substituting Eqs.~\eref{dengshi1} and~\eref{dengshi2} into Eq.~\eref{phint} and using $Q[N]=Q+\mi X$, we arrive at
\begin{align}
\phi[N]_t = &\bigg[ \frac{\mi}{2}  \lambda^3 \delta_{3} + \mi  \lambda^2 \delta_3 Q - \lambda^2 \delta_3 X + \mi  \lambda \delta_3 (Q + \mi X)^2 + \lambda (Q + \mi X)_x \notag \\
& + 2\mi  \delta_3 (Q + \mi X)^3 - \mi  \delta_3 (Q + \mi X)_{xx} \bigg](\phi - \Phi P^{-1} \Omega) \notag \\
=& \bigg[ \frac{\mi}{2}  \lambda^3 \delta_{3} + \mi  \lambda^2 \delta_3 Q[N] + \lambda \big(\mi  \delta_3 Q[N]^2 + Q[N]_x\big) +\big( 2\mi  \delta_3 Q[N]^3 - \mi  \delta_3 Q[N]_{xx}\big) \bigg]\phi[N].
\end{align}

Therefore, we prove that $\phi[N]$ exactly satisfies  Lax pair~\eref{LaxpairmKdV} with $Q$ replaced by $Q[N]$.

\section{Proofs of Propositions~\ref{pro41} and~\ref{pro44}}
\renewcommand{\theequation}{B.\arabic{equation}}
\setcounter{equation}{0}

\textbf{Proof of Proposition~\ref{pro41}:} First, from the difference
\begin{align}
\beta_{k}\theta_{n}-\beta_{n}\theta_{k}=\beta_{k}\beta_{n}(\nu_{n}-\nu_k)t, \label{difference}
\end{align}
the asymptotic behavior of $\theta_{n}$ ($1\leq n \leq N$) is determined by the sign of $\nu_{n}-\nu_k$ when $\theta_{k} \sim \mathcal{O}(1)$.
Specifically, in view of  the ordering ${|\lambda _1|} < {|\lambda _2|} < \cdots < {|\lambda _N|}$,  we have the asymptotic behavior of $\theta_{n}$  along $\mathcal{L}_k$ as $t \to \pm \infty$:
\begin{align}
	\label{thetan}
	{\theta _{n}} \to \left\{
	\begin{array}l
		\mp \infty, \quad \,  n<k,\\
		\mathcal{O}(1), \quad n=k,\\
		\pm  \infty, \quad\, n>k.
	\end{array}\right.
\end{align}
%Then, we identify the dominant exponential terms of $ \det{(\hat{P})} $ and $ \det{(\hat{P}^{*})} $.

Then, neglecting the exponentially small terms,  the determinants $ \det{(\hat{P})} $ and $ \det{(\hat{P}^{*})} $ are dominated by
\begin{subequations}
\begin{align}
&	\det(\hat{P})  \sim
(-1)^N\begin{vmatrix}
	M^{(1)} & \mathbf{u}^{(1)} &M^{(2)} \\
	(\mathbf{u}^{(2)})^\mathrm{T} & \hat{P}_{kk} &(\mathbf{u}^{(4)})^\mathrm{T} \\
	M^{(3)} & \mathbf{u}^{(3)} & M^{(4)} \\
	\end{vmatrix}, \quad t \to \pm \infty,   \label{XZpm1} \\
&	\det(\hat{P}^*)  \sim \begin{vmatrix}
		M^{(1)*} & \mathbf{u}^{(1)*} &M^{(2)*} \\
		(\mathbf{u}^{(2)*})^\mathrm{T} & \hat{P}_{kk}^* &(\mathbf{u}^{(4)*})^\mathrm{T} \\
		M^{(3)*} & \mathbf{u}^{(3)*} &M^{(4)*} \\
	\end{vmatrix}, \quad \quad\, t \to \pm \infty,   \label{XZpm2}
\end{align}
\end{subequations}
where
\begin{subequations}
\label{blockmatrix}
\begin{align}
&	M^{(1)} = \left(\frac{e^{(\theta_i+\theta_j)\mp(\theta_i+\theta_j)}}{\chi_i^{\pm}+\chi_j^{\pm}}\right)_{1 \le i \le k-1, \atop 1 \le j \le k-1},\quad 	 M^{(1)*} =\left(	 \frac{e^{(\theta_i+\theta_j)\mp(\theta_i+\theta_j)}}{\chi_i^{\pm}+\chi_j^{\pm}}\frac{\chi_{j}^\pm}{\chi_{i}^\pm}\right)_{1 \le i \le k-1, \atop 1 \le j \le k-1},   \\
&	M^{(2)} =\left( \frac{e^{(\theta_i+\theta_j)\mp(\theta_i-\theta_j)}}{\chi_{i}^{\pm}+\chi_{j}^{\mp}}\right)_{1 \le i \le k-1,\atop k+1 \le j \le N}, \quad M^{(2)*} =\left(\frac{e^{(\theta_i+\theta_j)\mp(\theta_i-\theta_j)}}{\chi_{i}^{\pm}+\chi_{j}^{\mp}}	 \frac{\chi_{j}^\mp}{\chi_{i}^\pm}\right)_{1 \le i \le k-1,\atop k+1 \le j \le N},   \\
&	M^{(3)} =\left( \frac{e^{(\theta_{i}+\theta_j)\pm(\theta_{i}-\theta_j)}}{\chi_{i}^{\mp}+\chi_{j}^{\pm}}\right)_{k+1 \le i \le N, \atop 1 \le j \le k-1},\quad M^{(3)*} =\left(	 \frac{e^{(\theta_{i}+\theta_j)\pm(\theta_{i}-\theta_j)}}{\chi_{i}^{\mp}+\chi_{j}^{\pm}}\frac{\chi_{j}^\pm}{\chi_{i}^\mp}\right)_{k+1 \le i \le N, \atop 1 \le j \le k-1},   \\
&	M^{(4)} =\left( \frac{e^{(\theta_{i}+\theta_{j})\pm(\theta_{i}+\theta_{j})}}{\chi_{i}^{\mp}+\chi_{j}^{\mp}}\right)_{k+1 \le i \le N, \atop k+1 \le j \le N},\quad M^{(4)*} =	\left( \frac{e^{(\theta_{i}+\theta_{j})\pm(\theta_{i}+\theta_{j})}}{\chi_{i}^{\mp}+\chi_{j}^{\mp}}\frac{\chi_{j}^\mp}{\chi_{i}^\mp}\right)_{k+1 \le i \le N, \atop k+1 \le j \le N},    \\
&	\mathbf{u}^{(1)} = \left( \frac{e^{2\theta_{k}+\theta_{1}\mp\theta_{1}}}{\chi_{1}^{\pm}+\chi_{k}^-}+\frac{e^{\theta_{1}\mp\theta_{1}}}{\chi_{1}^{\pm}+\chi_{k}^+}  ,\cdots, \frac{e^{2\theta_{k}+\theta_{k-1}\mp\theta_{k-1}}}{\chi_{k-1}^{\pm}+\chi_{k}^-}+\frac{e^{\theta_{k-1}\mp\theta_{k-1}}}{\chi_{k-1}^{\pm}+\chi_{k}^+}  \right)^\mathrm{T},   \\
&	\mathbf{u}^{(1)*} = \left( \frac{e^{2\theta_{k}+\theta_{1}\mp\theta_{1}}}{\chi_{1}^{\pm}+\chi_{k}^-} \frac{\chi_{k}^-}{\chi_{1}^\pm}+\frac{e^{\theta_{1}\mp\theta_{1}}}{\chi_{1}^{\pm}+\chi_{k}^+}\frac{\chi_{k}^+}{\chi_{1}^\pm}  ,\cdots, \frac{e^{2\theta_{k}+\theta_{k-1}\mp\theta_{k-1}}}{\chi_{k-1}^{\pm}+\chi_{k}^-} \frac{\chi_{k}^-}{\chi_{k-1}^\pm}+\frac{e^{\theta_{k-1}\mp\theta_{k-1}}}{\chi_{k-1}^{\pm}+\chi_{k}^+}\frac{\chi_{k}^+}{\chi_{k-1}^\pm}  \right)^\mathrm{T}, \\
&	\mathbf{u}^{(2)} =\left( \frac{e^{2 \theta_{k}+\theta_{1}\mp\theta_{1}}}{\chi_{k}^- + \chi_{1}^{\pm}} + \frac{e^{\theta_{1}\mp\theta_{1}}}{\chi_{k}^+ + \chi_{1}^{\pm}}  ,\cdots,\frac{e^{2 \theta_{k}+\theta_{k-1}\mp\theta_{k-1}}}{\chi_{k}^- + \chi_{k-1}^{\pm}} + \frac{e^{\theta_{k-1}\mp\theta_{k-1}}}{\chi_{k}^+ + \chi_{k-1}^{\pm}}  \right)^\mathrm{T},   \\
 &	\mathbf{u}^{(2)*}= \left( \frac{e^{2 \theta_{k}+\theta_{1}\mp\theta_{1}}}{\chi_{k}^- + \chi_{1}^{\pm}} \frac{\chi_{1}^\pm}{\chi_{k}^-}+\frac{e^{\theta_{1}\mp\theta_{1}}}{\chi_{k}^{+}+\chi_{1}^\pm}\frac{\chi_{1}^\pm}{\chi_{k}^+}  ,\cdots, \frac{e^{2\theta_{k}+\theta_{k-1}\mp\theta_{k-1}}}{\chi_{k}^- + \chi_{k-1}^{\pm}} \frac{\chi_{k-1}^\pm}{\chi_{k}^-}+\frac{e^{\theta_{k-1}\mp\theta_{k-1}}}{\chi_{k}^{+}+\chi_{k-1}^\pm}\frac{\chi_{k-1}^\pm}{\chi_{k}^+}  \right)^\mathrm{T}, \\
&	\mathbf{u}^{(3)} = \left( \frac{e^{2\theta_{k}+\theta_{k+1}\pm\theta_{k+1}}}{\chi_{k+1}^{\mp}+\chi_{k}^-}+\frac{e^{\theta_{k+1}\pm\theta_{k+1}}}{\chi_{k+1}^{\mp}+\chi_{k}^+}  ,\cdots, \frac{e^{2\theta_{k}+\theta_{N}\pm\theta_{N}}}{\chi_{N}^{\mp}+\chi_{k}^-}+\frac{e^{\theta_{N}\pm\theta_{N}}}{\chi_{N}^{\mp}+\chi_{k}^+}  \right)^\mathrm{T},  \\
&	\mathbf{u}^{(3)*} = \left( \frac{e^{2\theta_{k}+\theta_{k+1}\pm\theta_{k+1}}}{\chi_{k+1}^{\mp}+\chi_{k}^-}\frac{\chi_{k}^-}{\chi_{k+1}^{\mp}}+\frac{e^{\theta_{k+1}\pm\theta_{k+1}}}{\chi_{k+1}^{\mp}+\chi_{k}^+}\frac{\chi_{k}^+}{\chi_{k+1}^{\mp}}  ,\cdots, \frac{e^{2\theta_{k}+\theta_{N}\pm\theta_{N}}}{\chi_{N}^{\mp}+\chi_{k}^-}\frac{\chi_{k}^-}{\chi_{N}^{\mp}}+\frac{e^{\theta_{N}\pm\theta_{N}}}{\chi_{N}^{\mp}+\chi_{k}^+}\frac{\chi_{k}^+}{\chi_{N}^{\mp}}  \right)^\mathrm{T},    \\
&	\mathbf{u}^{(4)} = \left(\frac{e^{2 \theta_{k}+\theta_{k+1}\pm\theta_{k+1}}}{\chi_{k}^- + \chi_{k+1}^{\mp}} + \frac{e^{\theta_{k+1}\pm\theta_{k+1}}}{\chi_{k}^+ + \chi_{k+1}^{\mp}} ,\cdots,\frac{e^{2 \theta_{k}+\theta_{N}\pm\theta_{N}}}{\chi_{k}^- + \chi_{N}^{\mp}} + \frac{e^{\theta_{N}\pm\theta_{N}}}{\chi_{k}^+ + \chi_{N}^{\mp}} \right)^\mathrm{T},  \\
&	\mathbf{u}^{(4)*} = \left(\frac{e^{2 \theta_{k}+\theta_{k+1}\pm\theta_{k+1}}}{\chi_{k}^- + \chi_{k+1}^{\mp}}\frac{\chi_{k+1}^{\mp}}{\chi_{k}^- } + \frac{e^{\theta_{k+1}\pm\theta_{k+1}}}{\chi_{k}^+ + \chi_{k+1}^{\mp}}\frac{\chi_{k+1}^{\mp}}{\chi_{k}^+} ,\cdots,\frac{e^{2 \theta_{k}+\theta_{N}\pm\theta_{N}}}{\chi_{k}^- + \chi_{N}^{\mp}}\frac{\chi_{N}^{\mp}}{\chi_{k}^- } + \frac{e^{\theta_{N}\pm\theta_{N}}}{\chi_{k}^+ + \chi_{N}^{\mp}}\frac{\chi_{N}^{\mp}}{\chi_{k}^+} \right)^\mathrm{T},   \\
&	\hat{P}_{kk}=\frac{e^{4\theta_{k}}}{\chi_{k}^- + \chi_{k}^-}+\frac{e^{2\theta_{k}}}{\chi_{k}^- + \chi_{k}^+}+\frac{e^{2\theta_{k}}}{\chi_{k}^+ + \chi_{k}^-}+\frac{1}{\chi_{k}^+ + \chi_{k}^+},   \\
&	\hat{P}_{kk}^*=\frac{e^{4\theta_{k}}}{\chi_{k}^- + \chi_{k}^-} +\frac{e^{2\theta_{k}}}{\chi_{k}^- + \chi_{k}^+}\frac{\chi_{k}^+}{\chi_{k}^-}+\frac{e^{2\theta_{k}}}{\chi_{k}^+ + \chi_{k}^-}\frac{\chi_{k}^-}{\chi_{k}^+}+\frac{1}{\chi_{k}^+ + \chi_{k}^+}.
\end{align}
\end{subequations}

Furthermore, for the  two determinants in Eqs.~\eref{XZpm1} and~\eref{XZpm2}, we extract the exponentials $ e^{2\theta_{k+1}}, \cdots,  e^{2\theta_{N}} $ from the $(k+1)$-th to the  $N$-th rows and columns as $t \to + \infty$, and factor out $ e^{2\theta_1}, \cdots,  e^{2\theta_{k-1}} $ from the first to the $(k-1)$-th rows and columns as $t \to - \infty$. Finally, based on the determinant decomposition, both $ \det{(\hat{P})} $ and $ \det{(\hat{P}^{*})} $ are found to be dominated by four terms along $\mathcal{L}_k$ in the limit $t \to \pm \infty$, as shown in Eqs.~\eref{zhengfuta} and~\eref{zhengfutb}.  \hfill \endproof

\textbf{Proof of Proposition~\ref{pro44}:} This proof consists of two parts:

(i) When $k=1$, it follows from Eq.~\eref{thetan} that $\theta _1 \sim \mathcal{O}(1) $ and $ \theta_k \sim \pm \infty$ for $2\le k\le N$ as $t\to\pm\infty$.
Then, by neglecting exponentially small terms, $\det(\breve P)$ and $\det(\breve P^*)$ are asymptotically dominated by
\begin{subequations}
\begin{align}
&	\det(\breve{P})  \sim
(-1)^N \begin{vmatrix}
		-\breve{P}_{11} & (\mathbf{v}^{(1)})^\mathrm{T}  \\
		\mathbf{v}^{(2)} & M^{(4)}  \\
	\end{vmatrix},  \quad t \to \pm \infty,  \label{kink1a} \\
&	\det(\breve{P}^*)  \sim
    \begin{vmatrix}
		\breve{P}^*_{11} & (\mathbf{v}^{(1)*})^\mathrm{T}   \\
		\mathbf{v}^{(2)*} & M^{(4)*}  \\
	\end{vmatrix}, \quad\quad\quad\, t \to \pm \infty, \label{kink1b}
\end{align}
\end{subequations}
where the block matrices $ M^{(4)} $ and $ M^{(4)*} $ are given in Eq.~\eref{blockmatrix}, and the vectors $\mathbf{v}^{(i)}$ and $\mathbf{v}^{(i)*}$ ($i=1,2$)  are defined by
\begin{subequations}
\begin{align}
&\mathbf{v}^{(1)} = \left(\frac{e^{\theta_2\pm\theta_2}}{\chi_{1}^++\chi_2^{\mp}}, \dots, \frac{e^{\theta_N\pm\theta_N}}{\chi_{1}^++\chi_N^{\mp}} \right)^{\mathrm{T}},
\quad
\mathbf{v}^{(2)} = \left(\frac{e^{\theta_2\pm\theta_2}}{\chi_2^{\mp}+\chi_{1}^{+}}, \dots, \frac{e^{\theta_N\pm\theta_N}}{\chi_N^{\mp}+\chi_{1}^{+}} \right)^{\mathrm{T}}, \\
&\mathbf{v}^{(1)*} = \left(\frac{e^{\theta_2\pm\theta_2}}{\chi_{1}^++\chi_2^{\mp}}\frac{\chi_2^{\mp}}{\chi_{1}^+}, \dots, \frac{e^{\theta_N\pm\theta_N}}{\chi_{1}^++\chi_N^{\mp}}\frac{\chi_N^{\mp}}{\chi_{1}^+}  \right)^{\mathrm{T}},
\quad
\mathbf{v}^{(2)*} = \left(\frac{e^{\theta_2\pm\theta_2}}{\chi_2^{\mp}+\chi_{1}^{+}}\frac{\chi_{1}^{+}}{\chi_2^{\mp}}, \dots, \frac{e^{\theta_N\pm\theta_N}}{\chi_N^{\mp}+\chi_{1}^{+}}\frac{\chi_{1}^{+}}{\chi_N^{\mp}} \right)^{\mathrm{T}}.
\end{align}
\end{subequations}
For the two determinants on the right-hand sides of Eqs.~\eref{kink1a} and~\eref{kink1b}, we factor out the exponentials $e^{2\theta_{2}},\dots,e^{2\theta_{N}}$ from the 2nd through the $N$-th rows and columns in the limit $t\to+\infty$, whereas no such factorization is required as $t\to-\infty$. Thus, this yields the expressions~\eqref{k1a} and~\eqref{k1b}.

(ii) When $2\le k\le N $ and $ t \to +\infty $, the dominant terms of $ \det{(\breve{P})} $ and $ \det{(\breve{P}^{*})} $ coincide with those of $ \det{(\hat{P})}$ and $ \det{(\hat{P}^{*})}$ (see the asymptotic case $t\to +\infty$ in Eq.~\eref{zhengfut}), which implies that Eqs.~\eref{k21a} and~\eref{k21b} hold true.
As $ t \to -\infty $, based on the asymptotic behavior of $\theta_{n}$ as given in Eq.~\eref{thetan}, we have
\begin{subequations}
\begin{align}
\det(\breve{P}) & \sim
	(-1)^N\begin{vmatrix}
		-\frac{\mathrm{i}}{4b} e^{2\theta_1} & (\mathbf{w}^{(1)})^{\mathrm{T}}& -\breve{P}_{1k} &(\mathbf{w}^{(2)})^{\mathrm{T}} \\
		\mathbf{w}^{(3)} & \tilde{M}^{(1)} & \mathbf{u}^{(1)} &\tilde{M}^{(2)} \\
		-\breve{P}_{k1} & (\mathbf{u}^{(2)})^\mathrm{T} & \hat{P}_{kk} &(\mathbf{u}^{(4)})^\mathrm{T} \\
		\mathbf{w}^{(4)} & \tilde{M}^{(3)} & \mathbf{u}^{(3)} &\tilde{M}^{(4)} \\
	\end{vmatrix}  \notag \\
& \sim
	(-1)^N\big(-\frac{\mathrm{i}}{4b} e^{2\theta_1}\big)\begin{vmatrix}
              \tilde{M}^{(1)} & \mathbf{u}^{(1)} &\tilde{M}^{(2)} \\
		 (\mathbf{u}^{(2)})^\mathrm{T} & \hat{P}_{kk} &(\mathbf{u}^{(4)})^\mathrm{T} \\
		 \tilde{M}^{(3)} & \mathbf{u}^{(3)} &\tilde{M}^{(4)} \\
	\end{vmatrix}, \quad t\to -\infty, \label{kink2a} \\
\det(\breve{P}^*) & \sim \begin{vmatrix}
		\frac{\mathrm{i}}{4b} e^{2\theta_1}&(\mathbf{w}^{(1)*})^{\mathrm{T}}&\breve{P}^*_{1k}&(\mathbf{w}^{(2)*})^{\mathrm{T}} \\
		\mathbf{w}^{(3)*} & \tilde{M}^{(1)*} & \mathbf{u}^{(1)*} &\tilde{M}^{(2)*} \\
		\breve{P}^*_{k1} & (\mathbf{u}^{(2)*})^\mathrm{T} & \hat{P}_{kk}^* &(\mathbf{u}^{(4)*})^\mathrm{T} \\
		\mathbf{w}^{(4)*} & \tilde{M}^{(3)*} & \mathbf{u}^{(3)*} &\tilde{M}^{(4)*} \\
	\end{vmatrix} \notag \\
& \sim \frac{\mathrm{i}}{4b} e^{2\theta_1}
\begin{vmatrix}
         \tilde{M}^{(1)*} & \mathbf{u}^{(1)*} &\tilde{M}^{(2)*} \\
		 (\mathbf{u}^{(2)*})^\mathrm{T} & \hat{P}_{kk}^* &(\mathbf{u}^{(4)*})^\mathrm{T} \\
		 \tilde{M}^{(3)*} & \mathbf{u}^{(3)*} &\tilde{M}^{(4)*} \\
	\end{vmatrix},
\quad\quad\quad\quad\,\,\, t\to -\infty,  \label{kink2b}
 \end{align}
\end{subequations}
where
\begin{subequations}
	\begin{align}	
	\tilde{M}^{(1)} & = \left(\frac{e^{(\theta_i+\theta_j)\mp(\theta_i+\theta_j)}}{\chi_i^{\pm}+\chi_j^{\pm}}\right)_{2 \le i \le k-1, \atop 2 \le j \le k-1},\quad 	 \tilde{M}^{(1)*} =\left(	 \frac{e^{(\theta_i+\theta_j)\mp(\theta_i+\theta_j)}}{\chi_i^{\pm}+\chi_j^{\pm}}\frac{\chi_{j}^\pm}{\chi_{i}^\pm}\right)_{2 \le i \le k-1, \atop 2 \le j \le k-1},   \notag \\
	\tilde{M}^{(2)} & =\left( \frac{e^{(\theta_i+\theta_j)\mp(\theta_i-\theta_j)}}{\chi_{i}^{\pm}+\chi_{j}^{\mp}}\right)_{2 \le i \le k-1,\atop k+1 \le j \le N}, \quad \tilde{M}^{(2)*} =\left(\frac{e^{(\theta_i+\theta_j)\mp(\theta_i-\theta_j)}}{\chi_{i}^{\pm}+\chi_{j}^{\mp}}	 \frac{\chi_{j}^\mp}{\chi_{i}^\pm}\right)_{2 \le i \le k-1,\atop k+1 \le j \le N},  \notag  \\
	\tilde{M}^{(3)} & =\left( \frac{e^{(\theta_{i}+\theta_j)\pm(\theta_{i}-\theta_j)}}{\chi_{i}^{\mp}+\chi_{j}^{\pm}}\right)_{k+1 \le i \le N, \atop 2 \le j \le k-1},\quad \tilde{M}^{(3)*} =\left(	 \frac{e^{(\theta_{i}+\theta_j)\pm(\theta_{i}-\theta_j)}}{\chi_{i}^{\mp}+\chi_{j}^{\pm}}\frac{\chi_{j}^\pm}{\chi_{i}^\mp}\right)_{k+1 \le i \le N, \atop 2\le j \le k-1},  \notag \\
	\tilde{M}^{(4)} &=\left( \frac{e^{(\theta_{i}+\theta_{j})\pm(\theta_{i}+\theta_{j})}}{\chi_{i}^{\mp}+\chi_{j}^{\mp}}\right)_{k+1 \le i \le N, \atop k+1 \le j \le N},\quad \tilde{M}^{(4)*} =	\left( \frac{e^{(\theta_{i}+\theta_{j})\pm(\theta_{i}+\theta_{j})}}{\chi_{i}^{\mp}+\chi_{j}^{\mp}}\frac{\chi_{j}^\mp}{\chi_{i}^\mp}\right)_{k+1 \le i \le N, \atop k+1 \le j \le N},  \notag  \\
	\mathbf{w}^{(1)} &=\left( \frac{e^{2\theta_2}}{\chi_1^+ + \chi_{2}^-},\cdots,\frac{e^{2\theta_{k-1}}}{\chi_1^+ + \chi_{k-1}^-} \right)^\mathrm{T}, \quad \mathbf{w}^{(1)*} = \left(\frac{e^{2\theta_2}}{\chi_1^+ + \chi_{2}^-}\frac{\chi_{2}^-}{\chi_1^+},\cdots,\frac{e^{2\theta_{k-1}}}{\chi_1^+ + \chi_{k-1}^-}\frac{\chi_{k-1}^-}{\chi_1^+} \right)^\mathrm{T}, \notag \\
	\mathbf{w}^{(2)} &=\left( \frac{1}{\chi_1^+ + \chi_{k+1}^+},\cdots,\frac{1}{\chi_1^+ + \chi_{N}^+}\right)^\mathrm{T} , \quad \mathbf{w}^{(2)*} = \left(\frac{1}{\chi_1^+ + \chi_{k+1}^+}\frac{\chi_{k+1}^+}{\chi_1^+},\cdots,\frac{1}{\chi_1^+ + \chi_{N}^+}\frac{\chi_{N}^+}{\chi_1^+}\right)^\mathrm{T},  \notag \\
	\mathbf{w}^{(3)} &= \left(\frac{e^{2\theta_{2}}}{\chi_{2}^- + \chi_{1}^+},\cdots,\frac{e^{2\theta_{k-1}}}{\chi_{k-1}^- + \chi_{1}^+}\right)^\mathrm{T} , \quad \mathbf{w}^{(3)*} =\left( \frac{e^{2\theta_{2}}}{\chi_{2}^- + \chi_{1}^+}\frac{\chi_{1}^+}{\chi_{2}^-},\cdots,\frac{e^{2\theta_{k-1}}}{\chi_{k-1}^- + \chi_{1}^+}\frac{\chi_{1}^+}{\chi_{k-1}^-}\right)^\mathrm{T},  \notag \\
	\mathbf{w}^{(4)} &= \left(\frac{1}{\chi_{k+1}^+ + \chi_{1}^+},\cdots,\frac{1}{\chi_{N}^+ + \chi_{1}^+} \right)^\mathrm{T}, \quad \mathbf{w}^{(4)*} =\left( \frac{1}{\chi_{k+1}^+ + \chi_{1}^+}\frac{\chi_{1}^+}{\chi_{k+1}^+},\cdots,\frac{1}{\chi_{N}^+ + \chi_{1}^+}\frac{\chi_{1}^+}{\chi_{N}^+}\right)^\mathrm{T}, \notag
\end{align}
\end{subequations}
and $\mathbf{u}^{(l)}, \mathbf{u}^{(l)*}$ ($1\leq l\leq 4$) are defined in Eqs.~\eref{blockmatrix}.
Then, we factor out the exponentials $ e^{2\theta_{2}}, \cdots,  e^{2\theta_{k-1}} $ from the $2$nd to the $(k-1)$-th rows and columns for the two determinants in Eqs.~\eref{kink2a} and~\eref{kink2b} and decompose the resulting determinants into four terms,  yielding Eqs.~\eref{k21c} and~\eref{k21d}.
%Then, since $ e^{2\theta_1} \to + \infty $, expanding the determinants along the first row or the first column, we obtain~\eref{k22}.
\hfill \endproof

\section{Some Useful Lemmas}
\renewcommand{\theequation}{C.\arabic{equation}}
\setcounter{equation}{0}
\renewcommand{\thesection}{\Alph{section}}

\begin{lemma}\label{Lemma:a1}
The determinants of $\hat{P}_{k,l}^{\pm}$ and $\hat{P}_{k,l}^{*\pm}$ ($1\leq k\leq N,\, 1\leq l \leq 4$) in Eqs.~\eref{zhengfut} can be represented as
\begin{subequations}
\begin{align}
\det(\hat{P}_{k,1}^{\pm}) &= \frac{1}{\chi_{k}^{\mp}+\chi_{k}^{\mp}} \prod_{i=1}^{k-1} \left(\frac{\chi_{k}^{\mp}-\chi_{i}^{\pm}}{\chi_{k}^{\mp}+\chi_{i}^{\pm}}\right)^2 \prod_{i=k+1}^{N} \left(\frac{\chi_{k}^{\mp}-\chi_{i}^{\mp}}{\chi_{k}^{\mp}+\chi_{i}^{\mp}}\right)^2 \hat{\Delta}_k^{\pm}, \label{Pkexpan1} \\
\det(\hat{P}_{k,2}^{\pm}) &= \frac{1}{\chi_{k}^{\pm}+\chi_{k}^{\mp}} \prod_{i=1}^{k-1} \frac{\chi_{k}^{\mp}-\chi_{i}^{\pm}}{\chi_{k}^{\mp}+\chi_{i}^{\pm}}\frac{\chi_{k}^{\pm}-\chi_{i}^{\pm}}{\chi_{k}^{\pm}+\chi_{i}^{\pm}} \prod_{i=k+1}^{N} \frac{\chi_{k}^{\mp}-\chi_{i}^{\mp}}{\chi_{k}^{\mp}+\chi_{i}^{\mp}}\frac{\chi_{k}^{\pm}-\chi_{i}^{\mp}}{\chi_{k}^{\pm}+\chi_{i}^{\mp}} \hat{\Delta}_k^{\pm},   \label{Pkexpan2} \\
\det(\hat{P}_{k,3}^{\pm})
&= \frac{1}{\chi_{k}^{\mp}+\chi_{k}^{\pm}} \prod_{i=1}^{k-1} \frac{\chi_{k}^{\pm}-\chi_{i}^{\pm}}{\chi_{k}^{\pm}+\chi_{i}^{\pm}} \frac{\chi_{k}^{\mp}-\chi_{i}^{\pm}}{\chi_{k}^{\mp}+\chi_{i}^{\pm}} \prod_{i=k+1}^{N} \frac{\chi_{k}^{\pm}-\chi_{i}^{\mp}}{\chi_{k}^{\pm}+\chi_{i}^{\mp}}\frac{\chi_{k}^{\mp}-\chi_{i}^{\mp}}{\chi_{k}^{\mp}+\chi_{i}^{\mp}} \hat{\Delta}_k^{\pm},  \label{Pkexpan3} \\
	\det(\hat{P}_{k,4}^{\pm}) &= \frac{1}{\chi_{k}^{\pm}+\chi_{k}^{\pm}} \prod_{i=1}^{k-1} \left(\frac{\chi_{k}^{\pm}-\chi_{i}^{\pm}}{\chi_{k}^{\pm}+\chi_{i}^{\pm}}\right)^2 \prod_{i=k+1}^{N} \left(\frac{\chi_{k}^{\pm}-\chi_{i}^{\mp}}{\chi_{k}^{\pm}+\chi_{i}^{\mp}}\right)^2 \hat{\Delta}_k^{\pm},  \label{Pkexpan4}
\end{align}
\end{subequations}
and
\begin{align}
\det(\hat{P}_{k,l}^{*\pm}) =\det(\hat{P}_{k,l}^{\pm})\,\,\, (l=1,4),\quad \det(\hat{P}_{k,2}^{*\pm})= \frac{\chi_{k}^{\mp}}{\chi_{k}^{\pm}}\det(\hat{P}_{k,2}^{\pm}),\quad \det(\hat{P}_{k,3}^{*\pm})= \frac{\chi_{k}^{\pm}}{\chi_{k}^{\mp}}\det(\hat{P}_{k,3}^{\pm}),   \label{Pkexpan5}
\end{align}
where
\begin{align}\label{Deltak}
\hat{\Delta}_k^{\pm} =\begin{vmatrix}
\Big(\frac{1}{\chi_i^\pm + \chi_j^\pm}\Big)_{1\leq i \leq k-1, \atop 1\leq j \leq k-1}  &  \Big(\frac{1}{\chi_i^\pm + \chi_j^\mp}\Big)_{1\leq i \leq k-1, \atop k+1 \leq j \leq N}  \\
\Big(\frac{1}{\chi_i^\mp + \chi_j^\pm}\Big)_{k+1 \leq i \leq N, \atop 1\leq j \leq k-1}  &	 \Big(\frac{1}{\chi_i^\mp + \chi_j^\mp}\Big)_{k+1\leq i \leq N, \atop k+1\leq j \leq N}
\end{vmatrix}.
\end{align}
\end{lemma}

\beginproof
With $\det(\hat{P}_{k,1}^{\pm})$ as an example, by using the determinant properties, we have
\begin{align}
	\det(\hat{P}_{k,1}^{\pm}) & =
\left|
\begin{array}{ccccccc}
		\frac{1}{\chi_1^{\pm}+\chi_1^{\pm}} \frac{\chi_{k}^{\mp}-\chi_{1}^{\pm}}{\chi_{1}^{\pm}+\chi_{k}^{\mp}} & \cdots & \frac{1}{\chi_{1}^{\pm}+\chi_{k-1}^{\pm}} \frac{\chi_{k}^{\mp}-\chi_{k-1}^{\pm}}{\chi_{1}^{\pm}+\chi_{k}^{\mp}}
& \frac{1}{\chi_{1}^{\pm}+\chi_{k}^{\mp}} &  \cdots & \frac{1}{\chi_{1}^{\pm}+\chi_{N}^{\mp}} \frac{\chi_{k}^{\mp}-\chi_{N}^{\mp}}{\chi_{1}^{\pm}+\chi_{k}^{\mp}}\\
		\vdots  & \ddots &	\vdots & \vdots & \ddots & \vdots \\
		\frac{1}{\chi_{k-1}^{\pm}+\chi_{1}^{\pm}} \frac{\chi_{k}^{\mp}-\chi_{1}^{\pm}}{\chi_{k-1}^{\pm}+\chi_{k}^{\mp}}&\cdots&\frac{1}{\chi_{k-1}^{\pm}+\chi_{k-1}^{\pm}} \frac{\chi_{k}^{\mp}-\chi_{k-1}^{\pm}}{\chi_{k-1}^{\pm}+\chi_{k}^{\mp}}&\frac{1}{\chi_{k-1}^{\pm}+\chi_{k}^{\mp}}  & \cdots
& \frac{1}{\chi_{k-1}^{\pm}+\chi_{N}^{\mp}} \frac{\chi_{k}^{\mp}-\chi_{N}^{\mp}}{\chi_{k-1}^{\pm}+\chi_{k}^{\mp}}\\
		\frac{1}{\chi_{k}^{\mp}+\chi_{1}^{\pm}} \frac{\chi_{k}^{\mp}-\chi_{1}^{\pm}}{\chi_{k}^{\mp}+\chi_{k}^{\mp}}&\cdots&\frac{1}{\chi_{k}^{\mp}+\chi_{k-1}^{\pm}} \frac{\chi_{k}^{\mp}-\chi_{k-1}^{\pm}}{\chi_{k}^{\mp}+\chi_{k}^{\mp}}&\frac{1}{\chi_{k}^{\mp}+\chi_{k}^{\mp}}
& \cdots & \frac{1}{\chi_{k}^{\mp}+\chi_{N}^{\mp}} \frac{\chi_{k}^{\mp}-\chi_{N}^{\mp}}{\chi_{k}^{\mp}+\chi_{k}^{\mp}}
\\
\vdots  &  \ddots &	\vdots & \vdots  & \ddots  & \vdots \\
		\frac{1}{\chi_{N}^{\mp}+\chi_{1}^{\pm}} \frac{\chi_{k}^{\mp}-\chi_{1}^{\pm}}{\chi_{N}^{\mp}+\chi_{k}^{\mp}}&\cdots&\frac{1}{\chi_{N}^{\mp}+\chi_{k-1}^{\pm}} \frac{\chi_{k}^{\mp}-\chi_{k-1}^{\pm}}{\chi_{N}^{\mp}+\chi_{k}^{\mp}}&\frac{1}{\chi_{N}^{\mp}+\chi_{k}^{\mp}}  & \cdots
& \frac{1}{\chi_{N}^{\mp}+\chi_{N}^{\mp}} \frac{\chi_{k}^{\mp}-\chi_{N}^{\mp}}{\chi_{N}^{\mp}+\chi_{k}^{\mp}}
\end{array}
\right| \notag \\
	&=\frac{1}{\chi_{k}^{\mp}+\chi_{k}^{\mp}} \prod_{i=1}^{k-1} \frac{\chi_{k}^{\mp}-\chi_{i}^{\pm}}{\chi_{k}^{\mp}+\chi_{i}^{\pm}} \prod_{i=k+1}^{N} \frac{\chi_{k}^{\mp}-\chi_{i}^{\mp}}{\chi_{k}^{\mp}+\chi_{i}^{\mp}} \notag \\
& \quad\,\,\times
	\begin{vmatrix}
		\frac{1}{\chi_1^{\pm}+\chi_1^{\pm}} &\cdots&\frac{1}{\chi_{1}^{\pm}+\chi_{k-1}^{\pm}}& 1 & \cdots&\frac{1}{\chi_{1}^{\pm}+\chi_{N}^{\mp}}\\
		\vdots  & \ddots &	\vdots & \vdots & \ddots & \vdots \\
		 \frac{1}{\chi_{k-1}^{\pm}+\chi_{1}^{\pm}}&\cdots&\frac{1}{\chi_{k-1}^{\pm}+\chi_{k-1}^{\pm}}&1&\cdots&\frac{1}{\chi_{k-1}^{\pm}+\chi_{N}^{\mp}} \\
		 \frac{1}{\chi_{k}^{\mp}+\chi_{1}^{\pm}}&\cdots&\frac{1}{\chi_{k}^{\mp}+\chi_{k-1}^{\pm}}&1&\cdots&\frac{1}{\chi_{k}^{\mp}+\chi_{N}^{\mp}} \\
		\vdots  &  \ddots &	\vdots & \vdots & \ddots  & \vdots \\
		 \frac{1}{\chi_{N}^{\mp}+\chi_{1}^{\pm}}&\cdots&\frac{1}{\chi_{N}^{\mp}+\chi_{k-1}^{\pm}}&1&\cdots&\frac{1}{\chi_{N}^{\mp}+\chi_{N}^{\mp}}
	\end{vmatrix} \notag \\
	&= \frac{1}{\chi_{k}^{\mp}+\chi_{k}^{\mp}} \prod_{i=1}^{k-1} \frac{\chi_{k}^{\mp}-\chi_{i}^{\pm}}{\chi_{k}^{\mp}+\chi_{i}^{\pm}} \prod_{i=k+1}^{N} \frac{\chi_{k}^{\mp}-\chi_{i}^{\mp}}{\chi_{k}^{\mp}+\chi_{i}^{\mp}} \notag \\
	&\quad \,\,\times  \begin{vmatrix}
		\frac{1}{\chi_1^{\pm}+\chi_1^{\pm}} \frac{\chi_{k}^{\mp}-\chi_1^{\pm}}{\chi_{k}^{\mp}+\chi_{1}^{\pm}}&\cdots&\frac{1}{\chi_{1}^{\pm}+\chi_{k-1}^{\pm}} \frac{\chi_{k}^{\mp}-\chi_1^{\pm}}{\chi_{k}^{\mp}+\chi_{k-1}^{\pm}}& 0 & \cdots&\frac{1}{\chi_{1}^{\pm}+\chi_{N}^{\mp}} \frac{\chi_{k}^{\mp}-\chi_1^{\pm}}{\chi_{k}^{\mp}+\chi_{N}^{\mp}}\\
		\vdots  & \ddots &	\vdots & \vdots & \ddots & \vdots \\
		\frac{1}{\chi_{k-1}^{\pm}+\chi_{1}^{\pm}} \frac{\chi_{k}^{\mp}-\chi_{k-1}^{\pm}}{\chi_{k}^{\mp}+\chi_{1}^{\pm}}&\cdots&\frac{1}{\chi_{k-1}^{\pm}+\chi_{k-1}^{\pm}} \frac{\chi_{k}^{\mp}-\chi_{k-1}^{\pm}}{\chi_{k}^{\mp}+\chi_{k-1}^{\pm}}&0&\cdots&\frac{1}{\chi_{k-1}^{\pm}+\chi_{N}^{\mp}} \frac{\chi_{k}^{\mp}-\chi_{k-1}^{\pm}}{\chi_{k}^{\mp}+\chi_{N}^{\mp}}\\
		\frac{1}{\chi_{k}^{\mp}+\chi_{1}^{\pm}}&\cdots&\frac{1}{\chi_{k}^{\mp}+\chi_{k-1}^{\pm}}& 1 &\cdots&\frac{1}{\chi_{k}^{\mp}+\chi_{N}^{\mp}} \\
		\vdots  &  \ddots &	\vdots & \vdots & \ddots  & \vdots \\
		\frac{1}{\chi_{N}^{\mp}+\chi_{1}^{\pm}} \frac{\chi_{k}^{\mp}-\chi_N^{\mp}}{\chi_{k}^{\mp}+\chi_{1}^{\pm}}&\cdots&\frac{1}{\chi_{N}^{\mp}+\chi_{k-1}^{\pm}} \frac{\chi_{k}^{\mp}-\chi_N^{\mp}}{\chi_{k}^{\mp}+\chi_{k-1}^{\pm}}& 0 &\cdots&\frac{1}{\chi_{N}^{\mp}+\chi_{N}^{\mp}} \frac{\chi_{k}^{\mp}-\chi_N^{\mp}}{\chi_{k}^{\mp}+\chi_{N}^{\mp}}
	\end{vmatrix} \notag \\
	&=\frac{1}{\chi_{k}^{\mp}+\chi_{k}^{\mp}} \prod_{i=1}^{k-1} \frac{\chi_{k}^{\mp}-\chi_{i}^{\pm}}{\chi_{k}^{\mp}+\chi_{i}^{\pm}} \prod_{i=k+1}^{N} \frac{\chi_{k}^{\mp}-\chi_{i}^{\mp}}{\chi_{k}^{\mp}+\chi_{i}^{\mp}} \notag \\
	&\quad \,\,\times \begin{vmatrix}
		\frac{1}{\chi_1^{\pm}+\chi_1^{\pm}} \frac{\chi_{k}^{\mp}-\chi_1^{\pm}}{\chi_{k}^{\mp}+\chi_{1}^{\pm}}&\cdots&\frac{1}{\chi_{1}^{\pm}+\chi_{k-1}^{\pm}} \frac{\chi_{k}^{\mp}-\chi_1^{\pm}}{\chi_{k}^{\mp}+\chi_{k-1}^{\pm}}& \frac{1}{\chi_{1}^{\pm}+\chi_{k+1}^{\mp}} \frac{\chi_{k}^{\mp}-\chi_1^{\pm}}{\chi_{k}^{\mp}+\chi_{k+1}^{\mp}} & \cdots&\frac{1}{\chi_{1}^{\pm}+\chi_{N}^{\mp}} \frac{\chi_{k}^{\mp}-\chi_1^{\pm}}{\chi_{k}^{\mp}+\chi_{N}^{\mp}}\\
		\vdots  & \ddots &	\vdots & \vdots & \ddots & \vdots \\
		\frac{1}{\chi_{k-1}^{\pm}+\chi_{1}^{\pm}} \frac{\chi_{k}^{\mp}-\chi_{k-1}^{\pm}}{\chi_{k}^{\mp}+\chi_{1}^{\pm}}&\cdots&\frac{1}{\chi_{k-1}^{\pm}+\chi_{k-1}^{\pm}} \frac{\chi_{k}^{\mp}-\chi_{k-1}^{\pm}}{\chi_{k}^{\mp}+\chi_{k-1}^{\pm}}&\frac{1}{\chi_{k-1}^{\pm}+\chi_{k+1}^{\mp}} \frac{\chi_{k}^{\mp}-\chi_{k-1}^{\pm}}{\chi_{k}^{\mp}+\chi_{k+1}^{\mp}}&\cdots&\frac{1}{\chi_{k-1}^{\pm}+\chi_{N}^{\mp}} \frac{\chi_{k}^{\mp}-\chi_{k-1}^{\pm}}{\chi_{k}^{\mp}+\chi_{N}^{\mp}}\\
		\frac{1}{\chi_{k+1}^{\mp}+\chi_{1}^{\pm}} \frac{\chi_{k}^{\mp}-\chi_{k+1}^{\mp}}{\chi_{k}^{\mp}+\chi_{1}^{\pm}}&\cdots&\frac{1}{\chi_{k+1}^{\mp}+\chi_{k-1}^{\pm}} \frac{\chi_{k}^{\mp}-\chi_{k+1}^{\mp}}{\chi_{k}^{\mp}+\chi_{k-1}^{\pm}}& \frac{1}{\chi_{k+1}^{\mp}+\chi_{k+1}^{\mp}} \frac{\chi_{k}^{\mp}-\chi_{k+1}^{\mp}}{\chi_{k}^{\mp}+\chi_{k+1}^{\mp}} &\cdots&\frac{1}{\chi_{k+1}^{\mp}+\chi_{N}^{\mp}} \frac{\chi_{k}^{\mp}-\chi_{k+1}^{\mp}}{\chi_{k}^{\mp}+\chi_{N}^{\mp}} \\
		\vdots  &  \ddots &	\vdots & \vdots & \ddots  & \vdots \\
		\frac{1}{\chi_{N}^{\mp}+\chi_{1}^{\pm}} \frac{\chi_{k}^{\mp}-\chi_N^{\mp}}{\chi_{k}^{\mp}+\chi_{1}^{\pm}}&\cdots&\frac{1}{\chi_{N}^{\mp}+\chi_{k-1}^{\pm}} \frac{\chi_{k}^{\mp}-\chi_N^{\mp}}{\chi_{k}^{\mp}+\chi_{k-1}^{\pm}}& \frac{1}{\chi_{N}^{\mp}+\chi_{k+1}^{\mp}} \frac{\chi_{k}^{\mp}-\chi_N^{\mp}}{\chi_{k}^{\mp}+\chi_{k+1}^{\mp}} &\cdots&\frac{1}{\chi_{N}^{\mp}+\chi_{N}^{\mp}} \frac{\chi_{k}^{\mp}-\chi_N^{\mp}}{\chi_{k}^{\mp}+\chi_{N}^{\mp}}
	\end{vmatrix} \notag \\
	&= \frac{1}{\chi_{k}^{\mp}+\chi_{k}^{\mp}} \prod_{i=1}^{k-1} \left(\frac{\chi_{k}^{\mp}-\chi_{i}^{\pm}}{\chi_{k}^{\mp}+\chi_{i}^{\pm}}\right)^2 \prod_{i=k+1}^{N} \left(\frac{\chi_{k}^{\mp}-\chi_{i}^{\mp}}{\chi_{k}^{\mp}+\chi_{i}^{\mp}}\right)^2 \hat{\Delta}_k^{\pm},
\end{align}
Following the same procedure, one can prove that Eqs.~\eref{Pkexpan2}--\eref{Pkexpan4} are also satisfied.

On the other hand,  we factor out the factors $ \frac{1}{\chi^{\pm}_1}, \cdots, \frac{1}{\chi^{\pm}_{k-1}},  \frac{1}{\chi^{\mp}_{k}},  \cdots, \frac{1}{\chi^{\mp}_N} $ from the first to the $N$-th rows for $\det(\hat{P}_{k,1}^{*\pm})$ and $\det(\hat{P}_{k,3}^{*\pm})$,  the factors $ \frac{1}{\chi^{\pm}_1}, \cdots,  \frac{1}{\chi^{\pm}_{k}},  \frac{1}{\chi^{\mp}_{k+1}}, \cdots, \frac{1}{\chi^{\mp}_N} $  from the first to the $N$-th rows for $\det(\hat{P}_{k,2}^{*\pm})$ and $\det(\hat{P}_{k,4}^{*\pm})$, the factors $ \chi^{\pm}_1, \cdots, \chi^{\pm}_{k-1},  \chi^{\mp}_{k},  \cdots, \chi^{\mp}_N $ from the first to the $N$-th columns for $\det(\hat{P}_{k,1}^{*\pm})$ and $\det(\hat{P}_{k,2}^{*\pm})$. Meanwhile, we extract the factors $ \chi^{\pm}_1, \cdots, \chi^{\pm}_{k},  \chi^{\mp}_{k+1},  \cdots, \chi^{\mp}_N $ from the first to the $N$-th columns for $\det(\hat{P}_{k,3}^{*\pm})$ and $\det(\hat{P}_{k,4}^{*\pm})$. Finally, this immediately yields Eq.~\eref{Pkexpan5}. \hfill \endproof

\begin{lemma}\label{Lemma:a2}
The determinants of $\breve{P}_{1}^\pm$, $\breve{P}_{1}^{*\pm}$, $\breve{P}_{k,l}^{-}$ and $\breve{P}_{k,l}^{*-}$ $(2\leq k\leq N, 1\leq l\leq 4)$ in Eqs.~\eref{k11} and~\eref{M11} can be expanded as
\begin{subequations}
\begin{align}
	&\det(\breve{P}_{1}^\pm) = \left[ \frac{1}{\chi_{1}^+ + \chi_{1}^+} \prod_{i=2}^{N} \left(\frac{\chi_{1}^{+}-\chi_{i}^{\mp}}{\chi_{1}^{+}+\chi_{i}^{\mp}}\right)^2 - \frac{\mathrm{i}}{4b} e^{2\theta_1} \right] \breve{\Delta}_1^{\pm}, \label{bp1xa} \\
   &\det(\breve{P}_{1}^{*\pm}) = \left[ \frac{1}{\chi_{1}^+ + \chi_{1}^+} \prod_{i=2}^{N} \left(\frac{\chi_{1}^{+}-\chi_{i}^{\mp}}{\chi_{1}^{+}+\chi_{i}^{\mp}}\right)^2 + \frac{\mathrm{i}}{4b} e^{2\theta_1} \right] \breve{\Delta}_1^{\pm}, \label{bp1xb} \\
  &\det(\breve{P}_{k,1}^{-}) = \frac{1}{\chi_{k}^{+}+\chi_{k}^{+}} \prod_{i=2}^{k-1} \left(\frac{\chi_{k}^{+}-\chi_{i}^{-}}{\chi_{k}^{+}+\chi_{i}^{-}}\right)^2 \prod_{i=k+1}^{N} \left(\frac{\chi_{k}^{+}-\chi_{i}^{+}}{\chi_{k}^{+}+\chi_{i}^{+}}\right)^2 \breve{\Delta}_k^{-}, \label{bpk1}\\
			&\det(\breve{P}_{k,2}^{-}) = \frac{1}{\chi_{k}^{-}+\chi_{k}^{+}} \prod_{i=2}^{k-1} \frac{\chi_{k}^{+}-\chi_{i}^{-}}{\chi_{k}^{+}+\chi_{i}^{-}}\frac{\chi_{k}^{-}-\chi_{i}^{-}}{\chi_{k}^{-}+\chi_{i}^{-}} \prod_{i=k+1}^{N} \frac{\chi_{k}^{+}-\chi_{i}^{+}}{\chi_{k}^{+}+\chi_{i}^{+}}\frac{\chi_{k}^{-}-\chi_{i}^{+}}{\chi_{k}^{-}+\chi_{i}^{+}} \breve{\Delta}_k^{-}, \label{bpk2} \\
			&\det(\breve{P}_{k,3}^{-}) = \frac{1}{\chi_{k}^{+}+\chi_{k}^{-}} \prod_{i=2}^{k-1} \frac{\chi_{k}^{-}-\chi_{i}^{-}}{\chi_{k}^{-}+\chi_{i}^{-}} \frac{\chi_{k}^{+}-\chi_{i}^{-}}{\chi_{k}^{+}+\chi_{i}^{-}} \prod_{i=k+1}^{N} \frac{\chi_{k}^{-}-\chi_{i}^{+}}{\chi_{k}^{-}+\chi_{i}^{+}}\frac{\chi_{k}^{+}-\chi_{i}^{+}}{\chi_{k}^{+}+\chi_{i}^{+}} \breve{\Delta}_k^{-}, \label{bpk3} \\
			&\det(\breve{P}_{k,4}^{-}) = \frac{1}{\chi_{k}^{-}+\chi_{k}^{-}} \prod_{i=2}^{k-1} \left(\frac{\chi_{k}^{-}-\chi_{i}^{-}}{\chi_{k}^{-}+\chi_{i}^{-}}\right)^2 \prod_{i=k+1}^{N} \left(\frac{\chi_{k}^{-}-\chi_{i}^{+}}{\chi_{k}^{-}+\chi_{i}^{+}}\right)^2 \breve{\Delta}_k^{-}, \label{bpk4}
		\end{align}
	\end{subequations}
	and
	\begin{align}
		\det(\breve{P}_{k,i}^{*-}) =\det(\breve{P}_{k,i}^{-})\,\,\, (i=1,4),\quad \det(\breve{P}_{k,2}^{*-})= \frac{\chi_{k}^{+}}{\chi_{k}^{-}}\det(\breve{P}_{k,2}^{-}),\quad \det(\breve{P}_{k,3}^{*-})= \frac{\chi_{k}^{-}}{\chi_{k}^{+}}\det(\breve {P}_{k,3}^{-}),  \label{bpkxf}
	\end{align}
where $\breve{\Delta}_1^{\pm}=\hat{\Delta}_1^{\pm}$, and $\breve{\Delta}_k^{-}$ ($2\leq k\leq N$) are the minors of $\hat{\Delta}_k^{-}$ obtained by deleting their first row and first column.
\end{lemma}

\beginproof
\iffalse
\begin{align}
\det(\breve{P}_{1}^{\pm}) =
		-\frac{\mathrm{i}}{4b} e^{2\theta_1} + \frac{1}{\chi_1^+ + \chi_1^+} & \frac{1}{\chi_1^+ + \chi_2^{\mp}} & \cdots & \frac{1}{\chi_1^+ + \chi_N^{\mp}}
\end{align}
Then, applying Lemma~\ref{Lemma:a1} to the above determinants,
\begin{align}
\det(\breve{P}_{1}^{\pm})  = \frac{1}{\chi_2^{\mp} + \chi_1^+} & \frac{1}{\chi_2^{\mp} + \chi_2^{\mp}} &\cdots & \frac{1}{\chi_2^{\mp} + \chi_N^{\mp}} \\
		\vdots & \vdots & \ddots & \vdots \\
		\frac{1}{\chi_N^{\mp} + \chi_1^+} & \frac{1}{\chi_N^{\mp} + \chi_2^{\mp}} & \cdots & \frac{1}{\chi_N^{\mp} + \chi_N^{\mp}}
	 \notag
\end{align}
\begin{align}
\det(\breve{P}_{1}^{\pm} ) = \frac{1}{\chi_1^+ + \chi_1^+} \prod_{i=2}^{N} \left( \frac{\chi_1^+-\chi_i^{\mp}}{\chi_1^++\chi_i^{\mp}} \right)^2 \tilde{\Delta}_1^{\pm} - \frac{\mathrm{i}}{4b} e^{2\theta_1} \tilde{\Delta}_1^{\pm }
\end{align}
\fi
For $\det( \breve{P}_{1}^\pm)$ and $\det(\breve{P}_{1}^{*\pm})$, they can be decomposed into
\begin{align}
& \det(\breve{P}_{1}^{\pm})= \begin{vmatrix}
		-\frac{\mathrm{i}}{4b} e^{2\theta_1}  & \frac{1}{\chi_1^+ + \chi_2^{\mp}} & \cdots & \frac{1}{\chi_1^+ + \chi_N^{\mp}} \\
		0 & \frac{1}{\chi_2^{\mp} + \chi_2^{\mp}} &\cdots & \frac{1}{\chi_2^{\mp} + \chi_N^{\mp}} \\
		\vdots & \vdots & \ddots & \vdots \\
		0 & \frac{1}{\chi_N^{\mp} + \chi_2^{\mp}} & \cdots & \frac{1}{\chi_N^{\mp} + \chi_N^{\mp}}	
	\end{vmatrix}
	+\begin{vmatrix}
		\frac{1}{\chi_1^+ + \chi_1^+} & \frac{1}{\chi_1^+ + \chi_2^{\mp}} & \cdots & \frac{1}{\chi_1^+ + \chi_N^{\mp}} \\
		\frac{1}{\chi_2^{\mp} + \chi_1^+} & \frac{1}{\chi_2^{\mp} + \chi_2^{\mp}} &\cdots & \frac{1}{\chi_2^{\mp} + \chi_N^{\mp}} \\
		\vdots & \vdots & \ddots & \vdots \\
		\frac{1}{\chi_N^{\mp} + \chi_1^+} & \frac{1}{\chi_N^{\mp} + \chi_2^{\mp}} & \cdots & \frac{1}{\chi_N^{\mp} + \chi_N^{\mp}}
	\end{vmatrix}, \\
& \det(\breve{P}_{1}^{*\pm})=
\begin{vmatrix}
\frac{\mathrm{i}}{4b} e^{2\theta_1}  & \frac{1}{\chi_1^+ + \chi_2^{\mp}}\frac{\chi_2^{\mp}}{\chi_1^+} & \cdots & \frac{1}{\chi_1^+ + \chi_N^{\mp}}\frac{\chi_N^{\mp}}{\chi_1^+} \\
		0 & \frac{1}{\chi_2^{\mp} + \chi_2^{\mp}}\frac{\chi_2^{\mp}}{\chi_2^{\mp}} & \cdots & \frac{1}{\chi_2^{\mp} + \chi_N^{\mp}}\frac{\chi_N^{\mp}}{\chi_2^{\mp}} \\
		\vdots & \vdots & \ddots & \vdots \\
		0 & \frac{1}{\chi_N^{\mp} + \chi_2^{\mp}}\frac{\chi_2^{\mp}}{\chi_N^{\mp}}  & \cdots & \frac{1}{\chi_N^{\mp} + \chi_N^{\mp}}\frac{\chi_N^{\mp}}{\chi_N^{\mp}}	
\end{vmatrix}
+
\begin{vmatrix}
\frac{1}{\chi_1^+ + \chi_1^+}\frac{\chi_1^+}{\chi_1^+} & \frac{1}{\chi_1^+ + \chi_2^{\mp}}\frac{\chi_2^{\mp}}{\chi_1^+} & \cdots & \frac{1}{\chi_1^+ + \chi_N^{\mp}}\frac{\chi_N^{\mp}}{\chi_1^+} \\
\frac{1}{\chi_2^{\mp} + \chi_1^+}\frac{\chi_1^+}{\chi_2^{\mp}} & \frac{1}{\chi_2^{\mp} + \chi_2^{\mp}}\frac{\chi_2^{\mp}}{\chi_2^{\mp}} &\cdots & \frac{1}{\chi_2^{\mp} + \chi_N^{\mp}}\frac{\chi_N^{\mp}}{\chi_2^{\mp}} \\
		\vdots & \vdots & \ddots & \vdots \\
\frac{1}{\chi_N^{\mp} + \chi_1^+}\frac{\chi_1^+}{\chi_N^{\mp}} & \frac{1}{\chi_N^{\mp} + \chi_2^{\mp}}\frac{\chi_2^{\mp}}{\chi_N^{\mp}}	 & \cdots & \frac{1}{\chi_N^{\mp} + \chi_N^{\mp}}\frac{\chi_N^{\mp}}{\chi_N^{\mp}}	
\end{vmatrix}.
\end{align}
Then, applying the expansions of $\det(\hat{P}_{1,4}^+), \det(\hat{P}_{1,4}^{*+}), \det(\hat{P}_{1,1}^-), \det(\hat{P}_{1,1}^{*-})$ as given in Lemma~\ref{Lemma:a1} to the above determinants, we immediately obtain Eqs.~\eref{bp1xa} and~\eref{bp1xb}.

On the other hand, following a similar procedure in Lemma~\ref{Lemma:a1}, we can prove that
$\det(\breve{P}_{k,l}^{-})$ and $\det(\breve{P}_{k,l}^{*-})$ $(2\leq k\leq N, 1\leq l\leq 4)$ have the expansions as given in Eqs.~\eref{bpk1}--\eref{bpk4} and~\eref{bpkxf}. \hfill \endproof

\begin{lemma}\label{Lemma:a3}
For $\Pi_k^{\pm}$ in Eq.~\eref{Pik+-} and $\Xi_k^{\pm}$ in Eqs.~\eref{Xi1} and~\eref{Xik}, they satisfy the following identities:
\begin{align}\label{Pik}
	\Pi_k^{+} =\Pi_k^{-}, \quad 1\le k \le N,
\end{align}
and
\begin{align}
\Xi_k^{-} = \frac{|b|-\beta_{k}}{|b|+\beta_{k}}\, \Xi_k^{+},  \quad 2\le k \le N.
\end{align}
\end{lemma}

\beginproof
First, the identities $\Pi_k^+= \Pi_k^{-}\,  (k \ge 1)$ directly result from
\begin{align}
& \frac{\chi_{k}^{-}-\chi_{i}^{+}}{\chi_{k}^{-}+\chi_{i}^{+}}
\frac{\chi_{k}^{+}+\chi_{i}^{+}}{\chi_{k}^{+}-\chi_{i}^{+}}
\frac{\chi_{k}^{-}-\chi_{i}^{-}}{\chi_{k}^{-}+\chi_{i}^{-}}
\frac{\chi_{k}^{+}+\chi_{i}^{-}}{\chi_{k}^{+}-\chi_{i}^{-}}=1,  \quad 1\leq  i  \leq k-1,  \\
& \frac{\chi_{k}^{+}-\chi_{i}^{-}}{\chi_{k}^{+}+\chi_{i}^{-}}
\frac{\chi_{k}^{-}+\chi_{i}^{-}}{\chi_{k}^{-}-\chi_{i}^{-}} \frac{\chi_{k}^{+}-\chi_{i}^{+}}{\chi_{k}^{+}+\chi_{i}^{+}}
\frac{\chi_{k}^{-}+\chi_{i}^{+}}{\chi_{k}^{-}-\chi_{i}^{+}}=1,  \quad k+1 \leq  i \leq N.
\end{align}
Second, because of $\Xi_k^+= \Pi_k^{\pm}$ and $\lambda^2_k+4\beta^2_k=4b^2$, we  compare $\Pi_k^{-}$ and $\Xi_k^{-} \, (2\le k \le N) $ in Eqs.~\eref{Pik+-} and~\eref{Xik}, yielding
that
\begin{align}
%\Xi_k^+=\Pi_k^+, \text{and}
\Xi_k^-= \frac{\chi_{k}^{+}+\chi_{1}^{-}}{\chi_{k}^{+}-\chi_{1}^{-}}
\frac{\chi_{k}^{-}-\chi_{1}^{-}}{\chi_{k}^{-}+\chi_{1}^{-}} \Pi_k^-
=\frac{|b|-\beta_{k}}{|b|+\beta_{k}} \, \Xi_k^{+}, \quad 2\le k \le N.
\end{align}
\hfill \endproof

\end{CJK}


\begin{thebibliography}{99}


%\bibitem{Grimshaw2004}
%R. Grimshaw, E. Pelinovsky, T. Talipova and A. Kurkin, Simulation of the transformation of internal solitary waves on oceanic shelves, J. Phys. Oceanogr. 34 (2004) 2774-2779.

%\bibitem{Russell1895}
%Russell, J. S.: \emph{The Wave of Translation in the Oceans of Water, Air and Ether}. Nature  {\bf 32}, 546-547 (1895)

\bibitem{KdV1895}
Korteweg, D. J., de Vries, G.: On the change of form of long waves advancing in a rectangular canal, and on a new type of long stationary waves. Phil. Mag. {\bf 39}, 422-443 (1895)

\bibitem{WhithamGB1974}
Whitham, G. B.: \emph{Linear and Nonlinear Waves}. John Wiley and Sons, New York (1974)

\bibitem{Benney1966}
Benney, D. J.: Long non-linear waves in fluid flows. J. Math. Phys. {\bf45}, 52-63 (1966)

\bibitem{Ono1992}
Ono, H.: Soliton fission in anharmonic lattices with reflectionless inhomogeneity. J. Phys. Soc. Jpn. {\bf61}, 4336-4343 (1992)

\bibitem{Kakutani1969}
Kakutani, T., Ono, H.: Weak non-linear hydromagnetic waves in a cold collision-free plasma. J. Phys. Soc. Jpn. {\bf26}, 1305-1318 (1969)

\bibitem{Komatsu1995}
Komatsu, T. S., Sasa, S.-I.: Kink soliton characterizing traffic congestion. Phys. Rev. E {\bf52}, 5574-5582 (1995)


\bibitem{Grimshaw1997}
Grimshaw, R., Pelinovsky, E., Talipova, T.: The modified Korteweg-de Vries equation in the theory of large-amplitude internal waves.
Nonlinear Processes Geophys. {\bf4}, 237-250 (1997)


\bibitem{Kakutani1978}
Kakutani, T., Yamasaki, N.: Solitary waves on a two-layer fluid. J. Phys. Soc. Jpn. {\bf45}, 674-679 (1978)

\bibitem{Faddeev2007}
Faddeev, L. D., Takhtajan, L. A.: \emph{Hamiltonian Methods in the Theory of Solitons}. Springer, Berlin Heidelberg (2007)

\bibitem{Lax1968}
Lax, P. D.: Integrals of nonlinear equations of evolution and solitary waves. Commun. Pure Appl. Math. {\bf21}, 467-490 (1968)

\bibitem{Wadati1975}
Wadati, M.: Wave propagation in nonlinear lattice. I. J. Phys. Soc. Jpn. {\bf38}, 673-680 (1975)

\bibitem{Miura1968}
Miura, R. M., Gardner, C. S., Kruskal, M. D.: Korteweg-de Vries equation and generalizations. II. Existence of conservation laws and constants of motion. J. Math. Phys. {\bf9}, 1204-1209 (1968)

\bibitem{Wadati1973}
Wadati, M.: The modified Korteweg-de Vries equation. J. Phys. Soc. Jpn. {\bf34}, 1289-1296 (1973)

\bibitem{Wadati1982}
Wadati, M., Ohkuma, K.: Multiple-pole solutions of the modified Korteweg-de Vries equation. J. Phys. Soc. Jpn. {\bf51}, 2029-2035 (1982)

\bibitem{Gardner1967}
Gardner, C. S., Greene, J. M., Kruskal, M. D., et al.: Method for solving the Korteweg-de Vries equation. Phys. Rev. Lett. {\bf19}, 1095-1097 (1967)

\bibitem{Hirota1972}
Hirota, R.: Exact solution of the modified Korteweg-de Vries equation for multiple collisions of solitons. J. Phys. Soc. Jpn. {\bf33}, 1456-1458 (1972)

\bibitem{Perelman1974a}
Perel'man, T. L., Fridman, A. Kh., El'yashevich, M. M.: A modified Korteweg-de Vries equation in electrohydrodynamics. Sov. Phys. JETP {\bf39}, 643-646 (1974)

\bibitem{Perelman1974b}
Perel'man, T. L., Fridman, A. Kh., El'yashevich, M. M.: On the relationship between the $N$-soliton solution of the modified Korteweg-de Vries equation and the KdV equation solution. Phys. Lett. A {\bf47}, 321-323 (1974)


\bibitem{Ono1976a}
Ono, H.: Solitons on a background and a shock wave. J. Phys. Soc. Jpn. {\bf40}, 1487-1497 (1976)



\bibitem{Pelinovsky1997}
Pelinovsky, D., Grimshaw, R.: Structural transformation of eigenvalues for a perturbed algebraic soliton potential. Phys. Lett. A {\bf229}, 165-172 (1997)


\bibitem{Slyunyaev2001}
Slyunyaev, A. V.: Dynamics of localized waves with large amplitude in a weakly dispersive medium with a quadratic and positive cubic nonlinearity. J. Exp. Theor. Phys. {\bf92}, 529-534 (2001)

\bibitem{Didenkulova2020sym}
Didenkulova, E. G., Pelinovsky, E. N.: Breather's properties within the framework of the modified Korteweg-de Vries equation. Symmetry {\bf12}, 638 (2020)


\bibitem{Slyunyaev1999}
Slyunyaev, A. V., Pelinovski, E. N.:  Dynamics of large-amplitude solitons. J. Exp. Theor. Phys. {\bf 89}, 173-181 (1999)



\bibitem{Satsuma1979}
Satsuma, J.: A Wronskian representation of $N$-soliton solutions of nonlinear evolution equations. J. Phys. Soc. Jpn. {\bf46}, 359-360 (1979)


%\bibitem{Au-Yeung1984}
%T. Au-Yeung, P. Fung, C. Au, Modified KdV solitons with non-zero vacuum
%parameter obtainable from the ZS-AKNS inverse method, J. Phys. A 17 (1984) 1425.

\bibitem{AuYeung1984}
Au-Yeung, T. C., Fung, P. C. W., Au, C.: Modified KdV solitons with non-zero vacuum parameter obtainable from the ZS-AKNS inverse method. J. Phys. A {\bf17}, 1425-1436 (1984)


\bibitem{Alejo2012}
Alejo, M. A.: Focusing mKdV breather solutions with nonvanishing boundary condition by the inverse scattering method. J. Nonlinear Math. Phys. {\bf19}, 119-135 (2012)

\bibitem{Zhang2020}
Zhang, G. Q., Yan, Z. Y.: Focusing and defocusing mKdV equations with nonzero boundary conditions: inverse scattering transforms and soliton interactions. Physica D {\bf410}, 132521 (2020)

\bibitem{Zhang2014}
Zhang, D. J., Zhao, S. L., Sun, Y. Y., et al.: Solutions to the modified Korteweg-de Vries equation. Rev. Math. Phys. {\bf26}, 1430006 (2014)


\bibitem{Chen2018}
Chen, J., Pelinovsky, D. E.: Rogue periodic waves of the modified KdV equation. Nonlinearity {\bf31}, 1955-1980 (2018)

\bibitem{Ling2023}
Ling, L., Sun, X.: The multi elliptic-localized solutions and their asymptotic behaviors for the mKdV equation. Stud. Appl. Math. {\bf150}, 135-183 (2023)

\bibitem{Mucalica2024}
Mucalica, A., Pelinovsky, D. E.: Dark breathers on a snoidal wave background in the defocusing mKdV equation. Lett. Math. Phys. {\bf114}, 100 (2024)


\bibitem{Pelinovsky2026}
Pelinovsky, D. E., Weikard, R.: Bright and dark breathers on an elliptic wave in the defocusing mKdV equation. Stud. Appl. Math. {\bf156}, e70170 (2026)

\bibitem{Yan2008}
Yan, Z.: New binary travelling-wave periodic solutions for the modified KdV equation. Phys. Lett. A {\bf372}, 969-977 (2008)

\bibitem{WangDS2026a}
Wang, D. S., Zhu, D. H., Zhu, X. D.: Genus two KdV soliton gases and their long-time asymptotics. Forum Math. Sigma {\bf14}, e57 (2026)

\bibitem{Ozawa2026}
Ozawa, T., Tian, S. F., Wu, Z. J.: Orbital stability of dark solitons for the modified Korteweg-de Vries hierarchy with nonzero boundary conditions. Math. Ann. {\bf394}, 23 (2026)

\bibitem{Fan2025}
Zhang, Z. C., Xu, T. Y., Fan, E. G.: Soliton resolution and asymptotic stability of $N$-soliton solutions for the defocusing mKdV equation with a non-vanishing background. Physica D {\bf472}, 134526 (2025)

\bibitem{PelinovskyOE2000}
%E. N. Pelinovsky, O. E. Polukhina, and K. Lamb, %
%Okeanologiya {\bf 40}, 805 (2000).
 Pelinovsky, E. N., Polukhina, O. E.,  and Lamb, K.:  Nonlinear internal waves in ocean stratified in density and flow,  Oceanology {\bf40}, 757-766 (2000)

\bibitem{GrimshawEP2010}
 Grimshaw, R.,  Pelinovsky,  E.,   Talipova, T.,   Kurkina, O.: Internal solitary waves: propagation, deformation, and disintegration. Nonlin. Processes Geophys. {\bf 17}, 633-649 (2010)



\bibitem{ZAK1971}
Zakharov, V. E.: Kinetic equation for solitons. Sov. Phys. JETP {\bf33}, 538-541 (1971)

\bibitem{EI2003PLA}
El, G. A.: The thermodynamic limit of the Whitham equations. Phys. Lett. A {\bf311}, 374-383 (2003)

\bibitem{EI2005PRL}
El, G. A., Kamchatnov, A. M.: Kinetic equation for a dense soliton gas. Phys. Rev. Lett. {\bf95}, 204101 (2005)

\bibitem{Zakharov2009}
Zakharov, V. E.: Turbulence in integrable systems. Stud. Appl. Math. {\bf122}, 219-234 (2009)

\bibitem{Agafontsev2015}
Agafontsev, D. S., Zakharov, V. E.: Integrable turbulence and formation of rogue waves. Nonlinearity {\bf28}, 2791-2821 (2015)

\bibitem{Suret2024}
Suret, P., Randoux, S., Gelash, A., et al.: Soliton gas: theory, numerics and experiments. Phys. Rev. E {\bf109}, 061001 (2024)


%\bibitem{Suret2020PRL}
%Suret, P., Tikan, A., Bonnefoy, F., et al.: Nonlinear spectral synthesis of soliton gas in deep-water surface gravity waves. Phys. Rev. Lett. {\bf125}, 264101 (2020)


%\bibitem{EI2021JSM}
%El, G. A.: Soliton gas in integrable dispersive hydrodynamics. J. Stat. Mech. {\bf2021}, 114001 (2021)

%\bibitem{WFD2022}
%Tovbis, A., Wang, F. D.: Recent developments in spectral theory of the focusing NLS soliton and breather gases: the thermodynamic limit of average densities, fluxes and certain meromorphic differentials; periodic gases. J. Phys. A {\bf55}, 424006 (2022)

\bibitem{Slunyaev2022}
Slunyaev, A. V., Tarasova, T. V.: Statistical properties of extreme soliton collisions. Chaos {\bf32}, 101102 (2022)

\bibitem{WangDS2026b}
Wang, D. S., Wen, D.: Long-time asymptotics of the defocusing mKdV equation with step initial data. J. Differ. Equations {\bf454}, 113952 (2026)

\bibitem{ZXF2024}
Zhang, X. F., Xu, T., Li, M., et al.: Dynamical and statistical features of soliton interactions in the focusing Gardner equation. Chaos {\bf34}, 043129 (2024)

\bibitem{LiXu2024}
Li, M., Zhu, X. Z., Xu, T.: Integrable turbulence and statistical characteristics of chaotic wave field in the Kundu-Eckhaus equation. Phys. Rev. E {\bf109}, 014204 (2024)



\bibitem{Girotti2023}
Girotti, M., Grava, T., Jenkins, R., et al.: Soliton versus the gas: Fredholm determinants, analysis, and the rapid oscillations behind the kinetic equation. Commun. Pure Appl. Math. {\bf76}, 3233-3299 (2023)



\bibitem{Zhang2025}
Zhang, X. E., Ling, L. M.: A modified Korteweg-de Vries equation soliton gas on a nonzero background. Physica D {\bf482}, 134890 (2025)


\bibitem{Pelinovsky2015RQE}
Pelinovsky, E. N., Shurgalina, E. G.: Two-soliton interaction within the framework of the modified Korteweg-de Vries equation. Radiophys. Quantum Electron. {\bf57}, 737-744 (2015)

\bibitem{Didenkulova2020SB}
Didenkulova, E., Pelinovsky, E. N.: Soliton-breather interaction: the modified Korteweg-de Vries equation framework. Symmetry {\bf12}, 1445 (2020)

\bibitem{Shurgalina2016PLA}
Shurgalina, E. G., Pelinovsky, E. N.: Nonlinear dynamics of a soliton gas: modified Korteweg-de Vries equation framework. Phys. Lett. A {\bf380}, 2049-2053 (2016)

\bibitem{Pelinovsky2016DP}
Pelinovsky, E. N., Shurgalina, E. G.: Formation of freak waves in a soliton gas described by the modified Korteweg-de Vries equation. Dokl. Phys. {\bf61}, 423-426 (2016)

\bibitem{Slunyaev2016}
Slunyaev, A. V., Pelinovsky, E. N.: Role of multiple soliton interactions in the generation of rogue waves: the modified Korteweg-de Vries framework. Phys. Rev. Lett. {\bf117}, 214501 (2016)

\bibitem{Diden2019a}
Didenkulova, E. G.: Numerical modeling of soliton turbulence within the focusing Gardner equation: Rogue wave emergence.
Physica D {\bf 399}, 35-41 (2019)

\bibitem{Diden2019b}
Didenkulova, E. G., Pelinovsky, E. N.: The role of a thick soliton in the dynamics of the soliton gas within the framework of the Gardner equation. Radiophys. Quantum Electron. {\bf  61}, 623-632 (2019)

\bibitem{LiXu2015}
Li, M., Xu, T.: Dark and antidark soliton interactions in the nonlocal nonlinear Schr\"{o}dinger equation with the self-induced parity-time-symmetric potential. Phys. Rev. E {\bf91}, 033202 (2015)

\bibitem{LiXu2019}
Xu, T., Lan, S., Li, M., et al.: Mixed soliton solutions of the defocusing nonlocal nonlinear Schr\"{o}dinger equation. Physica D {\bf390}, 47-61 (2019)

\bibitem{LiXu2021}
Xu, T., Li, L. L., Li, M., et al.: Rational solutions of the defocusing non-local nonlinear Schr\"{o}dinger equation: asymptotic analysis and soliton interactions. Proc. R. Soc. A {\bf477}, 20210512 (2021)


\bibitem{LingLM2016}
Ling, L. M., Feng, B. F., Zhu, Z. N.: Multi-soliton, multi-breather and higher order rogue wave solutions to the complex short pulse equation. Physica D {\bf327}, 13-29 (2016)

\bibitem{Gelash2018}
Gelash, A. A., Agafontsev, D. S.: Strongly interacting soliton gas and formation of rogue waves. Phys. Rev. E {\bf98}, 042210 (2018)

%\bibitem{Wu2025}
%Wu, X. H., Gao, Y. T.: Multi-breather asymptotics for a nonlinear Schr\"{o}dinger equation arising in oceanography, plasma physics, Bose-Einstein condensation and fiber optics. Math. Comput. Simul. {\bf235}, 85-94 (2025)

\bibitem{Matveev1992a}
Matveev, V. B.: Generalized Wronskian formula for solutions of the KdV equations: first applications. Phys. Lett. A {\bf166}, 205-208 (1992)

\bibitem{Matveev1992b}
Matveev, V. B.: Positon-positon and soliton-positon collisions: KdV case. Phys. Lett. A {\bf166}, 209-212 (1992)


%\bibitem{Slunyaev2023}
%Tarasova, T. V., Slunyaev, A. V.: Properties of synchronous collisions of solitons in the Korteweg-de Vries equation. Commun. Nonlinear Sci. Numer. Simul. {\bf118}, 107048 (2023)




\iffalse

\bibitem{VEZAB}
Zakharov, V. E., Shabat, A. B.: Exact theory of two-dimensional self-focusing and one-dimensional self-modulation of waves in nonlinear media. Sov. Phys. JETP {\bf34}, 62 (1972)

\bibitem{Lai2001}
Lai, D. W. C., Chow, K. W.: Coalescence of ripplons, breathers, dromions and dark solitons. J. Phys. Soc. Jpn. {\bf70}, 666-677 (2001)




%\bibitem{Hirota1972}
%Hirota R. Exact Solution of the Modified Korteweg-de Vries Equation for Multiple Collisions of Solitons. J. Phys. Soc. Jpn. {\bf 33}, 1456-1458 (1972)

\bibitem{Zhao2024}
Zhao, Y., Zhu, D.: A Riemann-Hilbert approach for the focusing and defocusing mKdV equation with asymmetric boundary conditions in few-cycle pulses. Eur. Phys. J. Plus {\bf139}, 603 (2024)



\bibitem{Wu2008}
Wu, H., Zeng, Y., Fan, T.: Complexitons of the modified KdV equation by Darboux transformation. Appl. Math. Comput. {\bf196}, 501-510 (2008)



\bibitem{Nimmo1984}
Nimmo, J. J. C., Freeman, N. C.: The use of B\"{a}cklund transformations in obtaining $N$-soliton solutions in Wronskian form. J. Phys. A {\bf17}, 1415-1424 (1984)

\bibitem{Lu2006}
L\"{u}, L. L., Hao, H. H., Bi, J. B., et al.: Double Wronskian solution to the modified Korteweg-de Vries equation. J. Shanghai Univ. (Nat. Sci.) {\bf12}, 383-388 (2006)

\bibitem{Ankiewicz2018}
Ankiewicz, A., Akhmediev, N.: Rogue wave-type solutions of the mKdV equation and their relation to known NLSE rogue wave solutions. Nonlinear Dyn. {\bf91}, 1931-1938 (2018)

\bibitem{Guo2023}
Guo, M., Xie, X.: Binary Darboux transformation and interactions of solitons for a higher-order matrix nonlinear Schr\"{o}dinger equation. Results Phys. {\bf53}, 106942 (2023)

\bibitem{Ye2021}
Ye, R., Zhang, Y., Ma, W. X.: Darboux transformation and dark vector soliton solutions for complex mKdV systems. Partial Differ. Equ. Appl. Math. {\bf4}, 100161 (2021)

\bibitem{Anco2011}
Anco, S. C., Ngatat, N. T., Willoughby, M.: Interaction properties of complex modified Korteweg-de Vries (mKdV) solitons. Physica D {\bf240}, 1378-1394 (2011)

\bibitem{Bokaeeyan2019}
Bokaeeyan, M., Ankiewicz, A., Akhmediev, N.: Bright and dark rogue internal waves: the Gardner equation approach. Phys. Rev. E {\bf99}, 062224 (2019)


\bibitem{Demontis2011}
Demontis, F.: Exact solutions of the modified Korteweg-de Vries equation. Theor. Math. Phys. {\bf168}, 886-897 (2011)

\bibitem{Doyon2018}
Doyon, B., Yoshimura, T., Caux, J.-S.: Soliton gases and generalized hydrodynamics. Phys. Rev. Lett. {\bf120}, 045301 (2018); Doyon, B., Spohn, H., Yoshimura, T.: A geometric viewpoint on generalized hydrodynamics. Nucl. Phys. B {\bf926}, 570-583 (2018)
\fi

\iffalse
\bibitem{Costa2014}
A. Costa, A. R. Osborne, D. T. Resio, S. Alessio, E. Chriv\`{i},
E. Saggese, K. Bellomo, and C. E. Long, Soliton Turbulence
in Shallow Water Ocean Surface Waves, Phys. Rev. Lett. 113,
108501 (2014).

\bibitem{Wang2018}
J. Wang, Q. W. Ma, S. Yan, and A. Chabchoub, Breather Rogue
Waves in Random Seas, Phys. Rev. Appl. 9, 014016 (2018).

\bibitem{Osborne2019}
A. R. Osborne, D. T. Resio, A. Costa, S. Ponce de Le\`{o}n, and
E. Chiriv\`{i}, Highly nonlinear wind waves in Currituck Sound:
Dense breather turbulence in random ocean waves, Ocean Dyn.
69, 187 (2019).

\bibitem{Redor2019}
Redor, I., Barth\'{e}lemy, E., Michallet, H., Onorato, M., Mordant, N.: Experimental evidence of a hydrodynamic soliton
gas. Phys. Rev. Lett. {\bf 122}, 214502 (2019)
\fi


\end{thebibliography}
\end{document}